\documentclass[%
 reprint,
 floatfix,  
 superscriptaddress,
 amsmath,amssymb,
 aps,
 prx,
 longbibliography,  
]{revtex4-2}

\usepackage{graphicx}
\usepackage{dcolumn}
\usepackage{bm}
\usepackage{xcolor}
\usepackage[colorlinks=true,linkcolor=blue,citecolor=blue,urlcolor=blue]{hyperref}

\begin{document}

\preprint{APS/123-QED}

\title{Quantitative and Parameter-Free Prediction of Virus Diffusion in a Crowded Polymer Solution}

\author{Amit Varakhedkar}
\affiliation{IITB-Monash Research Academy, Mumbai, Maharashtra 400076, India}
\affiliation{Department of Chemical Engineering, Indian Institute of Technology Bombay, Mumbai, Maharashtra 400076, India}
\affiliation{Department of Chemical and Biological Engineering, Monash University, Melbourne, VIC 3800, Australia}
\author{Silpa Mariya}
\altaffiliation{Present address: Institute of Molecular Biology, Academia Sinica, Taipei 115, Taiwan}
\affiliation{IITB-Monash Research Academy, Mumbai, Maharashtra 400076, India}
\affiliation{Department of Chemical Engineering, Indian Institute of Technology Bombay, Mumbai, Maharashtra 400076, India}
\affiliation{Department of Chemical and Biological Engineering, Monash University, Melbourne, VIC 3800, Australia}
\author{P. Sunthar}
\affiliation{Department of Chemical Engineering, Indian Institute of Technology Bombay, Mumbai, Maharashtra 400076, India}
\author{J. Ravi Prakash}
\email{ravi.jagadeeshan@monash.edu}
\affiliation{Department of Chemical and Biological Engineering, Monash University, Melbourne, VIC 3800, Australia}
\homepage{https://users.monash.edu.au/~rprakash/}

\date{\today}

\begin{abstract}
	Filamentous particles exhibit a remarkable universality in their diffusion through semidilute polymer solutions, with their normalized diffusivities collapsing onto a common curve when polymer concentration is scaled by the overlap concentration. However, the microscopic origin of this behavior, despite substantial differences in filament geometry and polymer chemistry, remains unclear. Moreover, quantitatively predicting this transport is challenging because coarse-grained representations of the background polymer introduce systematic discretization effects. Here, we investigate the diffusion of two semiflexible viruses, PVM and M13, in polymer solutions using Brownian dynamics simulations incorporating fluctuating hydrodynamic interactions. By employing successive fine-graining to approach the continuous-chain limit, we obtain parameter-free predictions of filament dynamics that quantitatively reproduce experimental measurements. We show that finite-chain discretization systematically overestimates filament mobility by underrepresenting the dimensions of the narrow passages in the polymer mesh. Analysis of the local accessible volume surrounding the filaments reveals that the smallest accessible pore approaches a well-defined, concentration-independent length scale in the semidilute regime. This limiting local geometry provides a microscopic explanation for the universal concentration dependence of filament diffusion observed across different viruses and polymer solutions.
\end{abstract}

\maketitle

\section{Introduction}
	
	Before a virus can infect a cell, it must reach the cell surface, and in most tissues this means crossing a crowded polymer environment. Mucus lining the respiratory and reproductive tracts and the extracellular matrix surrounding cells are meshes of glycoproteins and polysaccharides through which virus particles must diffuse~\citep{Olmsted2001,Lee2013}. How quickly a virus moves through such a mesh determines how many viruses reach their target, and therefore bears directly on infection. Many viruses, however, are not compact spheres but long, semiflexible filaments. Influenza, for example, often assumes a filamentous form several micrometers long~\citep{Badham2016}, and plant viruses such as potato virus M are also filamentous. Filamentous bacteriophages such as Pf are abundant in the airway mucus of cystic fibrosis patients, where they promote biofilm formation~\citep{Secor2015,Sweere2019}.
	
	The diffusion of filamentous particles through polymer meshes has several other applications. Elongated carriers are being developed for drug delivery, where they cross mucus and tissue differently from spherical carriers of comparable size~\citep{Meyer2016}; gold nanorods and filamentous phages serve as probes of local viscoelasticity in microrheology~\citep{Molaei2018,Samghabadi2025}; and nanorods are dispersed in polymer melts to make nanocomposites~\citep{Choi2015}. In each case, the shape of the particle alters its transport: rod-shaped and icosahedral plant viruses, for example, diffuse at distinctly different rates through a model extracellular matrix~\citep{Lee2013}. A filament is not simply a large sphere: it has a contour length, a persistence length, and a cross-sectional diameter, and each of these could couple to the surrounding polymer in a different way~\citep{Fakhri2010}. Therefore predicting how fast a filamentous virus diffuses through a crowded polymer solution, and identifying which of these properties controls that rate, requires connecting the geometry of the filament to the structure and dynamics of the polymer.
	
	In an important recent publication, \citet{Smith2021} showed that the long-time diffusivities of three quite different filamentous viruses can be collapsed onto a single master plot. They measured the diffusion of PVM, M13, and pf1 in semidilute solutions of partially hydrolyzed polyacrylamide. They observed that the long-time diffusivities did not follow the predictions of existing models for spherical particles. Instead, the diffusivities collapsed as a function of the ratio of the polymer correlation length to the radius of a sphere with the same volume or surface area as the virus. Since this radius combines the virus radius and contour length, the collapse indicates that the anisotropy and flexibility of the virus affect its coupling to the polymer.
	
	\citet{Samghabadi2025} subsequently measured M13 phage and DNA diffusing in DNA solutions spanning the dilute, semidilute, and entangled regimes. Once the concentration was scaled by the overlap concentration, the normalized diffusivities of both filament-shaped particles collapsed onto a single master curve across four decades of ionic strength and for DNA molecules differing twentyfold in length. The experiments establish that this universal behavior exists, but do not lead to insight as to the reasons for this observation. This raises the central question addressed in this paper: \emph{what physical feature of the polymer environment produces this common behavior, despite the differences in filament size, flexibility, and background-polymer chemistry?}
	
	Explaining these collapses requires an understanding of how the motion of a filament couples to the surrounding polymer solution. Most theoretical descriptions of filament transport, however, have been developed for one of two limits: dilute solutions, in which the filament interacts only with the solvent, or strongly entangled and confined environments, in which the surrounding polymer effectively forms a fixed tube or network. In dilute solution, the translational and rotational friction of rigid rods has been characterized as a function of rod geometry~\citep{Broersma1960,Tirado1979,Tirado1980,Tsay2006}. In polymer solutions and melts, the translational and rotational motions of nanorods couple to the surrounding polymer dynamics in different ways and on different length scales, and nanorods can diffuse faster than predicted from the bulk viscosity of the medium~\citep{Alam2014,Choi2015,Wang2021,Molaei2018}.
	
	For semiflexible filaments, bending adds a further complication. Because the filament can bend, different segments of it can respond to the surrounding polymer on different timescales, instead of the whole filament moving as one rigid unit. Experiments on stiff filaments in crowded environments have shown that this flexibility, together with local interactions, strongly affects their motion~\citep{Fakhri2010}. Theories of semiflexible polymers in confined or entangled environments predict that longitudinal and transverse relaxations occur on different time scales~\citep{Odijk1983,Nam2010}. Simulations of a semiflexible chain moving through a fixed array of nanoparticles show that the obstacles slow both its translation and rotation, with rotation hindered more strongly for stiffer chains~\citep{Tsehay2018}. These descriptions, however, address filaments diffusing in a dilute solution, or at high concentrations with entangled, confined, or immobile-obstacle environments. In contrast, there has been no description for crowded background chains in the semidilute, unentangled regime with chain dynamics adequately taken into account, which is the regime of the experiments in Refs.~\citep{Smith2021} and~\citep{Samghabadi2025}.
	
	In the semidilute unentangled regime, theories of particle diffusion have been developed almost exclusively for spherical nanoparticles~\citep{Ge2023,Chen2026}. The Stokes--Einstein relation, which assumes a homogeneous viscous medium, fails when the particle size approaches the correlation length or the radius of gyration of the polymer chains~\citep{Ye1998,Tuteja2007}. Obstruction and hydrodynamic models, which treat the polymer as static obstacles or as a screened continuum, capture these deviations only over limited ranges of particle size~\citep{Langevin1978,Cukier1984,Phillies1989}. The scaling theory of \citet{Cai2011} provides the most complete description by coupling particle motion to the relaxation of the surrounding polymer. In this theory, a particle larger than the correlation length diffuses normally at short times, becomes subdiffusive once its motion couples to the relaxation of correlation blobs, and recovers normal diffusion once polymer sections comparable to the particle size have relaxed. Experiments on polystyrene nanoparticles in semidilute polyacrylamide solutions confirmed the predicted size dependence of the diffusivity~\citep{Poling2015,Ge2023}, and simulations have reproduced the coupling between particle motion and polymer dynamics on which the theory rests~\citep{Chen2018b}.
	
	Filaments, however, do not diffuse as spheres. In the experiments of \citet{Smith2021}, spherical nanoparticles diffused as predicted by the Stokes--Einstein relation with the bulk viscosity, whereas filamentous viruses of comparable size diffused up to thirty times faster. For anisotropic particles in the semidilute unentangled regime, one of the few systematic studies is the experiments of \citet{Baynosa2025} on short, rigid gold nanorods, with an aspect ratio of about 2.6, in semidilute unentangled mucin solutions. They observed subdiffusive translation and rotation, with rotation far more strongly hindered than translation. Conventional hydrodynamic and obstruction theories could not account for these measurements, and the authors instead attributed these distinctly different frictional responses of the two motions to transient particle--polymer interactions and local heterogeneity. No model or simulation of anisotropic particles in this regime, let alone of semiflexible filaments, currently incorporates the relaxation of background polymer chains, their excluded-volume interactions, and fluctuating hydrodynamic interactions. Whether the scaling theory of \citet{Cai2011} can be extended to such objects, and which filament length scales play the role of the particle size, therefore remains an open question.
	
	Answering this question requires a model that explicitly resolves both the filament and the surrounding background chains, including their dynamics and the spaces between them through which the filament must move. Recent developments in Brownian dynamics simulations now allow a particle diffusing through background chains to be simulated at finite concentration, with excluded-volume interactions and fluctuating hydrodynamic interactions, in which the full configuration-dependent Rotne--Prager--Yamakawa tensor is evaluated rather than pre-averaged. This framework has been used recently to establish quantitatively the universal scaling of dendrimer diffusivity in semidilute solutions of linear polymers~\citep{Mariya2024,Mariya2025}. However, when the background chains are represented by a finite number of beads, as they must be in any such simulation, we find that the model does not by itself give quantitative agreement with experiments on semiflexible filaments.
	
	The reason turns out to be the finite resolution of the background chains. Each background chain is represented by a finite number of beads, $N_b$, so that its dynamics are resolved only down to the length of a single spring of the bead--spring chain. For a chain of fixed size, this segment length decreases as $N_b$ increases, and it sets the smallest length scales on which chain dynamics and the spaces between chains are represented. This resolution becomes critical in the semidilute regime. As the concentration increases, the correlation length $\xi$ decreases toward the Kuhn segment length, so that a correlation blob contains only a few beads. The local geometry of the mesh is then represented only coarsely, even though the macroscopic chain size and concentration are captured accurately, and the dynamics of a filament that couples to this local geometry depends on the choice of $N_b$.
	
	This dependence prevents a meaningful comparison with the universal behavior observed in experiments on semiflexible filaments. A real polymer is a continuous chain, and the choice of $N_b$ is a modeling decision with no experimental counterpart. A parameter-free comparison is therefore possible only in the continuum limit, $N_b\rightarrow\infty$. This limit cannot be reached directly, because the cost of simulations with fluctuating hydrodynamic interactions grows rapidly with the total number of beads. A systematic procedure is therefore required to obtain it from simulations at accessible values of $N_b$.
	
	The successive fine-graining (SFG) approach provides such a procedure. The number of beads per chain is increased systematically while the macroscopic properties of the chain are held fixed, and the resulting properties are extrapolated to the continuum-chain limit~\citep{Prabhakar2004,Pham2008,Sunthar2005,Sunthar2006}. This approach has been used to obtain parameter-free predictions of polymer conformations, dynamics, and nonequilibrium rheology in dilute and semidilute solutions~\citep{Prakash1997,Prakash2002,Jain2012,Sasmal2017,Saadat2015b,Varakhedkar2026}. In this paper, we apply successive fine-graining to the background chains surrounding a diffusing particle (which has not been done previously), and use it in two ways. First, to remove the dependence of the filament dynamics on $N_b$, so that the simulated mean-square displacements and diffusivities of PVM and M13 can be compared directly with the experiments of \citet{Smith2021} without adjustable parameters. Second, because refining the background chains progressively resolves the spaces between them, we use successive fine-graining as an investigative tool to identify the limiting local geometry accessible to the filament. In particular, we test whether the smallest local transverse dimension surrounding the filament provides the geometric constraint underlying the common concentration dependence observed across different filaments and polymer solutions.
	
	We find that the filament diffusivity depends on the discretization of the background chains, even when their size and concentration match experiment, because coarse chains leave wider gaps around the filament. By extrapolating to the continuum limit with successive fine-graining, the simulations predict the measured mean-square displacements and long-time diffusivities of PVM and M13 without adjustable parameters. In this limit, the smallest pore around the filament becomes independent of concentration in the semidilute regime, which explains the common concentration dependence observed for different filaments and polymer solutions.
	
	The paper is organized as follows. Section~\ref{sec:methods} describes the Brownian dynamics model, the simulation parameters, and the mapping of simulation length and time scales to experiment. Section~\ref{sec:virus_results} first compares finite-$N_b$ simulations with experiment and introduces the successive fine-graining extrapolation, then characterizes the continuum-limit mean-square displacement and its crossover times. It next examines two possible origins of the dependence on $N_b$, chain crossing and the local accessible volume around the filament, and finally compares the continuum-limit diffusivities with experimental data for different filaments and background polymers. Section~\ref{sec:virus_conclusion} summarizes the main findings, and Appendix~\ref{app:crossing} describes the algorithm used to detect chain crossing.

\section{Methods}
\label{sec:methods}

\subsection{Governing equations}
\label{sec:governing_equations}

The dynamics of the semiflexible filaments and flexible background polymers are simulated using coarse-grained Brownian dynamics. Each molecular species is represented by a bead--spring chain, with the semiflexible filaments additionally possessing a bending potential. The position vector $\mathbf{r}_\mu(t)$ of bead $\mu$ is evolved according to the It\^o stochastic differential equation for Brownian dynamics, discretized using a first-order Euler scheme,
\begin{align}
	\mathbf{r}_\mu(t+\Delta t)
	={}&
	\mathbf{r}_\mu(t)
	+
	\frac{\Delta t}{4}
	\sum_{\nu=1}^{N}
	\mathbf{D}_{\mu\nu}\cdot
	\mathbf{F}^{\mathrm{tot}}_\nu
	\nonumber\\
	&+
	\frac{1}{\sqrt{2}}
	\sum_{\nu=1}^{N}
	\mathbf{B}_{\mu\nu}\cdot
	\Delta\mathbf{W}_\nu ,
	\label{eq:BD}
\end{align}
where $N$ is the total number of beads in the simulation system, $\Delta t$ is the simulation timestep, $\mathbf{D}_{\mu\nu}$ is the configuration-dependent diffusion tensor coupling beads $\mu$ and $\nu$, $\mathbf{F}^{\mathrm{tot}}_\nu$ is the total nondimensional force acting on bead $\nu$, $\mathbf{B}_{\mu\nu}$ is the matrix used to generate correlated Brownian displacements, and $\Delta\mathbf{W}_\nu$ is a Wiener increment whose components have zero mean and variance $\Delta t$.

All lengths, times, forces, and energies are expressed in Hookean units. The characteristic Hookean length, time, force, and energy scales are $l_H=\sqrt{k_BT/H}$, $\lambda_H=\zeta/4H$, $f_H=\sqrt{k_BT H}$, and $\epsilon_H=k_BT$, where $H$ is the Hookean spring constant, $\zeta$ is the Stokes friction coefficient of an individual bead, $k_B$ is the Boltzmann constant, and $T$ is the absolute temperature. The bead friction coefficient is related to the solvent viscosity $\eta_s$ and hydrodynamic bead radius $a$ through $\zeta=6\pi\eta_s a$.

The total force acting on bead $\nu$ contains contributions from bonded interactions, bending interactions, and excluded-volume interactions,
\begin{equation}
	\mathbf{F}^{\mathrm{tot}}_\nu
	=
	\mathbf{F}^{s}_\nu
	+
	\mathbf{F}^{\mathrm{bend}}_\nu
	+
	\mathbf{F}^{\mathrm{SDK}}_\nu .
	\label{eq:total_force}
\end{equation}
For the flexible background chains, $\mathbf{F}^{\mathrm{bend}}_\nu=0$, whereas the semiflexible filaments experience both bonded and bending forces.

\subsubsection*{Spring force}

The bonded interactions are described using FENE and Fraenkel spring force laws, written in Hookean units. Here $\mathbf{Q}$ is the bond vector between two consecutive beads and $Q=|\mathbf{Q}|$ is the corresponding bond length. The FENE spring force is
\begin{equation}
	\mathbf{F}^{s}
	=
	\frac{\mathbf{Q}}
	{1-Q^{2}/Q_{0}^{2}},
	\label{eq:FENE_force}
\end{equation}
where $Q_{0}$ is the maximum extensibility of the FENE spring, and the Fraenkel spring force is
\begin{equation}
	\mathbf{F}^{s}
	=
	(Q-\sigma_{\!f})\frac{\mathbf{Q}}{Q},
	\label{eq:Fraenkel_force}
\end{equation}
where $\sigma_{\!f}$ is the natural rest length of the Fraenkel spring. The background chains are modeled using FENE springs, whereas the semiflexible filaments are modeled using Fraenkel springs. All quantities in the remainder of this work are expressed in Hookean units.

\subsubsection*{Bending potential}

Semiflexibility is introduced through a bending potential that penalizes deviations of the included angle $\theta_{\mu}$ between successive bond vectors from a straight configuration. The bending potential is given by
\begin{equation}
	U_{\mu}^{B} = C\,(1-\cos{\theta_{\mu}}),
	\label{eq:bending_potential}
\end{equation}
where $U_{\mu}^{B}$ and $\theta_{\mu}$ denote the bending potential and the included angle between the vectors $\mathbf{Q}_{\mu}$ and $\mathbf{Q}_{\mu+1}$, respectively. Here, $C$ is the bending stiffness of the chain. The corresponding force on bead $\mu$ arising from the bending potential~\cite{Pincus2023} is
\begin{align}
	\mathbf{F}_\mu^{\mathrm{bend}} = C \Bigg[
	& \frac{1}{Q_\mu} \left( \mathbf{u}_\mu \cos\theta_\mu - \mathbf{u}_{\mu-1} \right)
	\nonumber \\
	& + \frac{1}{Q_{\mu-1}} \left( \mathbf{u}_\mu - \mathbf{u}_{\mu-1} \cos\theta_\mu \right)
	\nonumber \\
	& + \frac{1}{Q_{\mu-1}} \left( \mathbf{u}_{\mu-2} - \mathbf{u}_{\mu-1} \cos\theta_{\mu-1} \right)
	\nonumber \\
	& + \frac{1}{Q_\mu} \left( \mathbf{u}_\mu \cos\theta_{\mu+1} - \mathbf{u}_{\mu+1} \right)
	\Bigg],
	\label{eq:bending_force}
\end{align}
where $\mathbf{u}_{\mu}$ is the unit vector directed from bead $\mu$ to bead $\mu+1$, and $Q_{\mu}$ is the corresponding bond length.

The stiffness of a semiflexible filament is characterized by the ratio $L/l_p$ of its contour length $L$ to its persistence length $l_p$, the length over which the tangent vectors along the filament remain correlated. The limit $L/l_p\rightarrow0$ corresponds to a rigid rod, whereas $L/l_p\gg1$ corresponds to a flexible coil; filaments with $L/l_p$ of order unity or smaller are semiflexible. The bending stiffness $C$ is connected to $L/l_{p}$ through the mapping proposed by Saadat and Khomami~\cite{Saadat2016}, in which the number of Kuhn segments $N_{k,s}$ contained within each spring of the filament is expressed as a function of $L/l_{p}$,
\begin{equation}
	N_{k,s} = \frac{L}{2(N_b^f-1)l_{p}}.
	\label{eq:kuhn_segments}
\end{equation}
The bending stiffness is then obtained from the Pad\'e approximant
\begin{equation}
	C = \frac{1 + p_{b,1}\left(2N_{k,s}\right) + p_{b,2}\left(2N_{k,s}\right)^{2}}
	{2N_{k,s} + p_{b,3}\left(2N_{k,s}\right)^{2} + p_{b,4}\left(2N_{k,s}\right)^{3}},
	\label{eq:bending_stiffness}
\end{equation}
where the coefficients take the values $p_{b,1}=1.237$, $p_{b,2}=0.8105$, $p_{b,3}=1.0243$, and $p_{b,4}=0.4595$. This approximant is constructed so as to reproduce, to a good accuracy, the nearest-neighbor bond-vector correlation of a continuous wormlike chain~\cite{Saadat2016}, and it is this correspondence that allows the degree of semiflexibility to be specified directly through the target value of $L/l_{p}$ when assigning the bending stiffness $C$ in the bead--spring model.

\subsubsection*{Excluded-volume interactions}

Excluded-volume interactions between bead pairs are described using the Soddemann--D\"unweg--Kremer (SDK) potential~\cite{Soddemann2001}. The potential combines a repulsive truncated Lennard--Jones interaction at short distances with a cosine form at intermediate distances, allowing the solvent quality to be controlled through the parameter $\epsilon$. The potential is written as
\begin{equation}
	U^{\mathrm{SDK}}
	=
	\begin{cases}
		4\left[(\sigma/r)^{12}-(\sigma/r)^{6}+\tfrac{1}{4}\right]-\epsilon,
		& r\leq r_m,\\[4pt]
		\tfrac{\epsilon}{2}[\cos(\beta_1 r^2/\sigma^2+\beta_2)-1],
		& r_m\leq r\leq r_c,\\[4pt]
		0,
		& r\geq r_c,
	\end{cases}
	\label{eq:SDK_potential}
\end{equation}
where $r=r_{\mu\nu}$ is the separation between beads $\mu$ and $\nu$, $r_m=2^{1/6}\sigma$, $\sigma$ is the nondimensional bead diameter, and $\epsilon$ is the attractive well depth that controls the interaction strength. The constants $\beta_1$ and $\beta_2$ are determined from the continuity and smoothness conditions at the boundaries of the potential, such that $U^{\mathrm{SDK}}=0$ at $r=r_c$ and $U^{\mathrm{SDK}}=-\epsilon$ at $r=r_m$, corresponding to the minimum of the Lennard--Jones potential. The cutoff distance is taken as $r_c=1.82\sigma$~\cite{Santra2019}, and the nondimensional bead diameter $\sigma$ is set to unity in the present simulations. In this work, we consider only good-solvent conditions by setting $\epsilon=0$; this corresponds to the athermal limit, in which the attractive contribution vanishes and the SDK potential reduces to the purely repulsive Weeks--Chandler--Andersen (WCA) form. The corresponding excluded-volume force acting on bead $\nu$ is denoted by $\mathbf{F}^{\mathrm{SDK}}_{\nu}$.

\subsubsection*{Hydrodynamic interactions}

Hydrodynamic interactions between the beads are incorporated through the regularized Rotne--Prager--Yamakawa (RPY) tensor. The dimensionless hydrodynamic interaction parameter $h^*$ characterizes the bead size relative to the Hookean length scale and is defined as $h^*=a/\sqrt{\pi k_BT/H}$, where $a$ is the hydrodynamic radius of a bead. The hydrodynamic interaction tensor between beads $\mu$ and $\nu$ is written as $\boldsymbol{\Omega}_{\mu\nu}=\boldsymbol{\Omega}(\mathbf{r}_{\mu}-\mathbf{r}_{\nu})$, with
\begin{equation}
	\boldsymbol{\Omega}(\mathbf{r})
	=
	\Omega_1\boldsymbol{\delta}
	+
	\Omega_2\frac{\mathbf{r}\mathbf{r}}{r^2},
	\label{eq:RPY_tensor_form}
\end{equation}
where $r=|\mathbf{r}|$. The scalar functions $\Omega_1$ and $\Omega_2$ are given by
\begin{align}
	\Omega_1 &=
	\begin{cases}
		\dfrac{3\sqrt{\pi}}{4}\dfrac{h^*}{r}
		\left(1+\dfrac{2\pi}{3}\dfrac{h^{*2}}{r^2}\right),
		& r\geq 2\sqrt{\pi}\,h^*,\\[6pt]
		1-\dfrac{9}{32}\dfrac{r}{\sqrt{\pi}\,h^*},
		& r<2\sqrt{\pi}\,h^*,
	\end{cases}
	\nonumber\\
	\Omega_2 &=
	\begin{cases}
		\dfrac{3\sqrt{\pi}}{4}\dfrac{h^*}{r}
		\left(1-2\pi\dfrac{h^{*2}}{r^2}\right),
		& r\geq 2\sqrt{\pi}\,h^*,\\[6pt]
		\dfrac{3}{32}\dfrac{r}{\sqrt{\pi}\,h^*},
		& r<2\sqrt{\pi}\,h^*.
	\end{cases}
	\label{eq:RPY_tensor}
\end{align}

The diffusion tensor entering the Brownian dynamics equation is therefore
\begin{equation}
	\mathbf{D}_{\mu\nu}=\delta_{\mu\nu}\boldsymbol{\delta}
	+
	\boldsymbol{\Omega}_{\mu\nu},
	\label{eq:diffusion_tensor}
\end{equation}
where $\delta_{\mu\nu}$ is the Kronecker delta and $\boldsymbol{\delta}$ is the unit tensor. In the Brownian dynamics simulations, the block matrix $\mathbf{D}$, with $(\mu,\nu)$-th block given by $\mathbf{D}_{\mu\nu}$, is decomposed as $\mathbf{B}\cdot\mathbf{B}^{\mathrm{T}}=\mathbf{D}$, where the $(\mu,\nu)$-th block of $\mathbf{B}$ is used to generate the correlated random displacements of the beads at each timestep.

\begin{figure*}[t]
	\centering
	\includegraphics[width=\textwidth]{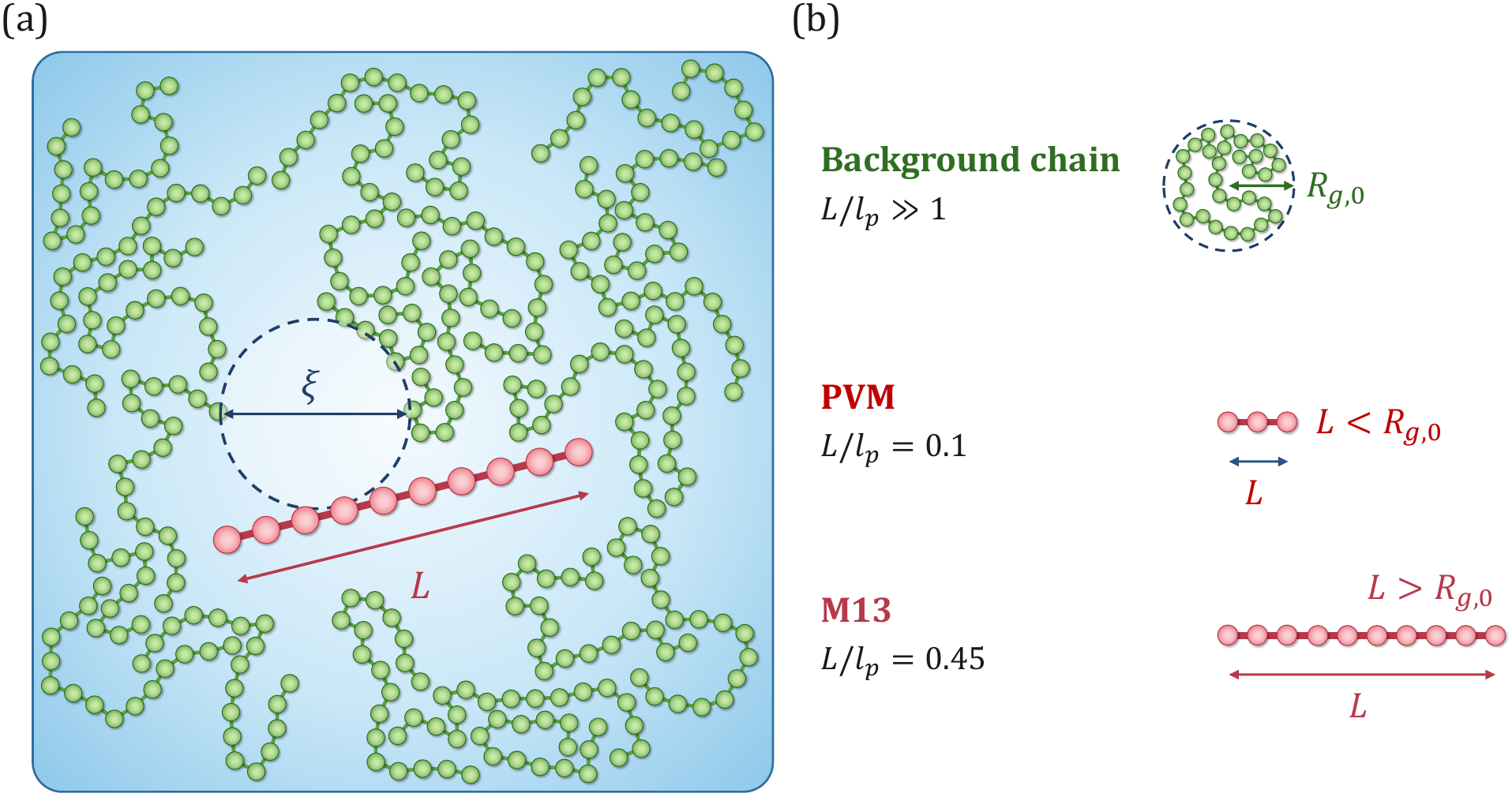}
	\caption{
		(a) Schematic of semiflexible filaments diffusing through a semidilute solution of flexible background-polymer chains, each represented as a bead--spring chain. Here, $L$ is the filament contour length and the dashed circle denotes the correlation length $\xi$. (b) Schematic of PVM ($L=200$~nm, $L/l_p=0.1$, $N_b^f=3$) and M13 ($L=900$~nm, $L/l_p=0.45$, $N_b^f=10$) relative to the dilute-limit radius of gyration of a background chain, $R_{g,0}=220$~nm (dashed circle), with $L/l_p\gg1$ for the background chains.
	}
	\label{fig:fig1}
\end{figure*}

Hydrodynamic interactions are treated without pre-averaging: the diffusion tensor $\mathbf{D}$, and hence $\mathbf{B}$, is recomputed from the instantaneous configuration of all beads in the simulation box, so that the hydrodynamic coupling between the filament and the surrounding background chains fluctuates with the local polymer configuration. The Brownian dynamics simulations were performed using the HOOMD-blue simulation toolkit~\citep{Anderson2020}, and the decomposition of the diffusion tensor was carried out using the positively split Ewald (PSE) method, implemented as a plugin to HOOMD-blue by \citet{Fiore2017}. Although the PSE algorithm was originally developed for colloidal suspensions, it has since been adapted to bead--spring polymer models and shown to capture hydrodynamic interactions accurately~\citep{Robe2024}.

\subsection{Simulation parameters}
\label{sec:simulation_parameters}
	
	The diffusion of semiflexible filaments through solutions of flexible background polymers is investigated using coarse-grained Brownian dynamics simulations. The aim of the simulations is to quantitatively predict the diffusion of filamentous viruses in crowded polymer solutions and to establish a direct connection with the experiments of \citet{Smith2021}. For this purpose, PVM and M13 were selected as representative semiflexible filaments, and their simulation parameters were chosen to reproduce the experimentally measured values of $L$ and $l_p$.
	
	The equilibrium size of the background polymer was matched to the experimentally reported dilute-limit radius of gyration, $R_{g,0}^{\mathrm{exp}}=220$~nm. The overlap concentration $c^*$ is related to the dilute-limit chain size through the chain volume, so that the experimentally relevant $R_{g,0}^{\mathrm{exp}}$ can be obtained from the measured overlap concentration. For the reference simulation with $N_b=60$, where $N_b$ denotes the number of beads in each background-polymer chain, $R_{g,0}=8.234\,l_H$, giving the length-scale conversion $l_H=26.72$~nm. Here, $l_H$ is the Hookean length scale used to nondimensionalize the simulation. The simulated system is sketched in Fig.~\ref{fig:fig1}(a), and the contour lengths of the two filaments are compared with the size of a background chain in Fig.~\ref{fig:fig1}(b).
	
	The contour length $L$ and persistence length $l_p$ of each semiflexible filament were mapped to the corresponding experimental values. The semiflexible filaments were represented using $N_b^f=3$ beads for PVM and $N_b^f=10$ beads for M13, where $N_b^f$ is the number of beads used to represent the filament. Neighboring filament beads are connected by springs with rest length $\sigma_{\!f}$, giving a contour length
	\[
	L=(N_b^f-1)\sigma_{\!f}.
	\]
	The bond lengths and bending stiffnesses were chosen to reproduce the corresponding experimental values of $L/l_p$. The experimental and corresponding simulation parameters used to represent PVM and M13 are summarized in Table~\ref{tab:filament_parameters}. The experimental contour lengths and stiffness ratios are taken from \citet{Smith2021}, while the simulation parameters are chosen to reproduce these quantities.

	\begin{table}[!b]
		\centering
		\caption{
		Parameters used to represent the semiflexible filaments PVM and M13 in the simulations. The contour length $L$ and stiffness ratio $L/l_p$ are the experimental values of \citet{Smith2021}. Each filament is represented by $N_b^f$ beads joined by Fraenkel springs of rest length $\sigma_{\!f}$, so that $L=(N_b^f-1)\sigma_{\!f}$; lengths are given in units of the Hookean length $l_H=26.72$~nm.
	}
		\label{tab:filament_parameters}
		\begin{tabular}{lccccc}
			\hline
			Filament & $L$ (nm) & $L/l_p$ & $N_b^f$ & $\sigma_{\!f}/l_H$ &
			$L/l_H$ \\
			\hline
			PVM & 200 & 0.10 & 3 & 3.743 & 7.486 \\
			M13 & 900 & 0.45 & 10 & 3.743 & 33.687 \\
			\hline
		\end{tabular}
	\end{table}

The number of beads per background chain, $N_b$, was varied systematically from $60$ to $202$ to examine the dependence of filament dynamics on background-chain discretization. The simulation parameters were selected such that the equilibrium dimensions of the filaments and background chains remain approximately fixed while the spatial resolution of the background chains is varied. Specifically, the segment length $b$, defined as the root-mean-square bond length of the background chains, $b=\sqrt{\langle Q^2\rangle}$, and measured directly from the simulations, was reduced as $N_b$ increased, by increasing the spring stiffness $H$ of the background-chain springs (Table~\ref{tab:background_parameters}). For an athermal polymer in a good solvent, the dilute-limit radius of gyration of a chain with $N_b-1$ segments of length $b$ is
\begin{equation}
	R_{g,0}=A\,b\,(N_b-1)^\nu,
	\qquad \nu=0.588,
	\label{eq:rg_scaling}
\end{equation}
where $\nu$ is the Flory exponent and $A$ is a constant prefactor. The prefactor was determined from the reference simulation with $N_b=60$, for which the measured root-mean-square bond length is $b=\sqrt{\langle Q^2\rangle}=1.80\,l_H$, giving $A\approx0.42$. For any other choice of $N_b$, the segment length required to keep $R_{g,0}$ fixed then follows from Eq.~\eqref{eq:rg_scaling} as
\begin{equation}
	b=\frac{R_{g,0}}{A\,(N_b-1)^\nu}
	=b_{\mathrm{ref}}\left(\frac{N_{\mathrm{ref}}-1}{N_b-1}\right)^{\nu},
	\label{eq:b_scaling}
\end{equation}
where $N_{\mathrm{ref}}=60$ and $b_{\mathrm{ref}}=1.80\,l_H$ correspond to the reference chain. The resulting background-chain parameters are summarized in Table~\ref{tab:background_parameters}, where the simulated values of $R_{g,0}$ remain within $2\%$ of each other for all $N_b$. The finest discretization considered, $N_b=202$, represents the maximum background-chain resolution that could be accessed computationally with the resources that were available.

All simulations were performed on the Gadi supercomputer at the National Computational Infrastructure (NCI), Australia. Production simulations were carried out on compute nodes equipped with four NVIDIA Tesla V100-SXM2-32GB GPUs, dual 24-core Intel Xeon Platinum 8268 (Cascade Lake) 2.9~GHz processors, and 384~GB RAM per node. The simulations were performed in an embarrassingly parallel manner, with statistically independent trajectories distributed across the four GPUs of a node, each GPU executing one trajectory without communication or data transfer between GPUs. The most computationally demanding simulations correspond to M13 at $c/c^*=5.7$ with $N_b=202$, containing $N_c=720$ background chains and $N_c^f=6$ filaments ($N=145\,500$ beads in total) in a simulation box of length $L_{\mathrm{box}}=66.67\,l_H$. A single independent trajectory required approximately 208~h on one NVIDIA Tesla V100 GPU, so that the $N_{\mathrm{runs}}=80$ trajectories for this state point required approximately $1.7\times10^{4}$~GPU-hours.

	\begin{table}[!b]
		\centering
		\caption{
		Background-polymer parameters for the six chain discretizations used in the simulations. $N_b$ is the number of beads per background chain, $b=\sqrt{\langle Q^2\rangle}$ is the simulated root-mean-square bond length, with $H$ chosen so that $b$ follows Eq.~\eqref{eq:b_scaling} and the chain size remains fixed, and $R_{g,0}$ is the resulting simulated dilute-limit radius of gyration, which varies by less than 2\% across all $N_b$. $H$ is the stiffness of the background-chain springs, increased with $N_b$ to shorten the segment length.
	}
		\label{tab:background_parameters}
		\begin{tabular}{cccc}
			\hline
			$H$ & $b/l_H$ & $N_b$ & $R_{g,0}/l_H$ \\
			\hline
			1   & 1.80 & 60  & 8.234 \\
			2.5 & 1.40 & 91  & 8.279 \\
			5   & 1.20 & 120 & 8.312 \\
			20  & 1.04 & 152 & 8.284 \\
			50  & 0.97 & 173 & 8.394 \\
			100 & 0.88 & 202 & 8.314 \\
			\hline
		\end{tabular}
	\end{table}

\begin{figure*}[t]
	\centering
	\begin{tabular}{ccc}
		\includegraphics[width=0.31\textwidth]{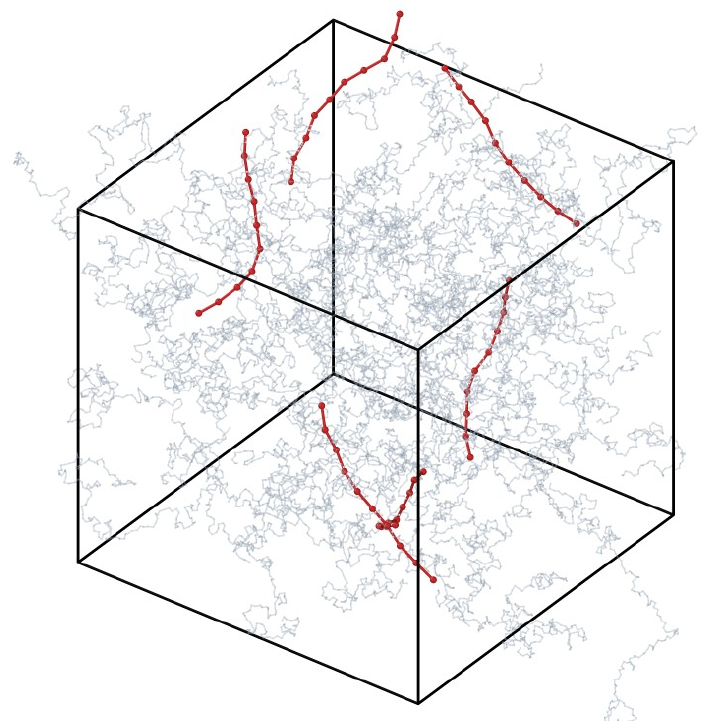} &
		\includegraphics[width=0.31\textwidth]{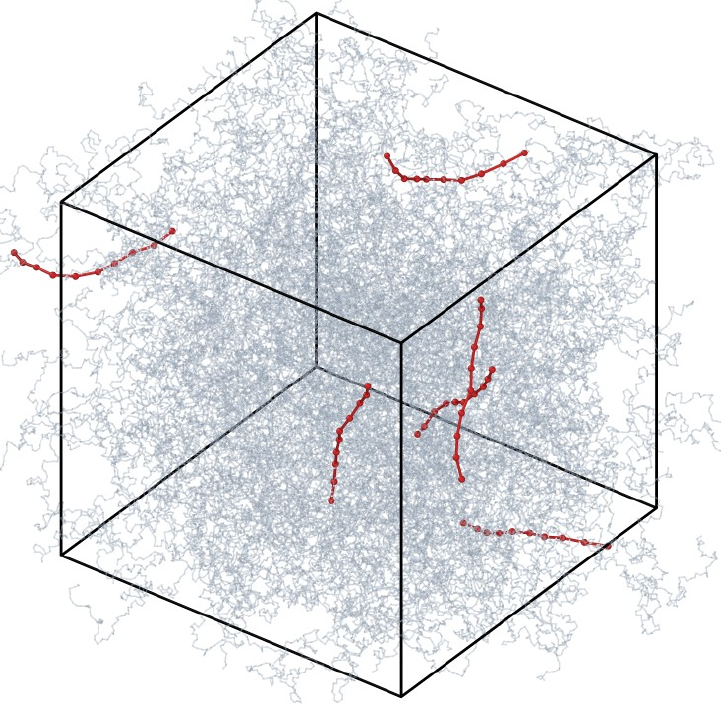} &
		\includegraphics[width=0.31\textwidth]{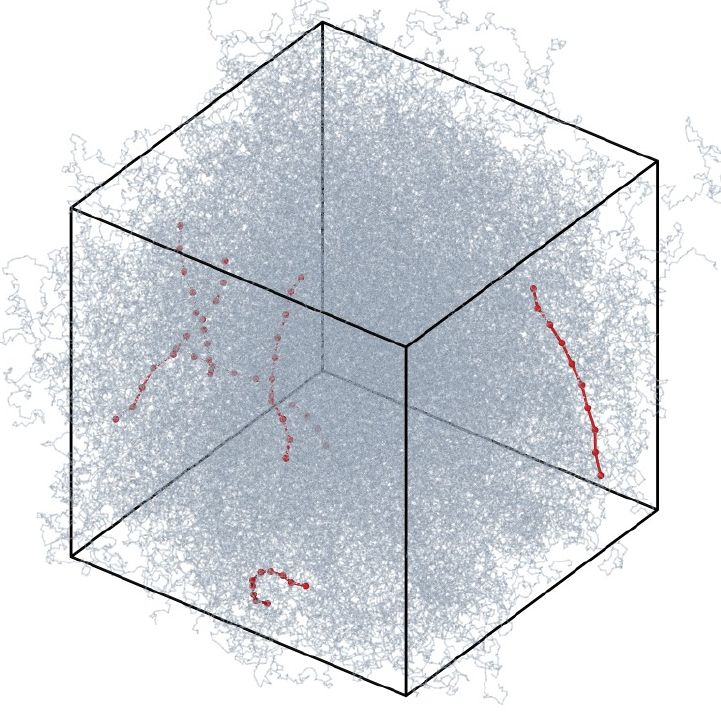} \\
		(a) $c/c^*=0.6$ & (b) $c/c^*=2.2$ & (c) $c/c^*=5.7$ \\
	\end{tabular}
	\caption{
		Simulation snapshots of M13 filaments ($N_b^f=10$) in solutions of background-polymer chains ($N_b=202$, $h^*=0.2$) at concentrations (a) $c/c^*=0.6$, (b) $c/c^*=2.2$, and (c) $c/c^*=5.7$. Each simulation box contains $N_c^f=6$ filaments. The cube denotes the periodic simulation box, and background chains are shown with unwrapped coordinates. The corresponding simulation trajectories for a time interval of $1000\,\lambda_H$ are shown in Movies S1--S3~\cite{SM}.
	}
	\label{fig:snapshots}
\end{figure*}

	The background-polymer concentration $c$ was varied over the dilute-to-semidilute regime and expressed relative to the overlap concentration $c^*$, such that the reduced concentration is $c/c^*$. The semiflexible filaments were maintained in the dilute regime, with $N_c^f=6$ filaments in the simulation box, where $N_c^f$ denotes the number of filaments. The background-polymer concentration was varied by changing the number of background chains in the box. Simulations were performed in a cubic box of volume $V_{\mathrm{box}}=L_{\mathrm{box}}^3$, where $L_{\mathrm{box}}$ is the simulation-box length and periodic boundary conditions were applied. The box size was chosen to minimize finite-size effects; for PVM, simulations using the smaller box size $L_{\mathrm{box}}=1.6R_{g,0}$ gave indistinguishable results from the larger-box simulations. Figure~\ref{fig:snapshots} shows representative configurations of the simulation box for M13 at $c/c^*=0.6$, $2.2$, and $5.7$, and the corresponding simulation trajectories for a time interval of $1000\,\lambda_H$ are shown in Movies S1--S3~\cite{SM}. Below the overlap concentration, at $c/c^*=0.6$, the background chains fill the box only sparsely, whereas at $c/c^*=2.2$ and $5.7$ they overlap to form a mesh whose density increases with concentration. At all three concentrations the M13 filaments remain extended, as expected from their stiffness ratio $L/l_p=0.45$, so that each filament must move through the mesh as a nearly rodlike object.

	For each state point, the system was equilibrated for $8000\,\lambda_H$ before production trajectories were generated. A timestep of $\Delta t=5\times10^{-4}\lambda_H$ was used; simulations performed with smaller timesteps of $2\times10^{-4}\lambda_H$ and $1\times10^{-4}\lambda_H$ gave indistinguishable results. For each state point, $N_{\mathrm{runs}}=80$ statistically independent trajectories were generated, with production times between $6000$ and $10000\,\lambda_H$. Fluctuating hydrodynamic interactions were included through the Rotne--Prager--Yamakawa diffusion tensor, as described in Sec.~\ref{sec:governing_equations}. The primary simulations used the dimensionless hydrodynamic-interaction parameter $h^*=0.2$, while additional simulations with $h^*=0.3$ were performed to examine the dependence on the hydrodynamic-interaction parameter.

\subsection{Static and dynamic properties}
\label{sec:static_dynamic_properties}

The static and dynamic properties used to characterize the semiflexible
filaments and the background polymer solution are defined below.

\subsubsection*{End-to-end distance}

	For a semiflexible filament represented by $N_b^f$ beads, the instantaneous
	end-to-end distance is calculated as the distance between its two terminal
	beads,
	
	\begin{equation}
		R_e(t)
		=
		\left|
		\mathbf{r}_{N_b^f}(t)-\mathbf{r}_{1}(t)
		\right|
	\end{equation}
	
	The equilibrium mean-square end-to-end distance is obtained by averaging
	over equilibrated configurations,
	
	\begin{equation}
		\left\langle R_e^2 \right\rangle
		=
		\left\langle
		\left|
		\mathbf{r}_{N_b^f}-\mathbf{r}_{1}
		\right|^2
		\right\rangle
	\end{equation}
	and the characteristic end-to-end distance is defined as
	
	\begin{equation}
		\bar{R}_e
		=
		\sqrt{\left\langle R_e^2 \right\rangle}.
	\end{equation}

\subsubsection*{Radius of gyration and correlation length}

	The equilibrium size of the background polymer chains is characterized by
	the radius of gyration. For a background chain containing $N_b$ beads, the
	center-of-mass position is calculated as
	\begin{equation}
		\mathbf{R}_{\mathrm{CM}}
		=
		\dfrac{1}{N_b}
		\sum_{i=1}^{N_b}\mathbf{r}_i
	\end{equation}
	where $\mathbf{r}_i$ is the position of bead $i$ along the background
	polymer chain. The radius of gyration is then calculated as
	\begin{equation}
		R_g^2
		=
		\dfrac{1}{N_b}
		\sum_{i=1}^{N_b}
		\left\langle
		\left|
		\mathbf{r}_i-\mathbf{R}_{\mathrm{CM}}
		\right|^2
		\right\rangle
	\end{equation}
	Here, $R_g$ denotes the radius of gyration of the background polymer at a
	given concentration, while $R_{g,0}$ denotes its value in the dilute limit.
	The latter provides the characteristic molecular size used to define the
	overlap concentration.
	
	The monomer concentration of the background polymer is defined as
	\begin{equation}
		c
		=
		\dfrac{N_bN_c}{V_{\mathrm{box}}}
	\end{equation}
	where $N_c$ is the number of background polymer chains in the
	simulation box and $V_{\mathrm{box}}$ is the simulation-box volume. The
	overlap concentration is defined from the dilute-limit polymer size as
	
	\begin{equation}
		c^*
		=
		\dfrac{N_b}
		{\frac{4}{3}\pi R_{g,0}^{\,3}}
	\end{equation}
	and the polymer concentration is therefore expressed in reduced form as
	$c/c^*$.
	
	For a semidilute polymer solution under good-solvent conditions, the
	concentration-dependent correlation length is given by~\citep{Rubinstein2003}
	
	\begin{equation}
		\xi
		=
		R_{g,0}
		\left(
		\frac{c}{c^*}
		\right)^{-\nu/(3\nu-1)}
		\label{eq:xi}
	\end{equation}
	where $\nu=0.588$ is the Flory exponent. The correlation length $\xi$ provides the characteristic length scale of the polymer mesh~\citep{Rubinstein2003}.
	In the same regime, the radius of gyration of a background chain decreases
	weakly with concentration,
	\begin{equation}
		R_g
		=
		R_{g,0}
		\left(
		\frac{c}{c^*}
		\right)^{-(2\nu-1)/[2(3\nu-1)]}
		\label{eq:Rg_semidilute}
	\end{equation}
	because excluded-volume interactions are screened on length scales larger
	than $\xi$ and each chain behaves as an ideal chain of correlation blobs~\citep{Rubinstein2003}.

\subsubsection*{Mean-square displacement and diffusivity}
	
\begin{figure*}[t]
	\centering
	\begin{tabular}{ccc}
		\includegraphics[width=0.31\textwidth]{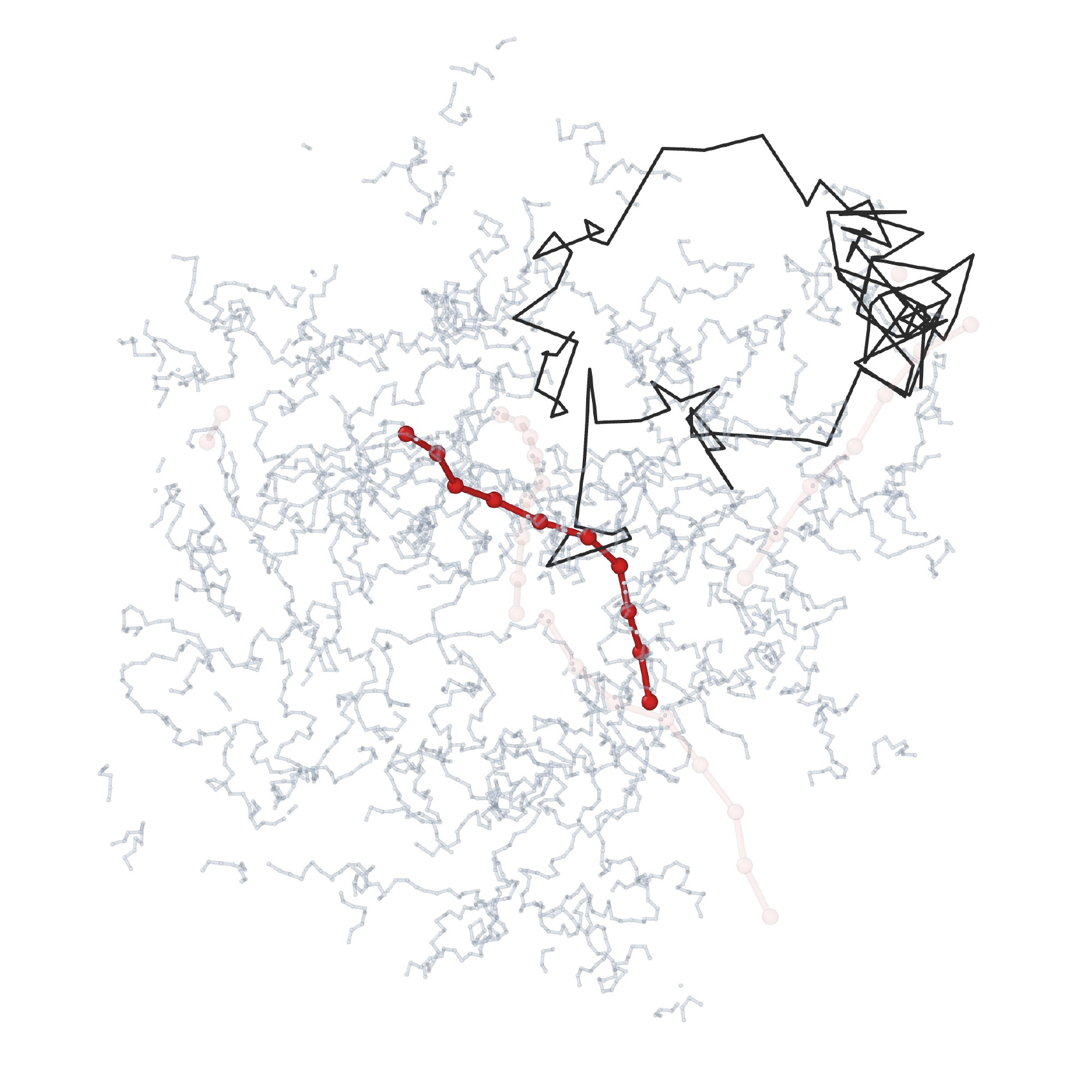} &
		\includegraphics[width=0.31\textwidth]{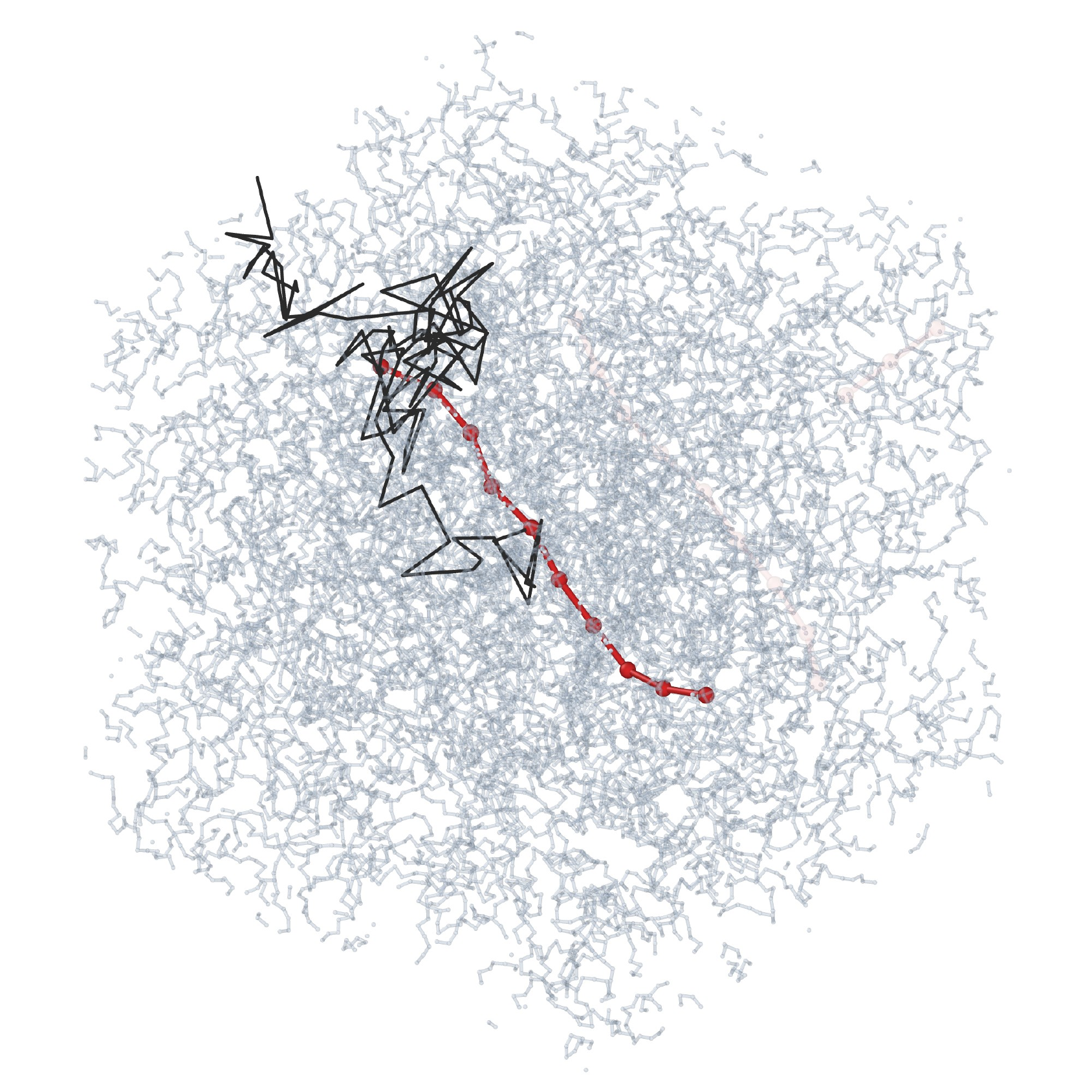} &
		\includegraphics[width=0.31\textwidth]{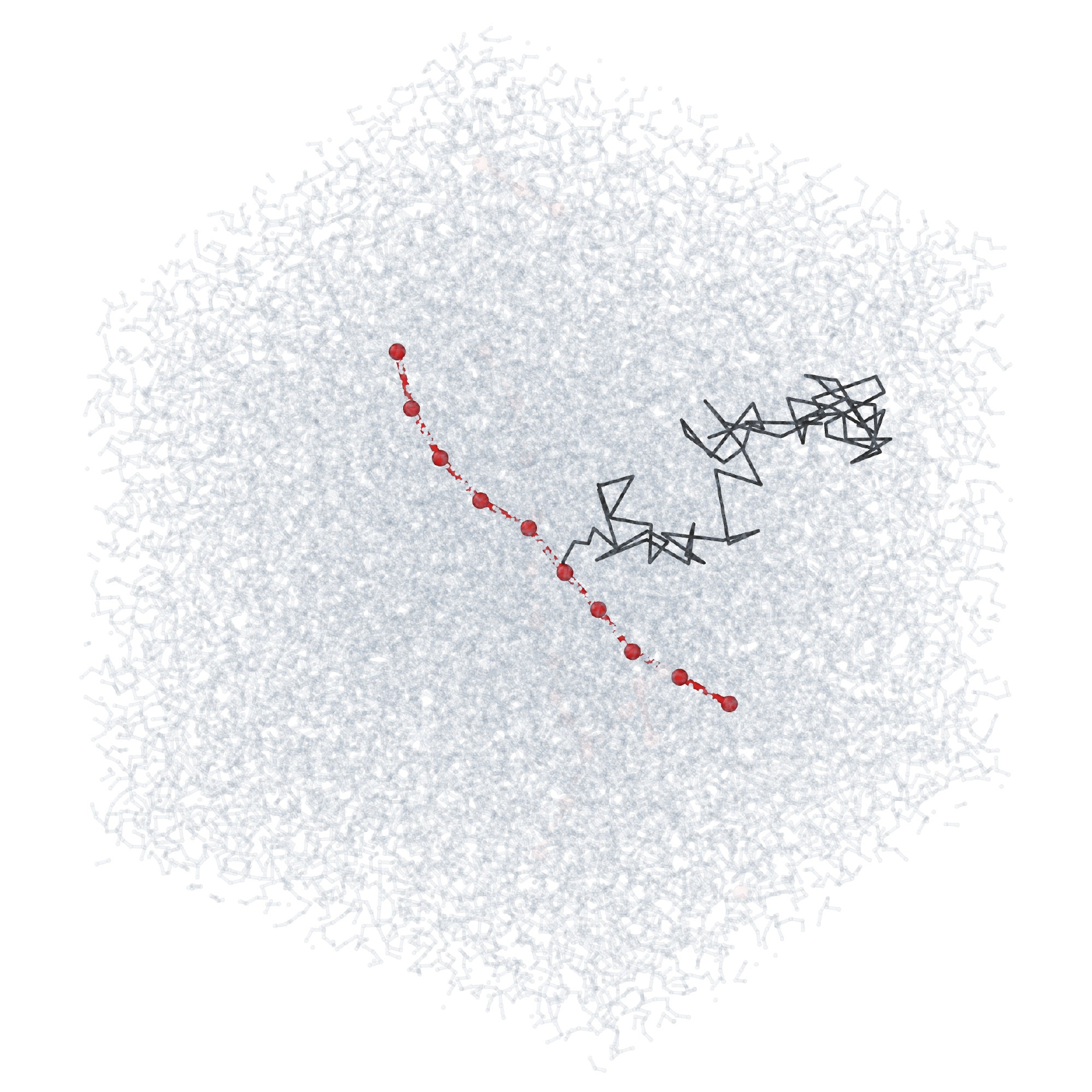} \\
		(a) $c/c^*=0.6$ & (b) $c/c^*=2.2$ & (c) $c/c^*=5.7$ \\
	\end{tabular}
	\caption{
		Simulation snapshots of a single M13 filament ($N_b^f=10$) in solutions of background-polymer chains ($N_b=202$, $h^*=0.2$) at concentrations (a) $c/c^*=0.6$, (b) $c/c^*=2.2$, and (c) $c/c^*=5.7$. The line traces the trajectory of the filament center of mass, $\mathbf{R}_{\mathrm{CM}}(t)$, and the remaining filaments in the simulation box are shown faded. The corresponding simulation trajectories for a time interval of $1000\,\lambda_H$ are shown in Movies S4--S6~\cite{SM}.
	}
	\label{fig:trails}
\end{figure*}

	The translational dynamics of the semiflexible filaments are characterized by the mean-square displacement of their center of mass,
	\begin{equation}
		g_3(t)
		=
		\left\langle
		\left|
		\mathbf{R}_{\mathrm{CM}}(t_0+t)
		-
		\mathbf{R}_{\mathrm{CM}}(t_0)
		\right|^2
		\right\rangle
		\label{eq:msd}
	\end{equation}
	where $\mathbf{R}_{\mathrm{CM}}$ is the center-of-mass position of the filament, and the average is taken over independent trajectories and, where applicable, over different initial times $t_0$. Figure~\ref{fig:trails} and Movies S4--S6~\cite{SM} follow a single M13 filament at $c/c^*=0.6$, $2.2$, and $5.7$ for a time interval of $1000\,\lambda_H$, together with the trajectory of its center of mass, $\mathbf{R}_{\mathrm{CM}}(t)$, from which $g_3$ is computed.

\begin{figure}[tb]
	\centering
	\includegraphics[width=\columnwidth]{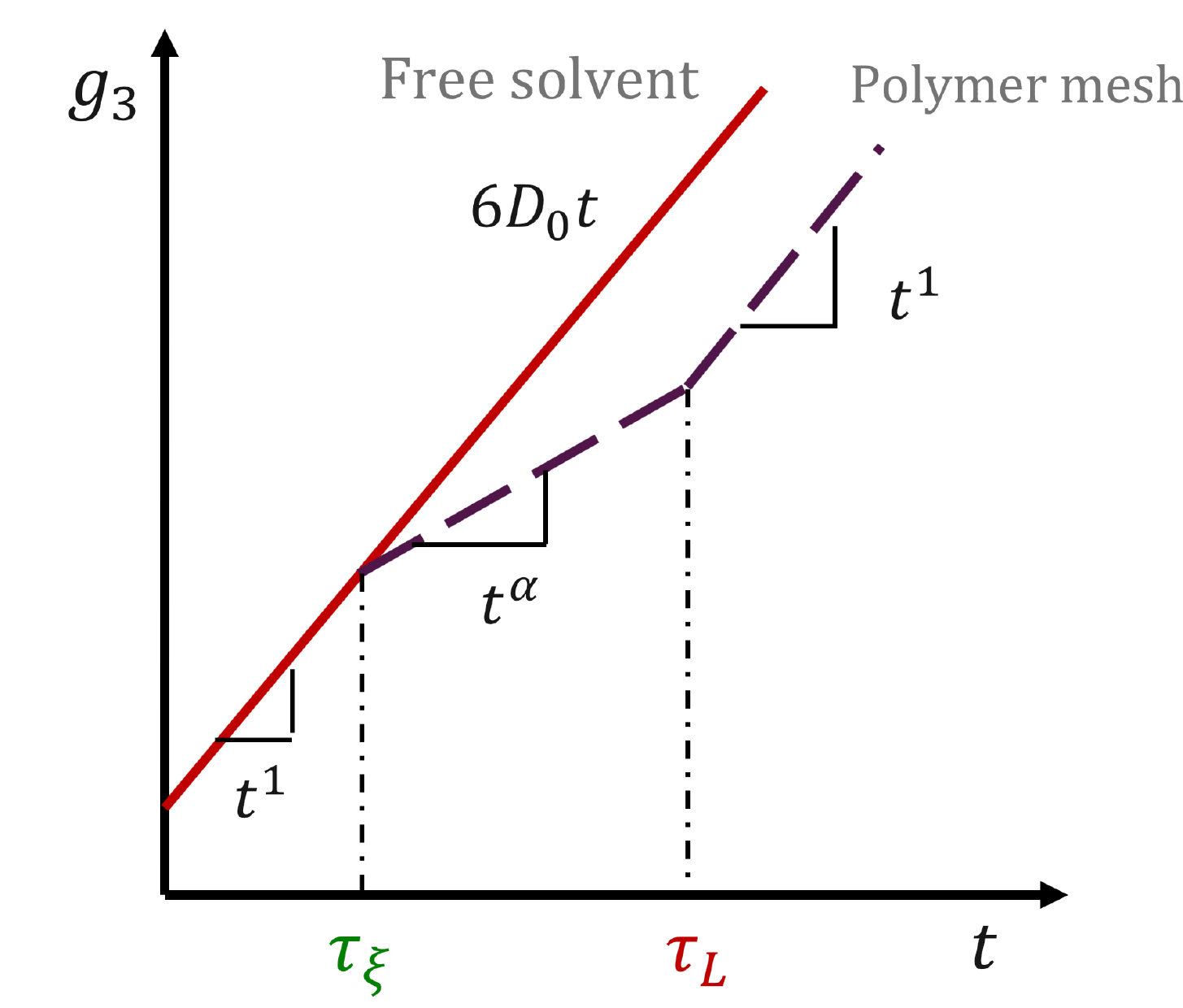}
	\caption{
		Schematic of the mean-square displacement $g_3(t)$ of a semiflexible filament as a function of time in pure solvent (solid line) and in a semidilute polymer solution (dashed line), following \citet{Cai2011}. The slopes represent the diffusive ($g_3\sim t$) and subdiffusive ($g_3\sim t^\alpha$) regimes, and $\tau_\xi$ [Eq.~\eqref{eq:tau_xi}] and $\tau_L$ [Eqs.~\eqref{eq:tauL} and~\eqref{eq:tauR}] denote the crossover times.
	}
	\label{fig:fig2}
\end{figure}

	In the absence of the background-polymer mesh, the filament exhibits normal diffusive motion and the mean-square displacement is
	\begin{equation}
		g_3(t)=6D_0t
	\end{equation}
	where $D_0$ is the dilute-solution translational diffusivity of the center of mass of the semiflexible filament, as shown by the solid line in Fig.~\ref{fig:fig2}.

	In the presence of the polymer mesh, the long-time diffusive regime is similarly described by
	\begin{equation}
		g_3(t)=6Dt
	\end{equation}
	where $D$ is the long-time translational diffusivity of the filament in the polymer solution. The particle-tracking experiments with which the simulations are compared also measure the translational (center-of-mass) diffusivity. Throughout this paper, $D_0$ and $D$ refer to center-of-mass translational diffusivities; rotational diffusion is not considered.
	
	Between the short-time and long-time diffusive regimes, the filament may exhibit subdiffusive motion (denoted by the dashed line in Fig.~\ref{fig:fig2}). This regime is characterized by
	\begin{equation}
		g_3(t)\sim t^\alpha,
		\qquad
		0<\alpha<1
	\end{equation}
	where $\alpha$ is the subdiffusive exponent. Thus, $\alpha=1$ corresponds to normal diffusion, whereas $\alpha<1$ indicates subdiffusive transport.
	
	To interpret the crossovers between these dynamical regimes, we use the scaling framework of \citet{Cai2011}, developed for spherical nanoparticles of diameter $d$ diffusing in semidilute polymer solutions. For particles of intermediate size, $\xi<d<R_g$, \citet{Cai2011} showed that the particle motion couples to the relaxation of the surrounding polymers at times longer than the correlation-blob relaxation time
	\begin{equation}
		\tau_{\xi}
		\sim
		\frac{\eta_s\xi^3}{k_{\mathrm B}T},
		\label{eq:tau_xi}
	\end{equation}
	where $\eta_s$ is the solvent viscosity and $k_{\mathrm B}T$ is the thermal energy. The resulting motion is subdiffusive, and terminal diffusion is recovered once background-polymer segments comparable in size to the particle have relaxed, which occurs at
	\begin{equation}
		\tau_d
		\sim
		\tau_{\xi}
		\left(
		\frac{d}{\xi}
		\right)^4.
	\end{equation}
	
	Since PVM and M13 are extended filaments rather than spheres, we replace the particle diameter $d$ by the filament contour length $L$. The surrounding polymer constrains the filament along its entire length, so that the filament can diffuse freely only once the polymer has relaxed over a region as long as the filament itself. For $\xi<L<R_{g,0}$, which holds for PVM over the concentration range considered, the terminal relaxation time is then estimated as
	\begin{equation}
		\tau_L
		\sim
		\tau_{\xi}
		\left(
		\frac{L}{\xi}
		\right)^4.
		\label{eq:tauL}
	\end{equation}
	For M13, however, $L>R_{g,0}$, and replacing $d$ by $L$ would require polymer relaxation on a length scale larger than an individual background chain. When the filament is longer than the background chains, terminal diffusion is instead expected to require relaxation of the surrounding chains over their full size. The longest relaxation time of a background chain in the semidilute solution follows from the blob picture~\citep{Rubinstein2003,Cai2011}. Each chain can be viewed as a sequence of $n_\xi=N_b/g$ correlation blobs of size $\xi$, where $g$ is the number of monomers per blob. Inside a correlation blob, excluded-volume and hydrodynamic interactions are unscreened and the blob relaxes in time $\tau_\xi$; on length scales larger than $\xi$, both interactions are screened, so the chain of blobs is ideal, with $R_g^2\simeq\xi^2 n_\xi$, and relaxes by Rouse dynamics, with $\tau_R\simeq\tau_\xi n_\xi^2$. Eliminating $n_\xi$ gives
	\begin{equation}
		\tau_{R}
		\sim
		\tau_{\xi}
		\left(
		\frac{R_{g}}{\xi}
		\right)^4,
		\label{eq:tauR}
	\end{equation}
	where $R_g$ is the radius of gyration of the background chain at concentration $c$, given by Eq.~\eqref{eq:Rg_semidilute}, and terminal diffusion of M13 is expected at times greater than $\tau_R$. The applicability of these estimates to semiflexible filaments is assessed in Sec.~\ref{sec:sfg} by comparing them with the crossovers in the simulated mean-square displacement.

\subsection{Mapping experimental length and time scales}
\label{sec:mapping_scales}

	The simulations themselves are carried out in Hookean units, with lengths
	and times expressed in terms of $l_H$ and $\lambda_H$
	(Sec.~\ref{sec:governing_equations}). However, for comparison with experiment the
	simulation results and the experimental data are both rescaled by
	quantities intrinsic to the filament. Lengths are normalized by the
	equilibrium end-to-end distance of the semiflexible filament, $\bar{R}_e$,
	and times by its characteristic diffusion time $\tau_D$, defined below. In
	the simulations, $\bar{R}_e$ is obtained in units of $l_H$ directly from
	equilibrated configurations. For the experiments, the experimental
	end-to-end distance, $\bar{R}_e^{\mathrm{exp}}$, is calculated from the
	experimentally reported contour length $L$ and persistence length $l_p$
	using the Kratky--Porod (wormlike-chain) expression,
	\begin{equation}
		\left(\bar{R}_e^{\mathrm{exp}}\right)^2
		=
		2Ll_p
		\left[
		1-\frac{l_p}{L}
		\left(
		1-\exp\left(-\frac{L}{l_p}\right)
		\right)
		\right].
		\label{eq:Re_exp}
	\end{equation}
	The simulated and experimental end-to-end distances used for the two
	semiflexible filaments are summarized in Table~\ref{tab:time_scale_mapping}.

\begin{table}[!b]
	\centering
	\setlength{\tabcolsep}{1.6pt}
	\small
	\caption{
		Diffusion coefficients and characteristic diffusion times of PVM and M13 in pure solvent, in the absence of background polymers ($N_b=0$). $\bar{R}_e$ is the simulated equilibrium end-to-end distance and $\bar{R}_e^{\mathrm{exp}}$ the experimental value from Eq.~\eqref{eq:Re_exp}. $D_0^{\mathrm{exp}}$ is taken from \citet{Smith2021}, and $\tau_D^{\mathrm{exp}}$ follows from Eq.~\eqref{eq:tauD_exp}. Simulation values $D_0^{\mathrm{sim}}$ and $\tau_D^{\mathrm{sim}}$ are reported for $h^*=0.2$ and $h^*=0.3$.
	}
	\label{tab:time_scale_mapping}
	\begin{tabular}{lccccccc}
		\hline
		Filament & $h^*$ &
		$\bar{R}_e$ &
		$\bar{R}_e^{\mathrm{exp}}$ &
		$D_0^{\mathrm{exp}}$ &
		$\tau_D^{\mathrm{exp}}$ &
		$D_0^{\mathrm{sim}}$ & $\tau_D^{\mathrm{sim}}$ \\
		& &
		($l_H$) & (nm) &
		($\mu{\rm m}^2/{\rm s}$) & (s) &
		($l_H^2/\lambda_H$) & ($\lambda_H$) \\
		\hline
		PVM & 0.2 & 7.39 & 196.7 & 1.63  & 0.0238 & 0.09745 & 560.6 \\
		PVM & 0.3 & 7.39 & 196.7 & --    & --     & 0.1039  & 525.2 \\
		M13 & 0.2 & 31.33 & 837.3 & 1.57  & 0.4463 & 0.03432 & 28614.2 \\
		M13 & 0.3 & 31.33 & 837.3 & --    & --     & 0.0381  & 25774.3 \\
		\hline
	\end{tabular}
\end{table}

\begin{figure*}[t]
	\centering
	\includegraphics[width=0.40\textwidth]{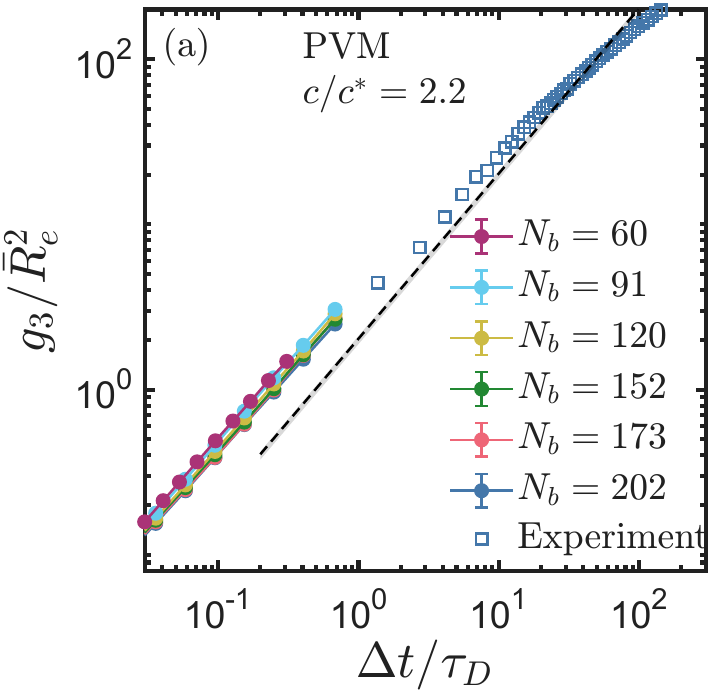}
	\hspace{0.05\textwidth}
	\includegraphics[width=0.40\textwidth]{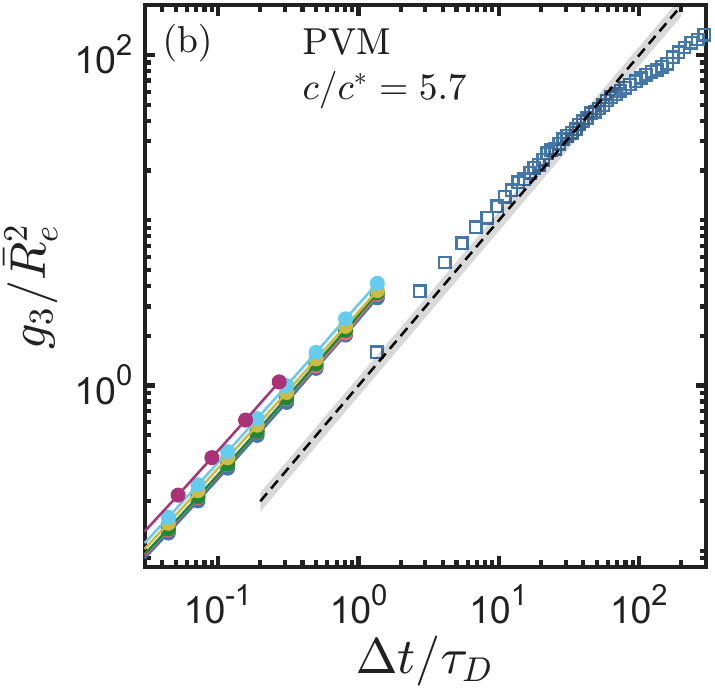}\\[0.5em]
	\includegraphics[width=0.40\textwidth]{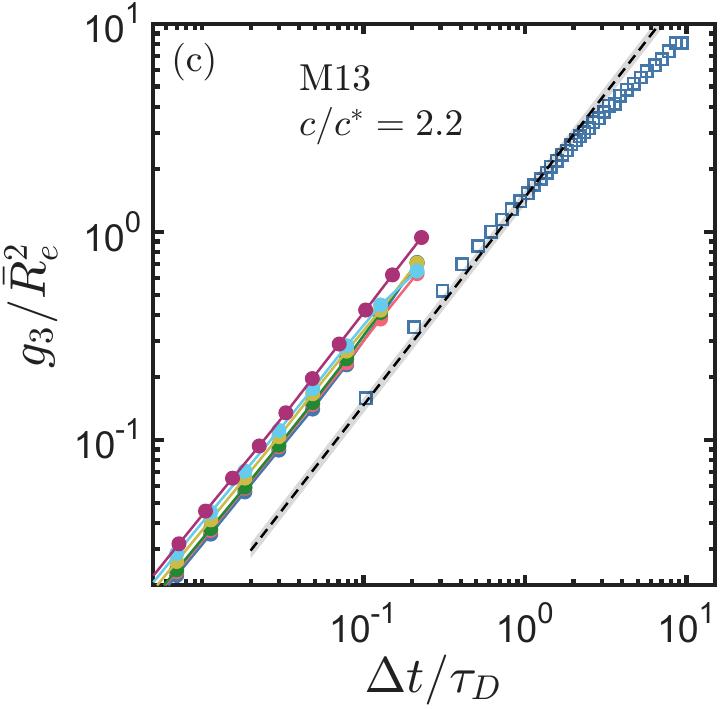}
	\hspace{0.05\textwidth}
	\includegraphics[width=0.40\textwidth]{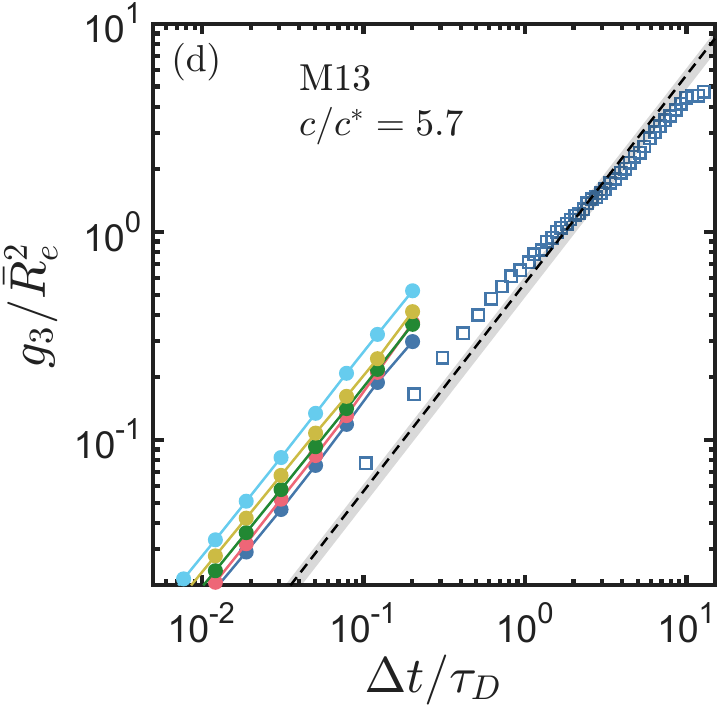}
	\caption{
		Nondimensional mean-square displacement $g_3/\bar{R}_e^2$ as a function of $\Delta t/\tau_D$ for (a),(b) PVM and (c),(d) M13 at concentrations $c/c^*=2.2$ [(a),(c)] and $c/c^*=5.7$ [(b),(d)], with $h^*=0.2$. Filled symbols joined by lines are simulations with background-chain discretizations $N_b=60$, 91, 120, 152, 173, and 202, as indicated in the legend. Hollow squares are experimental data from \citet{Smith2021}. The dashed lines represent $g_3/\bar{R}_e^2=6\,(D/D_0)\,(\Delta t/\tau_D)$ evaluated with the experimental diffusivity $D$ reported by \citet{Smith2021}, and the shaded bands denote its reported uncertainty.
	}
	\label{fig:fig3}
\end{figure*}
	
	The simulation time scales were mapped onto experimental observations by defining the characteristic diffusion time
	of the filament as
	\begin{equation}
		\tau_D
		=
		\frac{\bar{R}_e^2}{D_0},
	\end{equation}
	where $D_0$ is the dilute-solution diffusivity. For the simulations, $D_0$ is measured from the long-time
	mean-square displacement in the absence of background polymers. The corresponding
	experimental diffusion time is calculated as
	\begin{equation}
		\tau_D^{\mathrm{exp}}
		=
		\frac{\left(\bar{R}_e^{\mathrm{exp}}\right)^2}
		{D_0^{\mathrm{exp}}},
		\label{eq:tauD_exp}
	\end{equation}
	where $D_0^{\mathrm{exp}}$ is obtained from \citet{Smith2021}.
	
    \citet{Smith2021} imaged fluorescently labeled viruses by fluorescence microscopy at $20$ frames per second, with the focal plane positioned at least $20~\mu$m from the bottom surface of the sample chamber. Since the viruses are smaller than the optical diffraction limit, their centroids were tracked rather than their shapes resolved. From these trajectories they reported the one-dimensional mean-square displacement, $\langle\Delta x^2\rangle$, obtaining $D_0^{\mathrm{exp}}$ from $\langle\Delta x^2\rangle=2D_0^{\mathrm{exp}}t$. The simulated $g_3$, in contrast, is the three-dimensional center-of-mass mean-square displacement. For isotropic Brownian motion, $\langle\Delta r^2\rangle=3\langle\Delta x^2\rangle$, so the experimental mean-square displacements are multiplied by a factor of three before comparison with $g_3$; the diffusivities themselves require no conversion.
	
	The resulting dilute-solution diffusion coefficients and characteristic diffusion times
	for both values of the hydrodynamic interaction parameter, $h^*=0.2$ and
	$h^*=0.3$, are given in Table~\ref{tab:time_scale_mapping}. These values
	were obtained for filaments represented by $N_b^f=3$ beads for PVM and
	$N_b^f=10$ beads for M13, in the infinitely dilute limit with no background
	chains present ($N_b=0$), so that each filament diffuses in pure solvent. The
	characteristic diffusion time provides the time-scale mapping used for
	comparison between simulation and experiment. The data in
	Table~\ref{tab:time_scale_mapping} are used only to nondimensionalize the
	respective times, lengths and diffusivities. They are obtained solely from
	the filaments in pure solvent, and no simulation parameter is adjusted to
	match the mean-square displacements or long-time diffusivities measured
	by \citet{Smith2021}, with which the
	simulations are compared in Sec.~\ref{sec:virus_results}.

\section{Results and Discussion}
\label{sec:virus_results}

\subsection{Mean-square displacement}

We first compare the simulated mean-square displacement, $g_3(t)$, of PVM and M13 with the experimental measurements of \citet{Smith2021} at the same reduced background-polymer concentrations. Figure~\ref{fig:fig3} shows $g_3/\bar{R}_e^2$ as a function of $\Delta t/\tau_D$ at $c/c^*=2.2$ and $5.7$, for background-chain discretizations $N_b=60$--$202$, using the length and time mappings established above, with the simulated filaments having the same $L$ and $l_p$ as the experimental viruses.

For both filaments and at both concentrations, the simulated mean-square displacement remains systematically higher than the experimental data, indicating that the simulated filaments diffuse faster than the measured ones. As $N_b$ is increased while the equilibrium polymer dimensions and concentration are kept approximately fixed, $g_3(t)$ decreases progressively and shifts toward the experimental measurements. However, even at the finest discretization accessible in the present simulations, $N_b=202$, the simulated $g_3(t)$ remains well above the experimental data. 

Note that in all panels of Fig.~\ref{fig:fig3}, the simulated $g_3(t)$ ends at shorter times than the experimental data, for the same reason in every case: simulations with finely discretized background chains are the most expensive, and could not be run for longer production times with the available computational resources. In addition, $g_3$ is computed by averaging over multiple time origins along each trajectory, and as the lag time approaches the length of the trajectory, fewer time origins are available for this averaging, so that the statistical error in $g_3$ becomes large. The simulated $g_3$ is therefore reported only up to lag times at which it can be determined reliably for every $N_b$. As will be seen later, the duration of the simulations is sufficient to compare computed diffusivities with experimental data.

\begin{figure}[tb]
	\centering
	\includegraphics[width=\columnwidth]{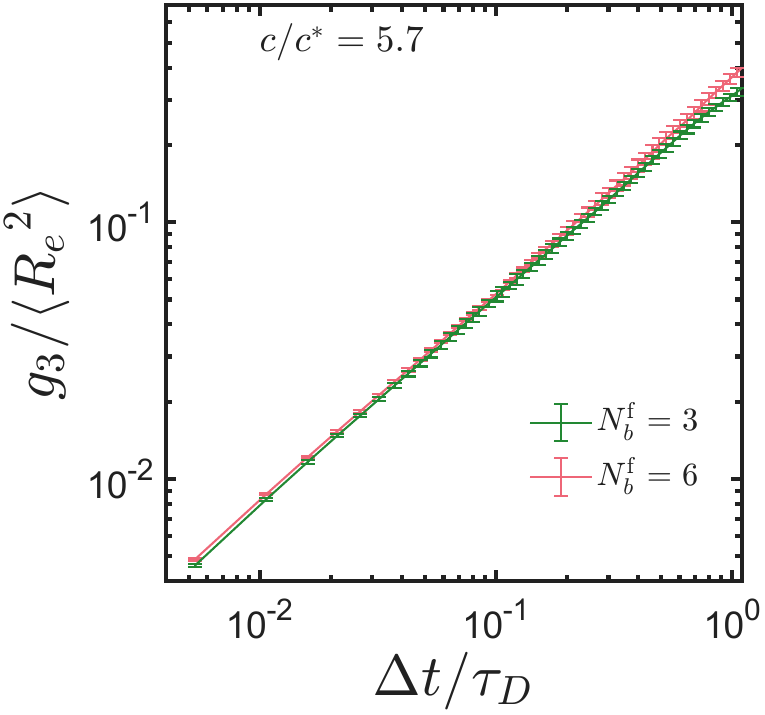}
	\caption{
		Nondimensional mean-square displacement $g_3/\bar{R}_e^2$ as a function of $\Delta t/\tau_D$ for PVM represented by $N_b^f=3$ and $N_b^f=6$ beads, as indicated in the legend, at $c/c^*=5.7$, with $N_b=60$ and $h^*=0.2$.
	}
	\label{fig:Nbf}
\end{figure}

To verify that the dependence on  $N_b$ arises from the background chains rather than from the representation of the filament, the number of filament beads was also varied. Figure~\ref{fig:Nbf} shows $g_3/\bar{R}_e^2$ for PVM represented by $N_b^f=3$ and $N_b^f=6$ beads, with $N_b=60$ and $c/c^*=5.7$. The contour length and stiffness ratio $L/l_p$ of the filament were held fixed, so that the spring rest length $\sigma_{\!f}=L/(N_b^f-1)$ decreases as $N_b^f$ increases. The two curves collapse within statistical uncertainty over the entire time window, with only a slight deviation at the longest times, $\Delta t/\tau_D\approx1$. The discretization of the filament therefore has no appreciable influence on its dynamics, which are instead controlled by its interaction with the surrounding background chains.

The discrepancy with experiment is therefore systematic and is associated with the discretization of the background polymer. Since the equilibrium size and concentration of the background polymer are held fixed while $N_b$ is varied, the decrease in $g_3(t)$ with increasing $N_b$ reflects a dependence of the filament dynamics on how finely the background chains are resolved.

\subsection{Successive fine-graining}
\label{sec:sfg}

	To remove this dependence on $N_b$, we apply the successive fine-graining procedure, developed previously to predict universal behavior in polymer solutions~\citep{Pham2008,Prabhakar2004,Sunthar2005,Sasmal2017,Jain2012,Varakhedkar2026}, and extrapolate the finite-chain dynamics to the limit $N_b\rightarrow\infty$, in which the dependence of a macroscopic property on the chain discretization vanishes.
	
	The leading order finite-$N_b$ correction is expected to scale as $N_b^{-1/2}$, which follows from the scaling of the leading order corrections to the long-chain limit in polymer dynamics~\citep{Ottinger1987,Prakash1997,Ottinger1989}. We therefore use $1/\sqrt{N_b}$ as the extrapolation variable. At sufficiently large $N_b$, the leading correction gives an approximately linear dependence, $g_3/\bar{R}_e^2 = A+B\,N_b^{-1/2}$, where $A$ is the successive fine-graining extrapolated value corresponding to $N_b\rightarrow\infty$. The approximately linear behavior is restricted to the finer discretizations, while the coarser chains can deviate systematically from this relation because higher-order finite-$N_b$ corrections become increasingly important. Consequently, the extrapolation is performed over the range of sufficiently large $N_b$ for which the leading-order scaling is established. The uncertainty in the extrapolated intercept is obtained from the least-squares regression, accounting for the statistical uncertainties of the individual simulation data points~\citep{Press1992}.
	
\begin{figure*}[p]
	\centering
	\includegraphics[width=0.49\textwidth,height=0.25\textheight,keepaspectratio]{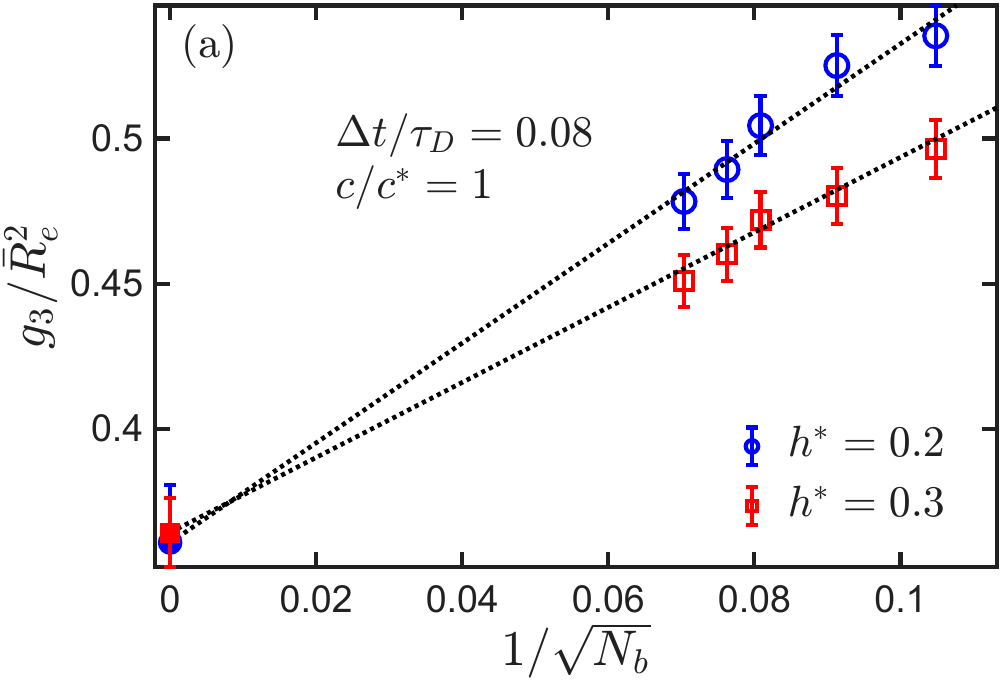}
	\hfill
	\includegraphics[width=0.49\textwidth,height=0.25\textheight,keepaspectratio]{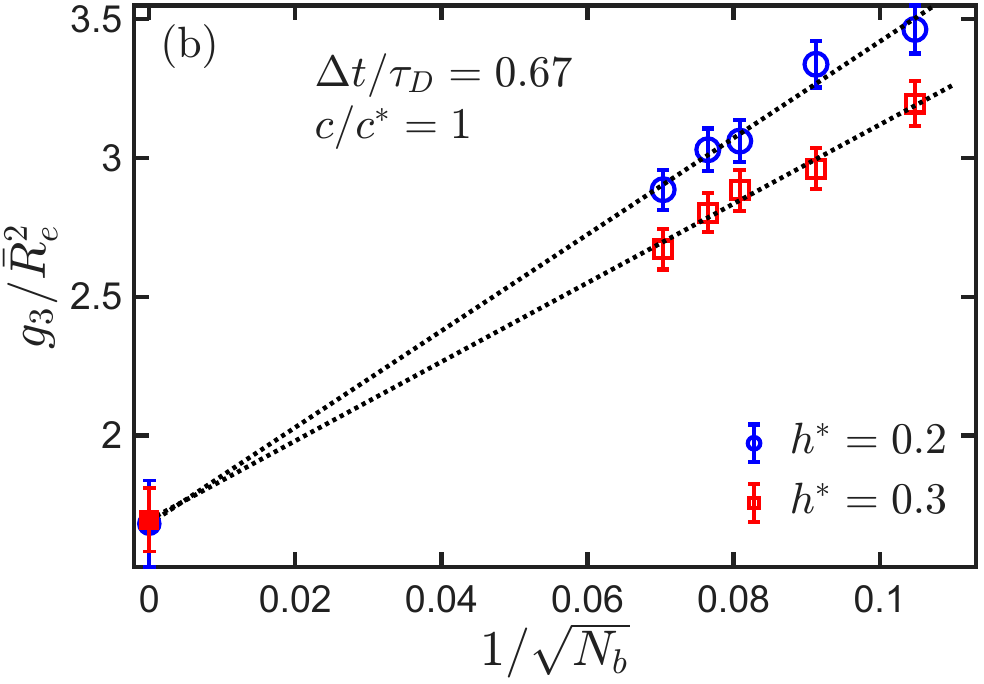}\\[0.5em]
	\includegraphics[width=0.49\textwidth,height=0.25\textheight,keepaspectratio]{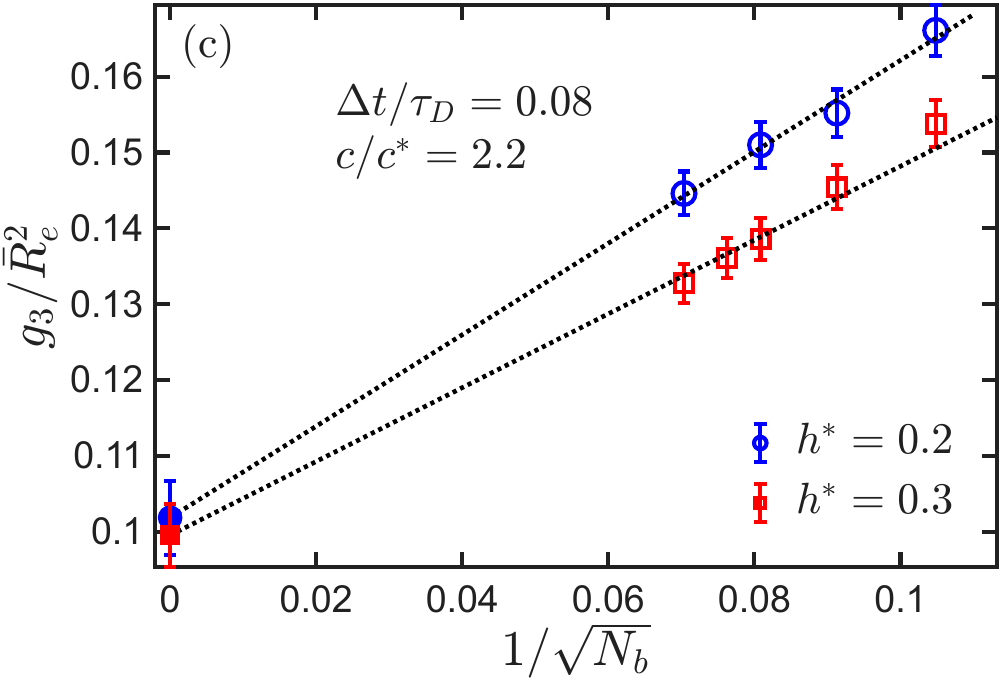}
	\hfill
	\includegraphics[width=0.49\textwidth,height=0.25\textheight,keepaspectratio]{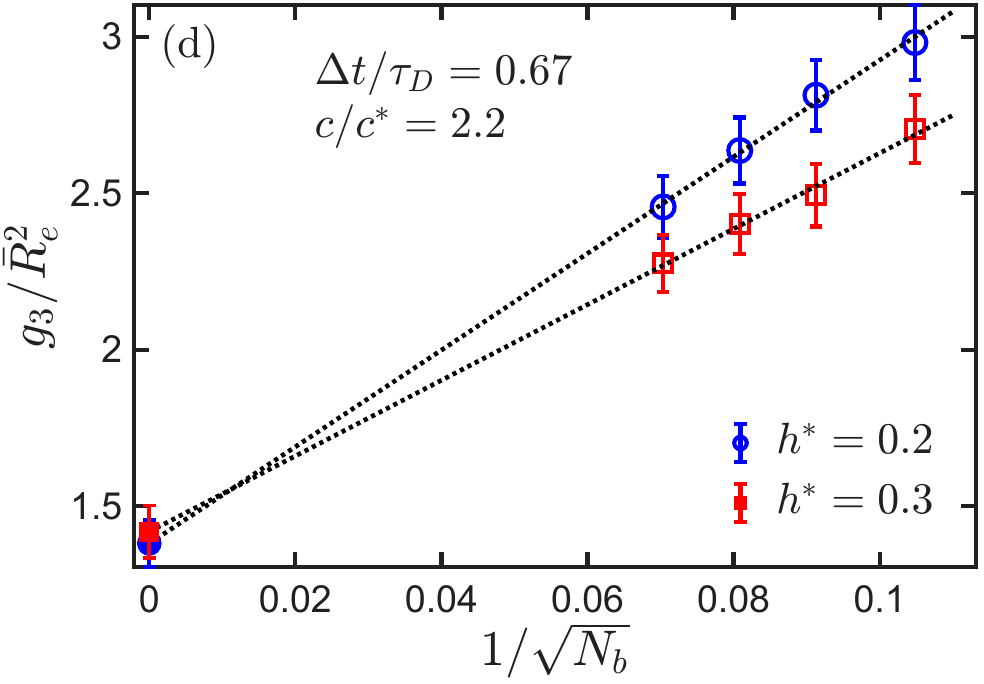}\\[0.5em]
	\includegraphics[width=0.49\textwidth,height=0.25\textheight,keepaspectratio]{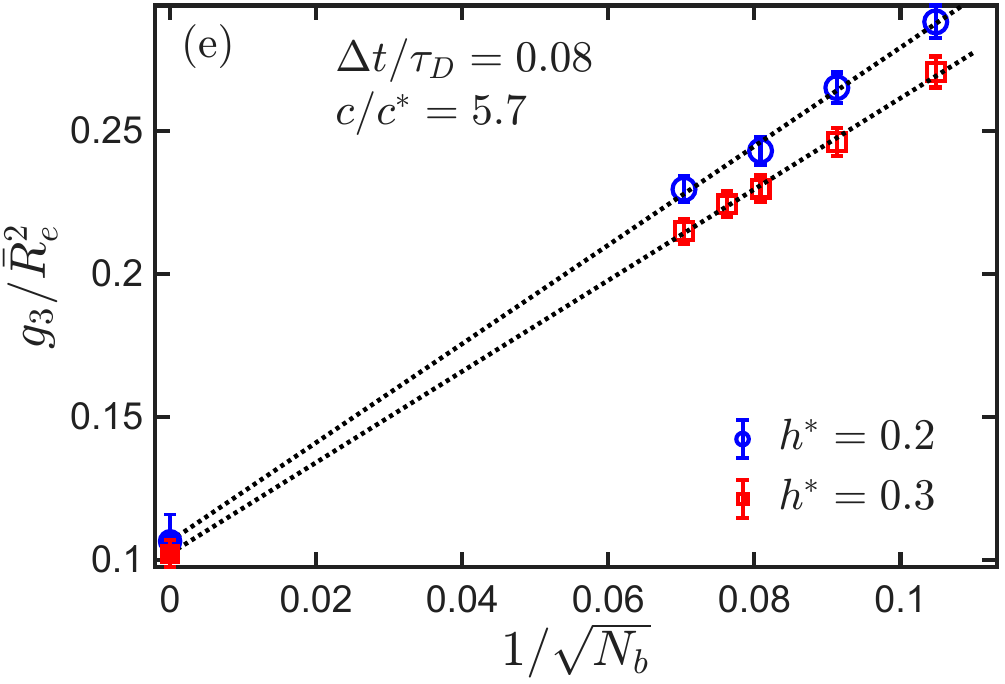}
	\hfill
	\includegraphics[width=0.49\textwidth,height=0.25\textheight,keepaspectratio]{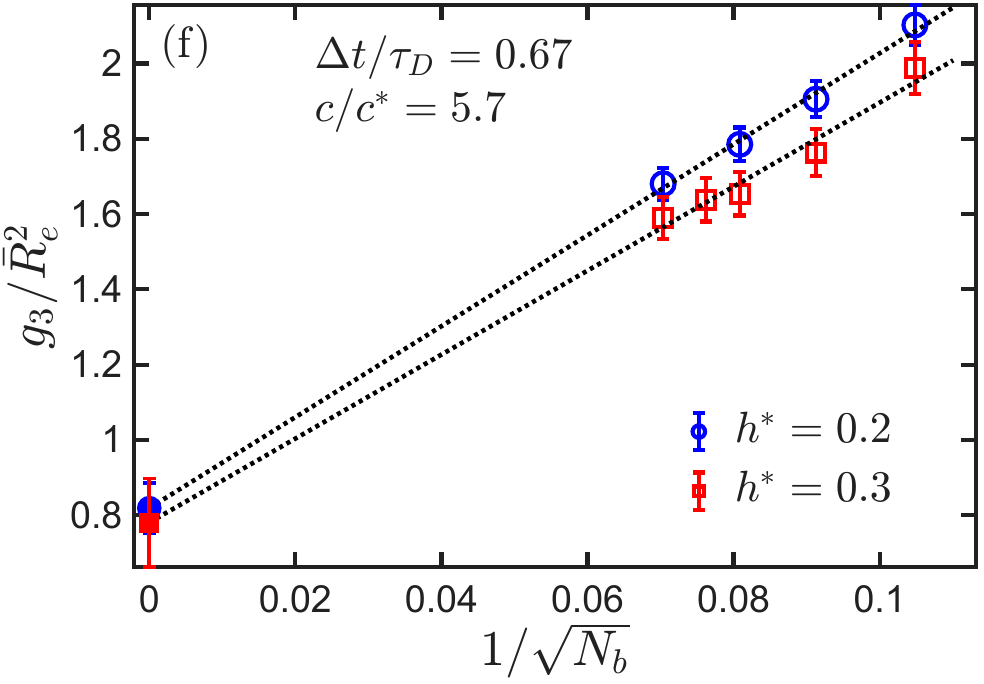}
	\caption{
		Successive fine-graining extrapolation of $g_3/\bar{R}_e^2$ for PVM, plotted as a function of $1/\sqrt{N_b}$ at $\Delta t/\tau_D=0.08$ [(a),(c),(e)] and $\Delta t/\tau_D=0.67$ [(b),(d),(f)], for concentrations $c/c^*=1$ [(a),(b)], $c/c^*=2.2$ [(c),(d)], and $c/c^*=5.7$ [(e),(f)]. Hollow circles and hollow squares are simulations at $h^*=0.2$ and $h^*=0.3$, respectively, for $N_b=91$--$202$. The dotted lines are linear fits, and the filled symbols at $1/\sqrt{N_b}=0$ are the extrapolated values in the limit $N_b\rightarrow\infty$.
	}
	\label{fig:fig4}
\end{figure*}

\begin{figure*}[p]
	\centering
	\includegraphics[width=0.49\textwidth,height=0.25\textheight,keepaspectratio]{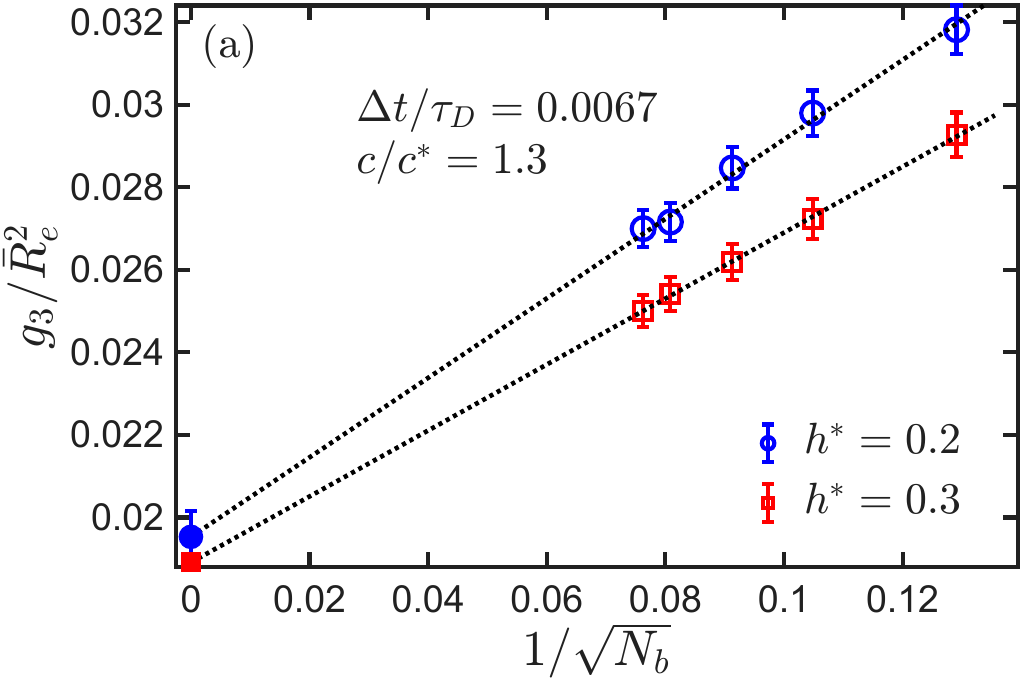}
	\hfill
	\includegraphics[width=0.49\textwidth,height=0.25\textheight,keepaspectratio]{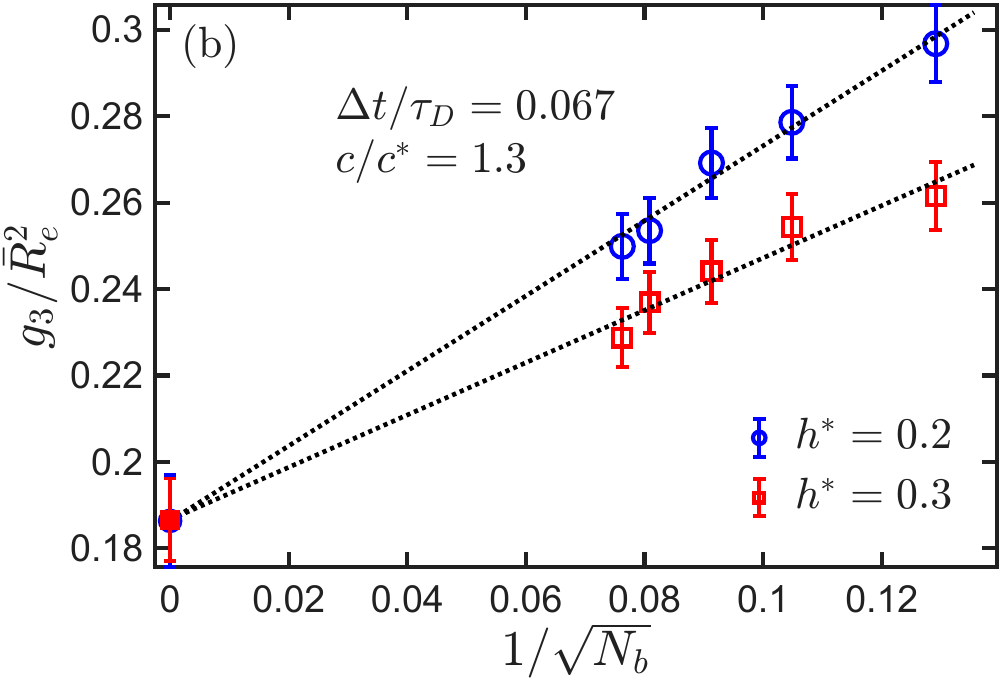}\\[0.5em]
	\includegraphics[width=0.49\textwidth,height=0.25\textheight,keepaspectratio]{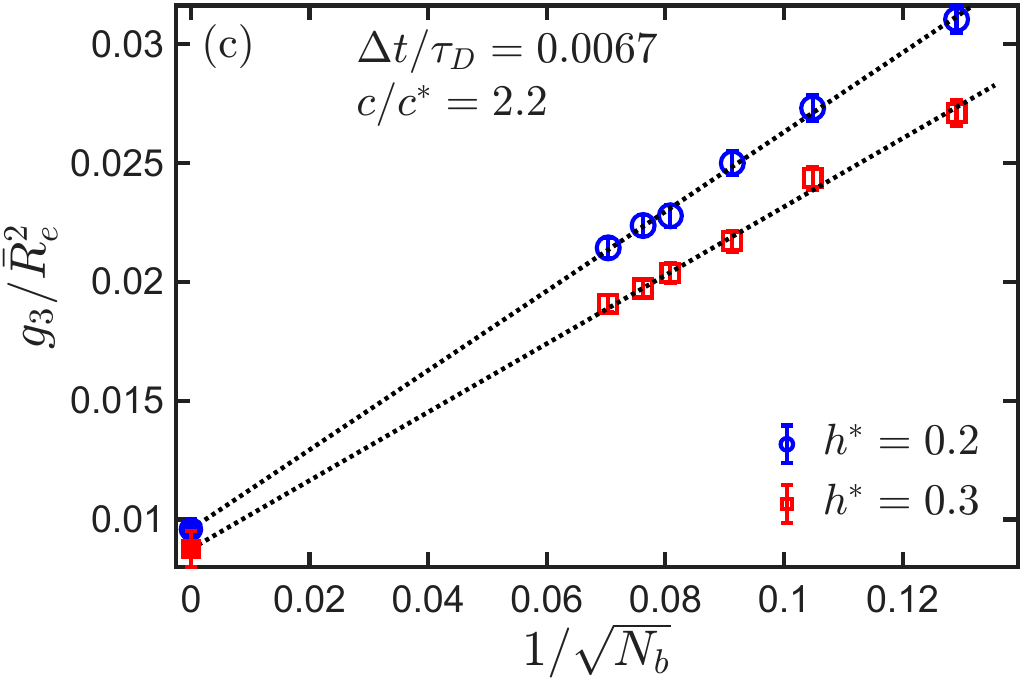}
	\hfill
	\includegraphics[width=0.49\textwidth,height=0.25\textheight,keepaspectratio]{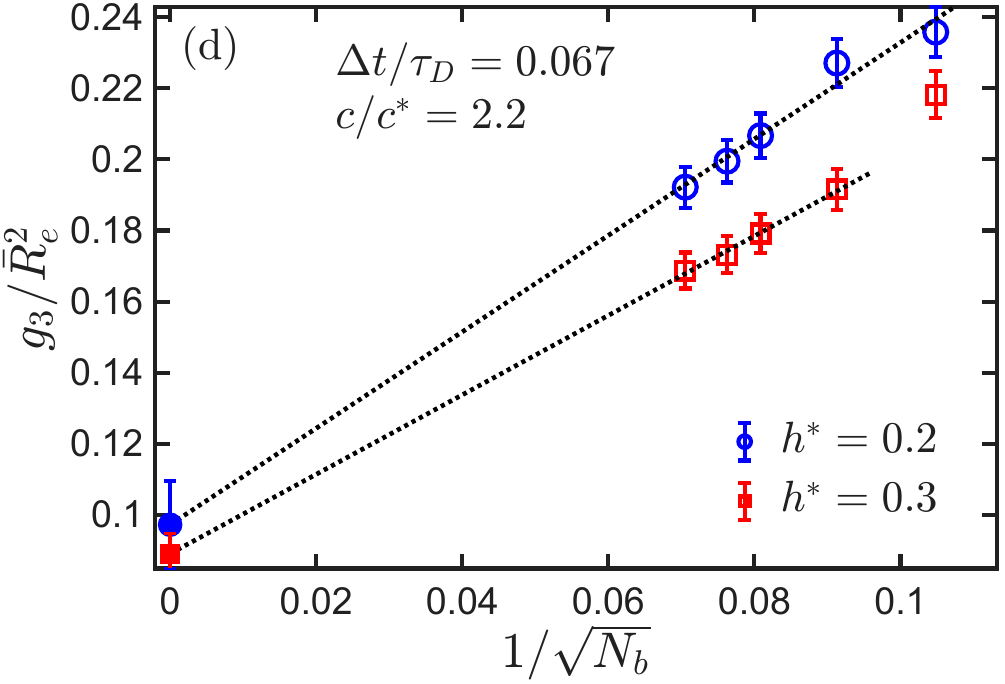}\\[0.5em]
	\includegraphics[width=0.49\textwidth,height=0.25\textheight,keepaspectratio]{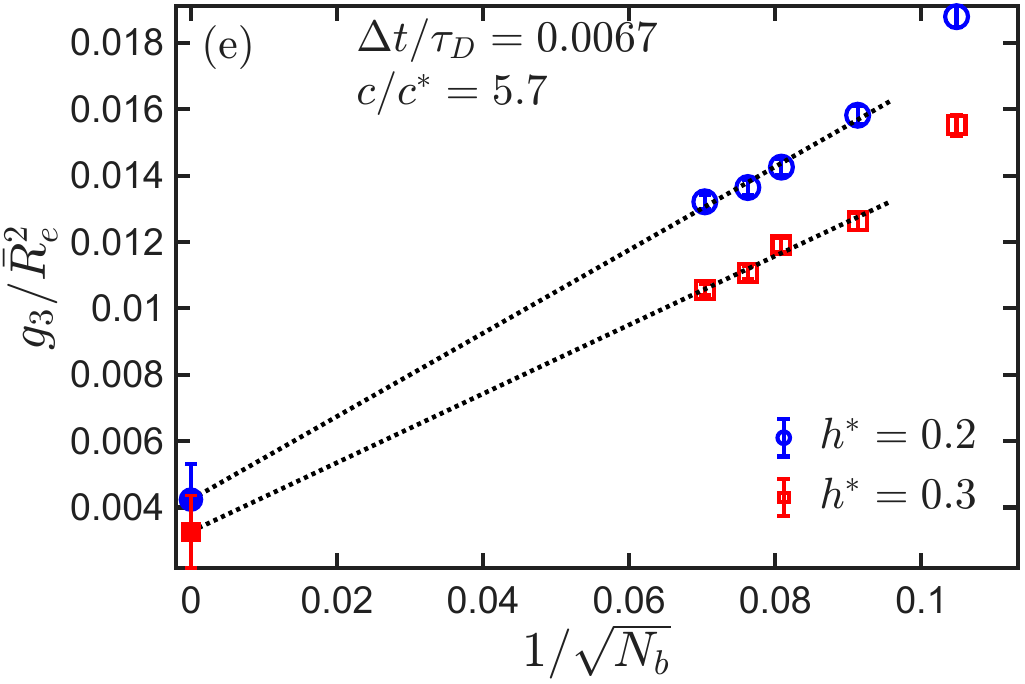}
	\hfill
	\includegraphics[width=0.49\textwidth,height=0.25\textheight,keepaspectratio]{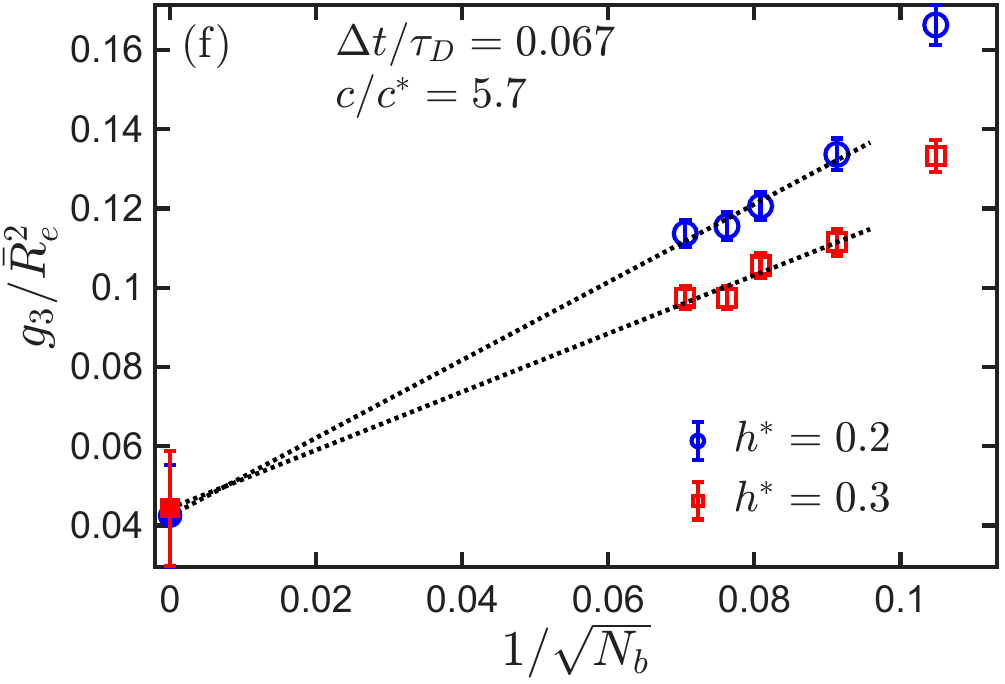}
	\caption{
		Successive fine-graining extrapolation of $g_3/\bar{R}_e^2$ for M13, plotted as a function of $1/\sqrt{N_b}$ at $\Delta t/\tau_D=0.0067$ [(a),(c),(e)] and $\Delta t/\tau_D=0.067$ [(b),(d),(f)], for concentrations $c/c^*=1.3$ [(a),(b)], $c/c^*=2.2$ [(c),(d)], and $c/c^*=5.7$ [(e),(f)]. Hollow circles and hollow squares are simulations at $h^*=0.2$ and $h^*=0.3$, respectively, for $N_b=91$--$202$. The dotted lines are linear fits, and the filled symbols at $1/\sqrt{N_b}=0$ are the extrapolated values in the limit $N_b\rightarrow\infty$.
	}
	\label{fig:fig5}
\end{figure*}

	Figures~\ref{fig:fig4} and~\ref{fig:fig5} show this procedure for PVM and M13, respectively. For each filament, $g_3/\bar{R}_e^2$ is plotted against $1/\sqrt{N_b}$ at two times, $\Delta t/\tau_D=0.08$ and $0.67$ for PVM and $\Delta t/\tau_D=0.0067$ and $0.067$ for M13, at $c/c^*=1$ (PVM) or $1.3$ (M13), and $2.2$ and $5.7$ for both viruses, with independent extrapolations performed for $h^*=0.2$ and $0.3$. For both filaments, the finer discretizations approach an approximately linear dependence on $1/\sqrt{N_b}$, and the extrapolations obtained independently for the two values of $h^*$ converge to the same $N_b\rightarrow\infty$ value within the associated uncertainties at all times and concentrations shown. Successive fine-graining therefore removes the dependence of the dynamics on the background-chain discretization, while the agreement between the two values of $h^*$ indicates that the extrapolated dynamics are also insensitive, within the statistical uncertainty, to the hydrodynamic interaction parameter, and are consequently universal. The filled symbols at $1/\sqrt{N_b}=0$ are the unique universal values used in the subsequent analysis for comparison with experimental data.

\begin{figure*}[p]
	\centering
	\includegraphics[width=0.45\textwidth,height=0.36\textheight,keepaspectratio]{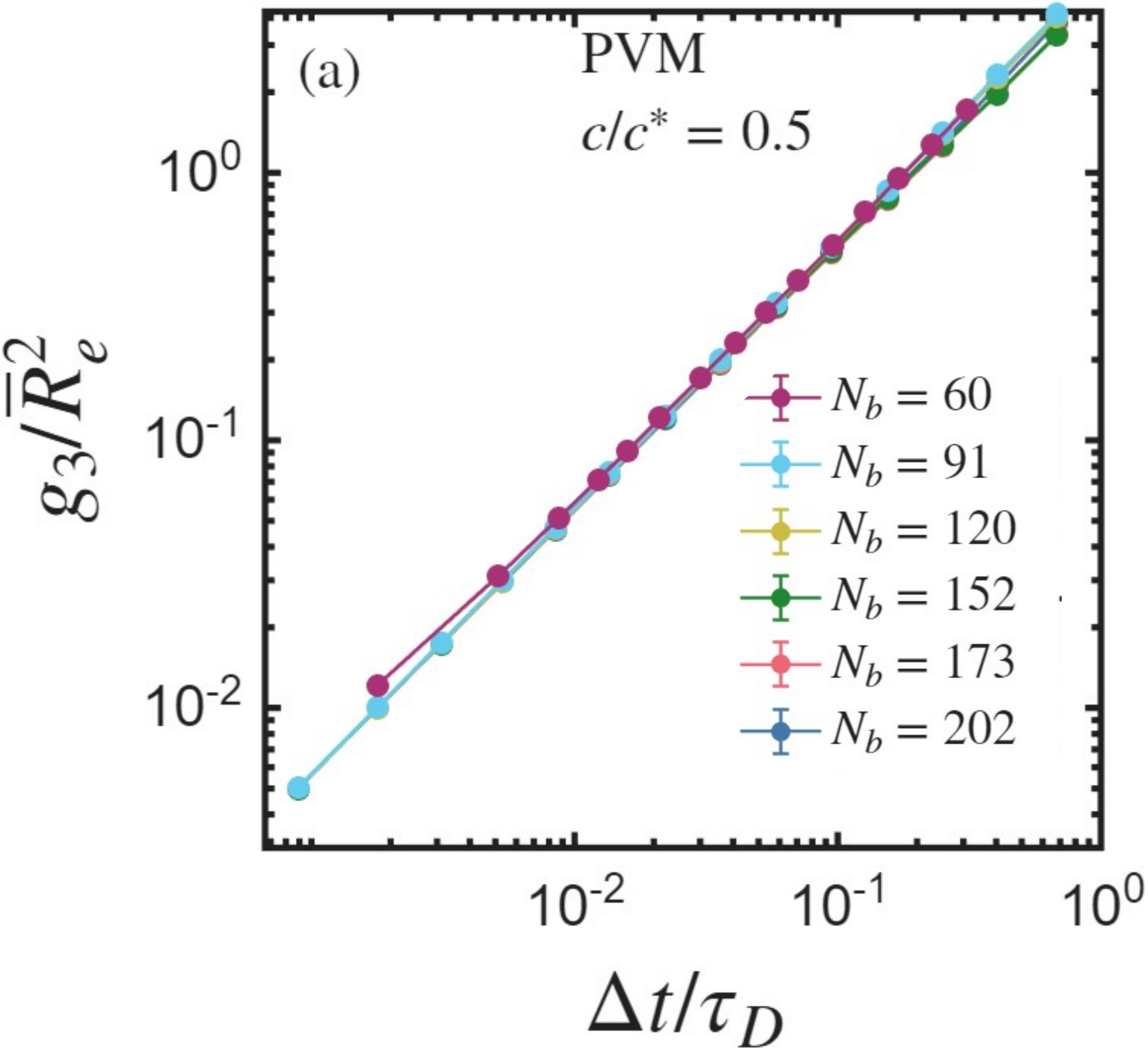}
	\hfill
	\includegraphics[width=0.45\textwidth,height=0.36\textheight,keepaspectratio]{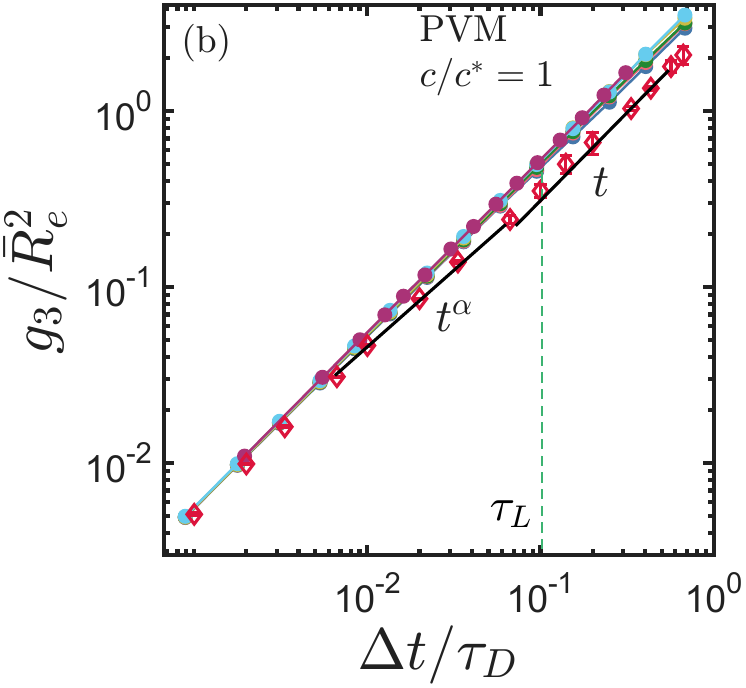}\\[0.5em]
	\includegraphics[width=0.45\textwidth,height=0.36\textheight,keepaspectratio]{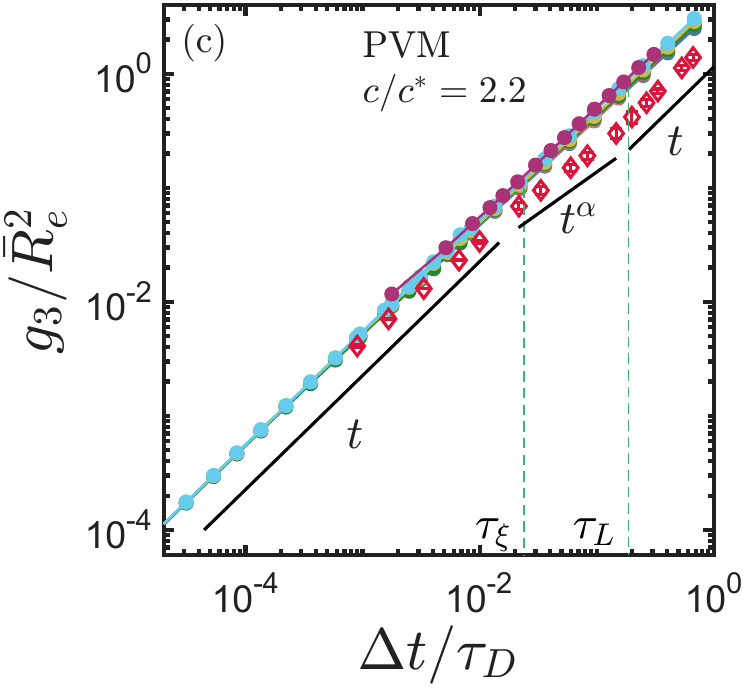}
	\hfill
	\includegraphics[width=0.45\textwidth,height=0.36\textheight,keepaspectratio]{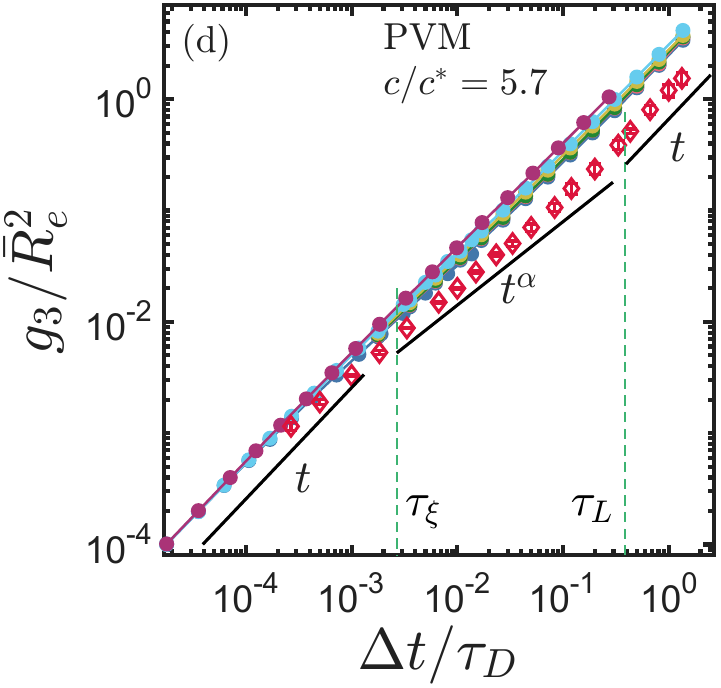}
	\caption{
		Nondimensional mean-square displacement $g_3/\bar{R}_e^2$ of PVM as a function of $\Delta t/\tau_D$ for $h^*=0.2$ at concentrations (a) $c/c^*=0.5$, (b) $c/c^*=1$, (c) $c/c^*=2.2$, and (d) $c/c^*=5.7$. Filled circles joined by lines are simulations with $N_b=60$--$202$, as indicated in the legend in (a). Hollow diamonds are the successive fine-graining extrapolated values in the limit $N_b\rightarrow\infty$, obtained as the mean of the extrapolations at $h^*=0.2$ and $0.3$; no extrapolation is performed in (a), where the finite-$N_b$ curves collapse onto one another. Here, the slopes represent the diffusive ($g_3\sim t$) and subdiffusive ($g_3\sim t^\alpha$) regimes. The vertical dashed lines in (c) and (d) indicate $\tau_\xi/\tau_D$ and $\tau_L/\tau_D$, and that in (b) indicates $\tau_L/\tau_D$, from Table~\ref{tab:crossover_PVM}.
	}
	\label{fig:PVM_g3_h02}
\end{figure*}

\begin{figure*}[p]
	\centering
	\includegraphics[width=0.49\textwidth,height=0.36\textheight,keepaspectratio]{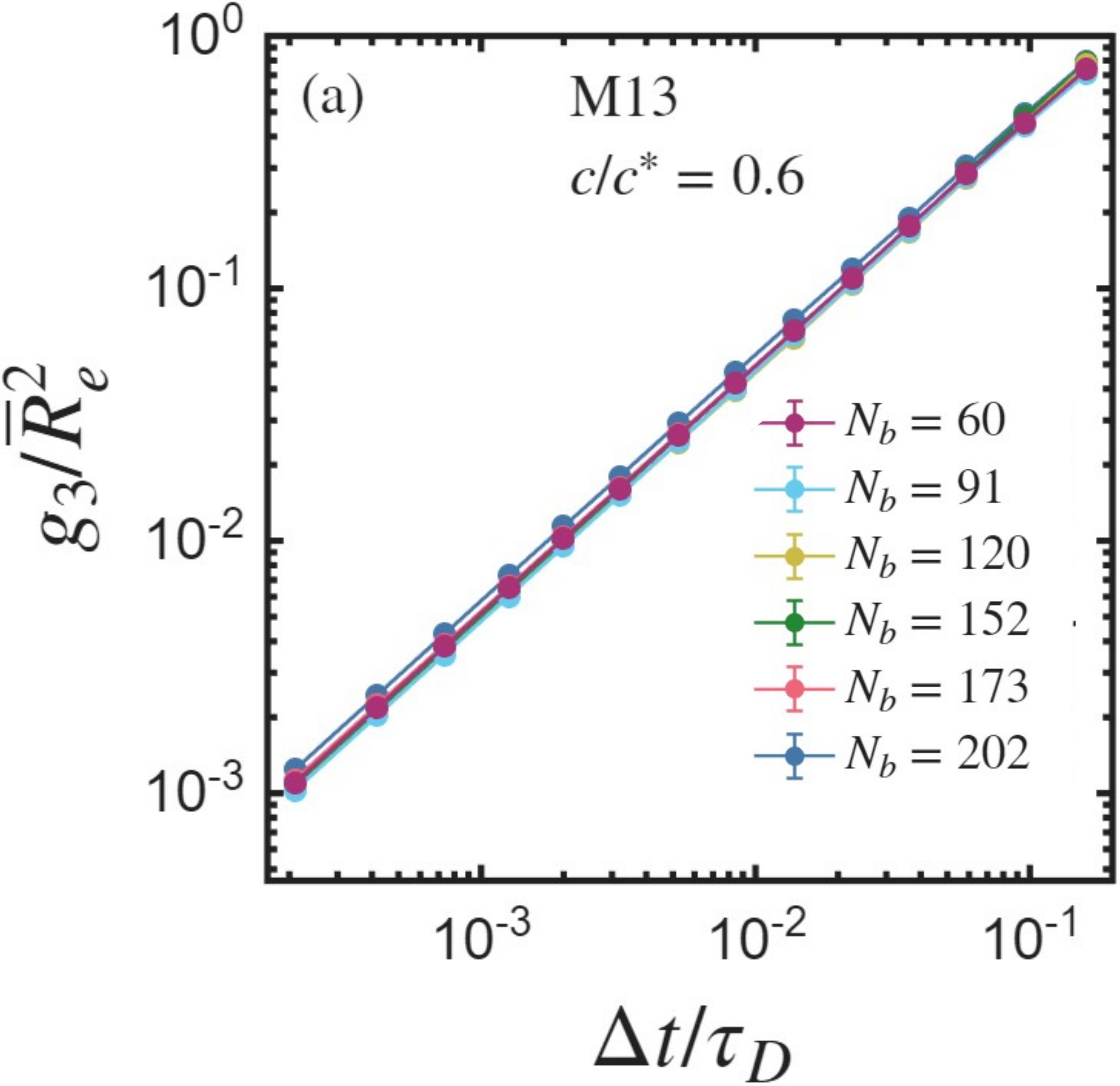}
	\hfill
	\includegraphics[width=0.49\textwidth,height=0.36\textheight,keepaspectratio]{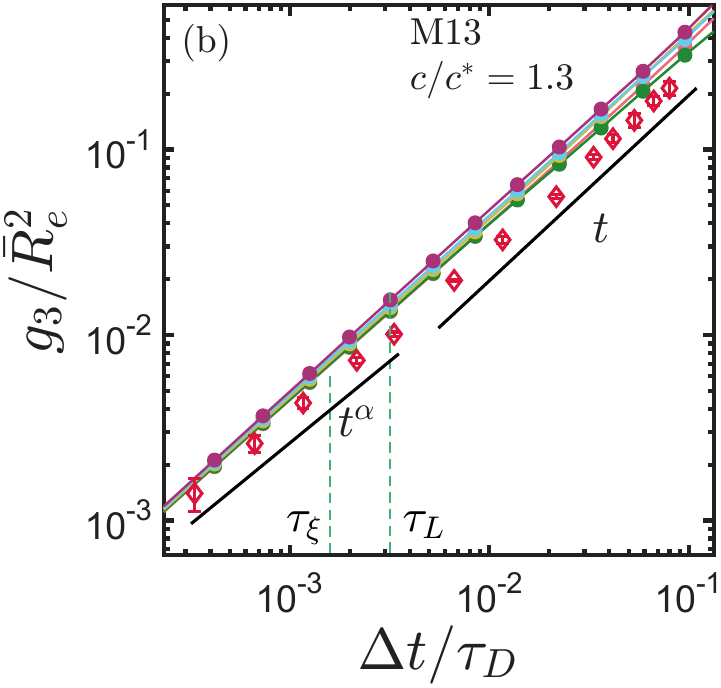}\\[0.5em]
	\includegraphics[width=0.49\textwidth,height=0.36\textheight,keepaspectratio]{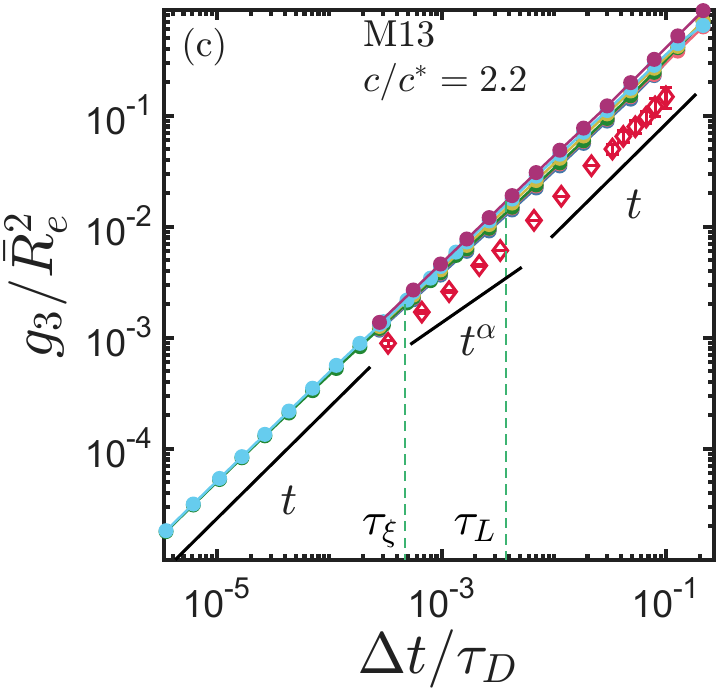}
	\hfill
	\includegraphics[width=0.49\textwidth,height=0.36\textheight,keepaspectratio]{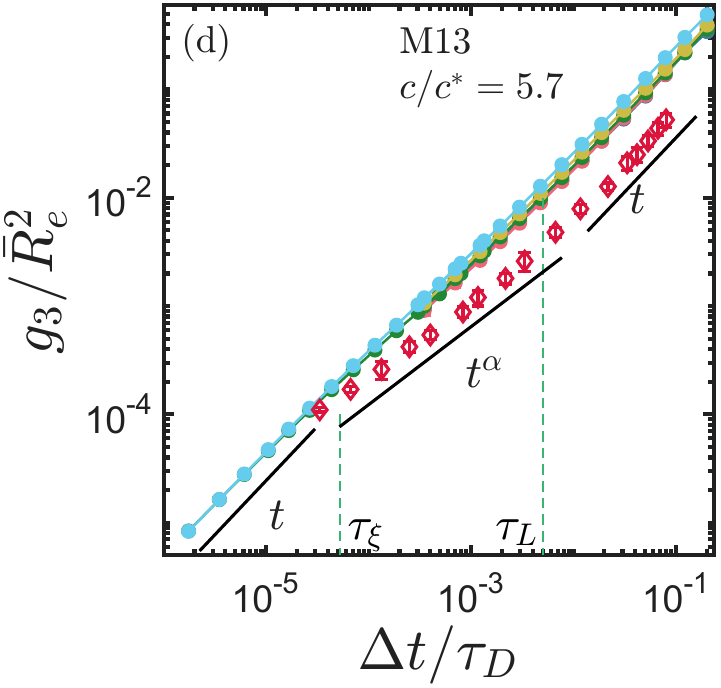}
	\caption{
		Nondimensional mean-square displacement $g_3/\bar{R}_e^2$ of M13 as a function of $\Delta t/\tau_D$ for $h^*=0.2$ at concentrations (a) $c/c^*=0.6$, (b) $c/c^*=1.3$, (c) $c/c^*=2.2$, and (d) $c/c^*=5.7$. Filled circles joined by lines are simulations with $N_b=60$--$202$, as indicated in the legend in (a). Hollow diamonds are the successive fine-graining extrapolated values in the limit $N_b\rightarrow\infty$, obtained as the mean of the extrapolations at $h^*=0.2$ and $0.3$; no extrapolation is performed in (a), where the finite-$N_b$ curves collapse onto one another. Here, the slopes represent the diffusive ($g_3\sim t$) and subdiffusive ($g_3\sim t^\alpha$) regimes. The vertical dashed lines in (b)--(d) indicate $\tau_\xi/\tau_D$ and $\tau_L/\tau_D$ from Table~\ref{tab:crossover_M13}.
	}
	\label{fig:M13_g3_h02}
\end{figure*}

\begin{figure*}[p]
	\centering
	\includegraphics[width=0.49\textwidth,height=0.36\textheight,keepaspectratio]{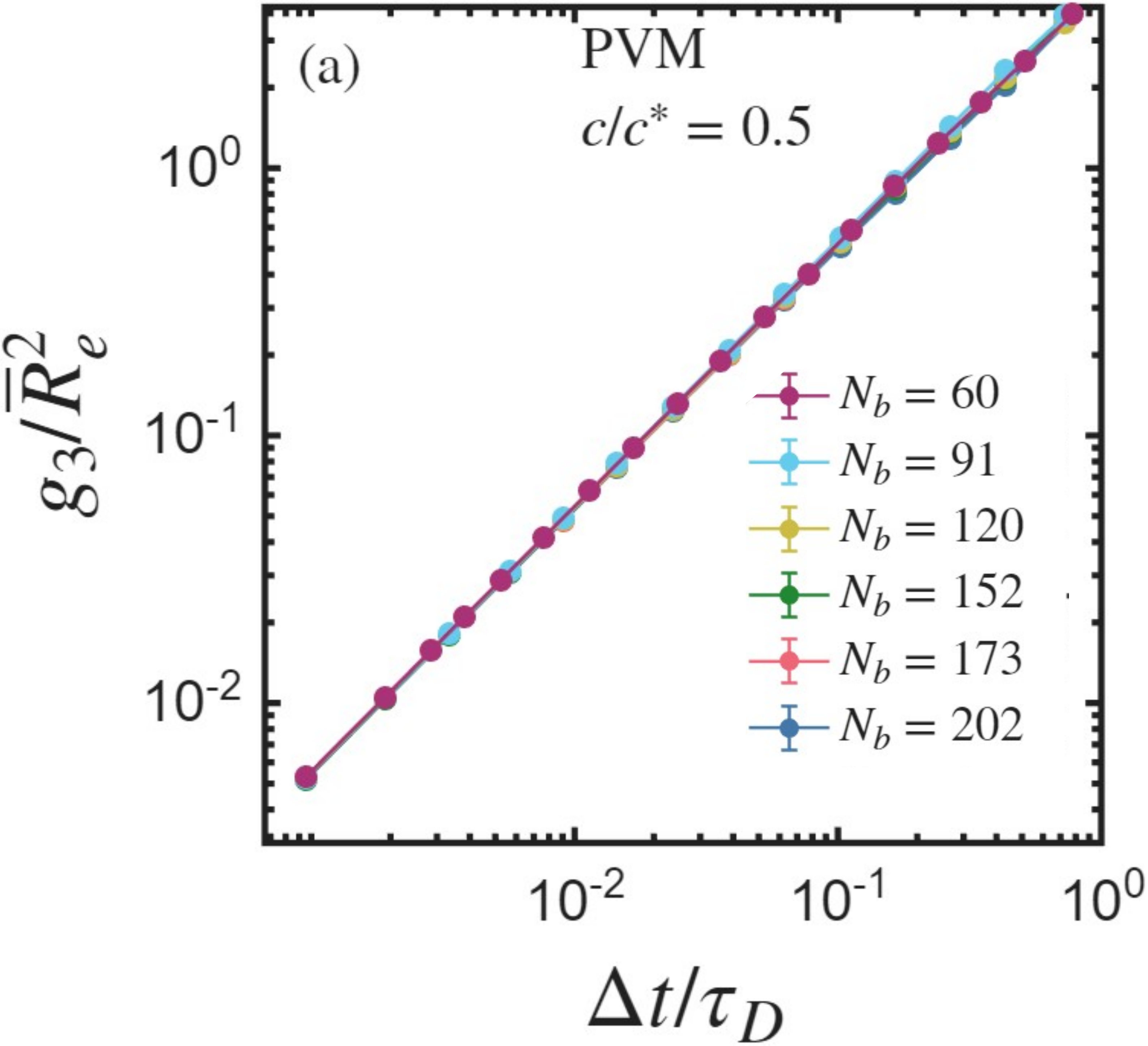}
	\hfill
	\includegraphics[width=0.49\textwidth,height=0.36\textheight,keepaspectratio]{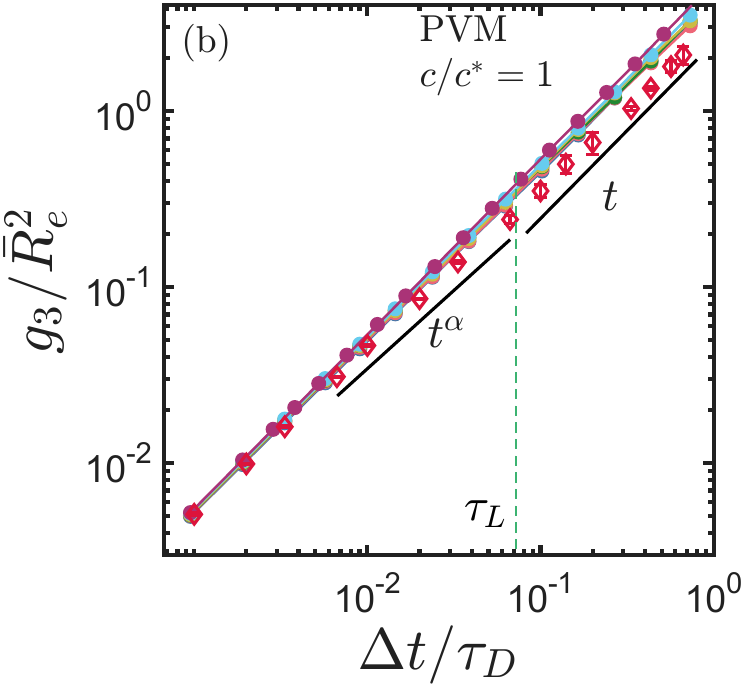}\\[0.5em]
	\includegraphics[width=0.49\textwidth,height=0.36\textheight,keepaspectratio]{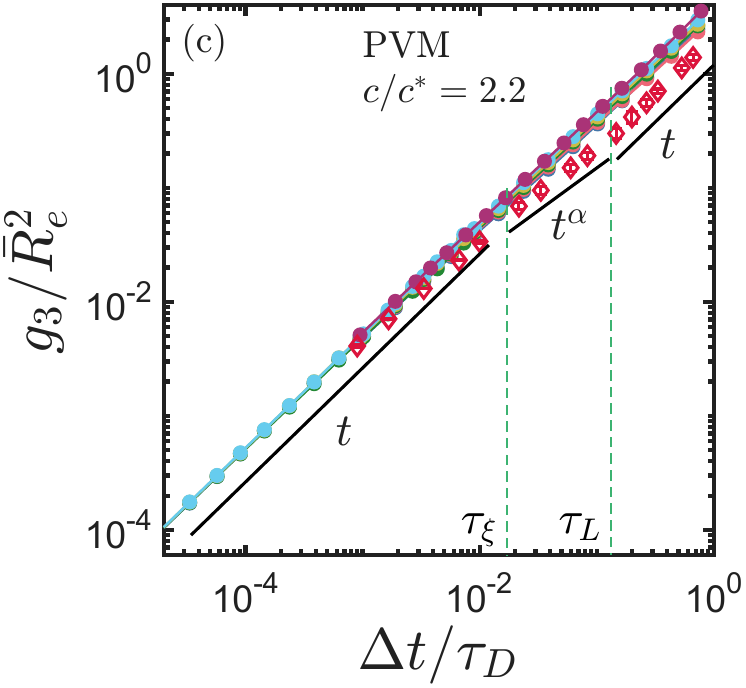}
	\hfill
	\includegraphics[width=0.49\textwidth,height=0.36\textheight,keepaspectratio]{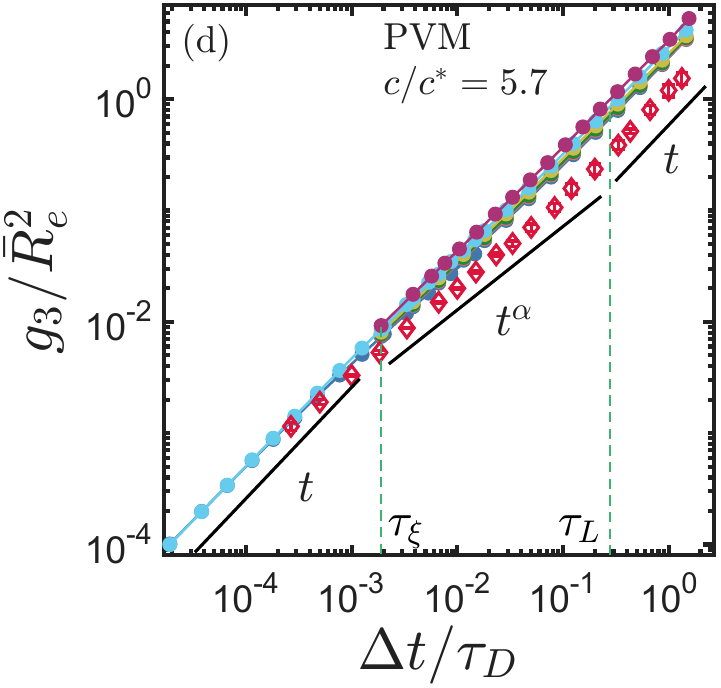}
	\caption{
		Nondimensional mean-square displacement $g_3/\bar{R}_e^2$ of PVM as a function of $\Delta t/\tau_D$ for $h^*=0.3$ at concentrations (a) $c/c^*=0.5$, (b) $c/c^*=1$, (c) $c/c^*=2.2$, and (d) $c/c^*=5.7$. Filled circles joined by lines are simulations with $N_b=60$--$202$, as indicated in the legend in (a). Hollow diamonds are the successive fine-graining extrapolated values in the limit $N_b\rightarrow\infty$, obtained as the mean of the extrapolations at $h^*=0.2$ and $0.3$; no extrapolation is performed in (a), where the finite-$N_b$ curves collapse onto one another. Here, the slopes represent the diffusive ($g_3\sim t$) and subdiffusive ($g_3\sim t^\alpha$) regimes. The vertical dashed lines in (c) and (d) indicate $\tau_\xi/\tau_D$ and $\tau_L/\tau_D$, and that in (b) indicates $\tau_L/\tau_D$, from Table~\ref{tab:crossover_PVM}.
	}
	\label{fig:PVM_g3_h03}
\end{figure*}

\begin{figure*}[p]
	\centering
	\includegraphics[width=0.49\textwidth,height=0.36\textheight,keepaspectratio]{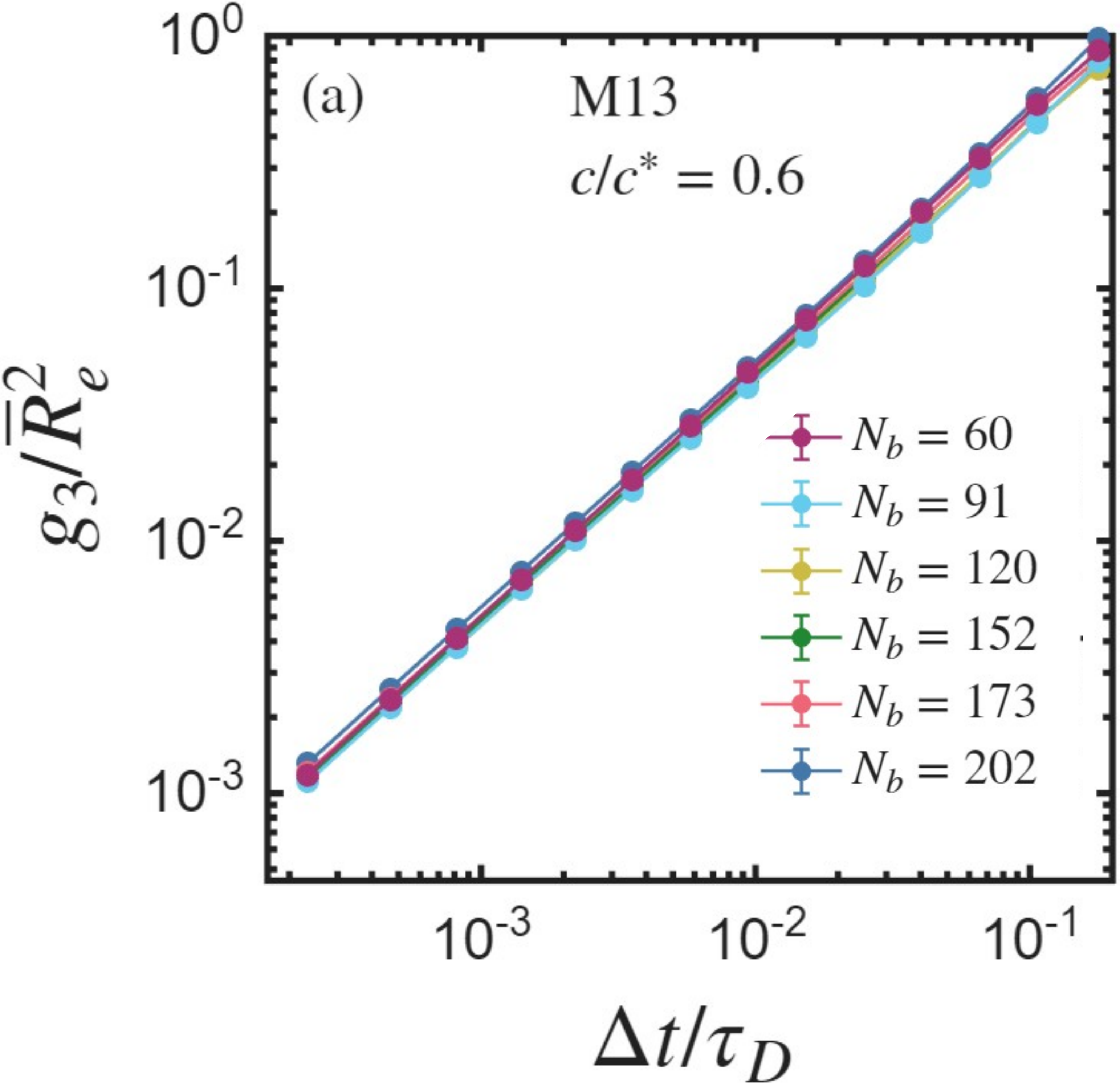}
	\hfill
	\includegraphics[width=0.49\textwidth,height=0.36\textheight,keepaspectratio]{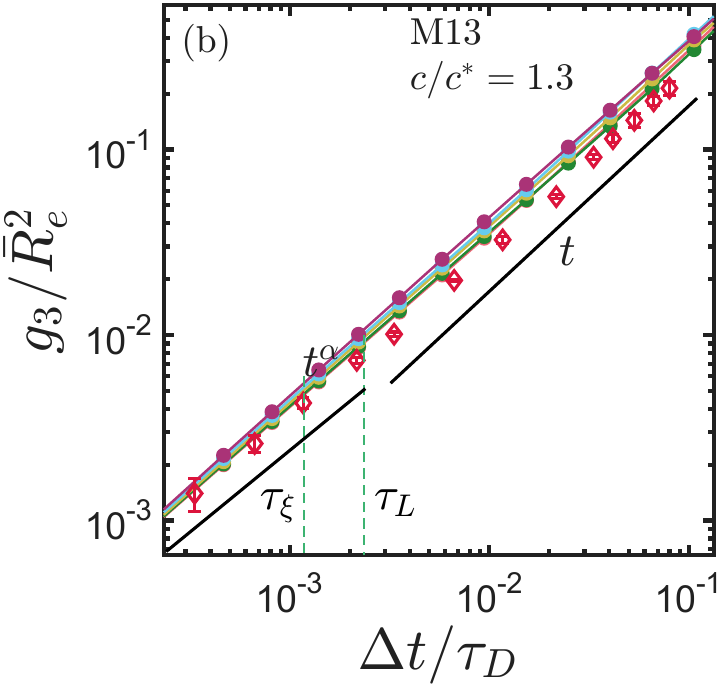}\\[0.5em]
	\includegraphics[width=0.49\textwidth,height=0.36\textheight,keepaspectratio]{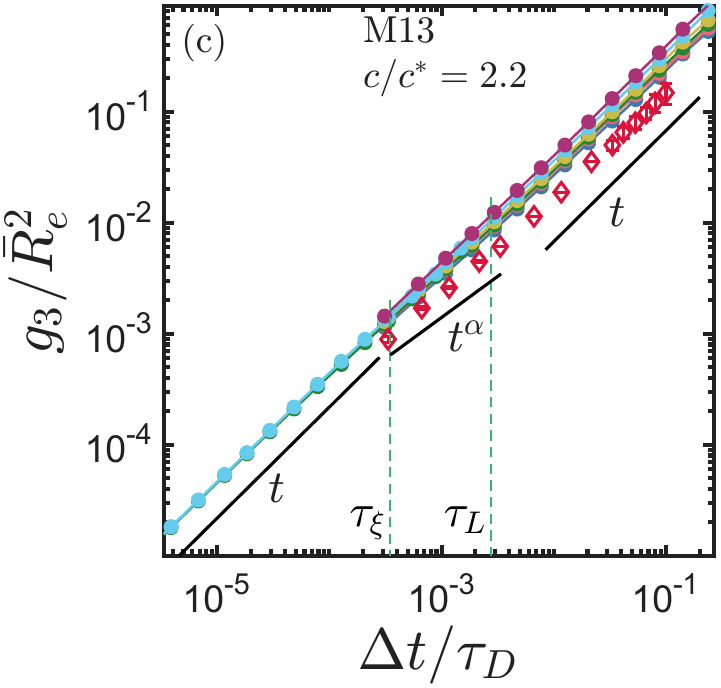}
	\hfill
	\includegraphics[width=0.49\textwidth,height=0.36\textheight,keepaspectratio]{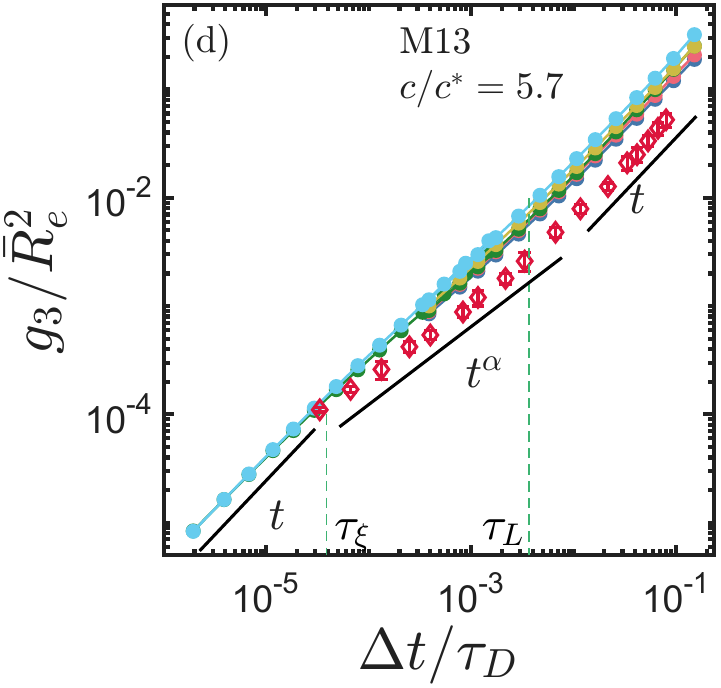}
	\caption{
		Nondimensional mean-square displacement $g_3/\bar{R}_e^2$ of M13 as a function of $\Delta t/\tau_D$ for $h^*=0.3$ at concentrations (a) $c/c^*=0.6$, (b) $c/c^*=1.3$, (c) $c/c^*=2.2$, and (d) $c/c^*=5.7$. Filled circles joined by lines are simulations with $N_b=60$--$202$, as indicated in the legend in (a). Hollow diamonds are the successive fine-graining extrapolated values in the limit $N_b\rightarrow\infty$, obtained as the mean of the extrapolations at $h^*=0.2$ and $0.3$; no extrapolation is performed in (a), where the finite-$N_b$ curves collapse onto one another. Here, the slopes represent the diffusive ($g_3\sim t$) and subdiffusive ($g_3\sim t^\alpha$) regimes. The vertical dashed lines in (b)--(d) indicate $\tau_\xi/\tau_D$ and $\tau_L/\tau_D$ from Table~\ref{tab:crossover_M13}.
	}
	\label{fig:M13_g3_h03}
\end{figure*}

	The extrapolated $g_3(t)$ data obtained from the successive fine-graining procedure are compared directly with the corresponding finite-$N_b$ results in Figs.~\ref{fig:PVM_g3_h02}--\ref{fig:M13_g3_h03}, allowing the effect of background-chain discretization to be assessed over the full range of concentrations and times. The diamond symbols
	represent the mean of the two independently extrapolated values obtained
	at $h^*=0.2$ and $h^*=0.3$. The error bars associated with the successive fine-graining data
	combine the statistical and extrapolation uncertainties from the two
	values of $h^*$.

	For PVM at $c/c^*=0.5$ and M13 at $c/c^*=0.6$, the mean-square
	displacement curves corresponding to the different background-chain
	discretizations essentially collapse onto one another, indicating that
	the finite-$N_b$ dependence is negligible at these lowest
	concentrations. Consequently, no successive fine-graining extrapolation is performed for
	these two cases.

\begin{figure*}[t]
	\centering
	\includegraphics[width=0.32\textwidth]{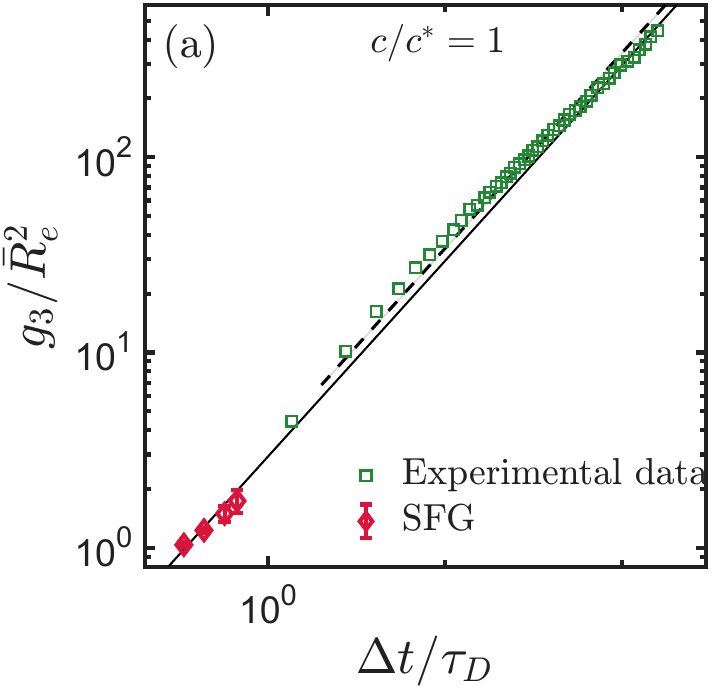}
	\hfill
	\includegraphics[width=0.32\textwidth]{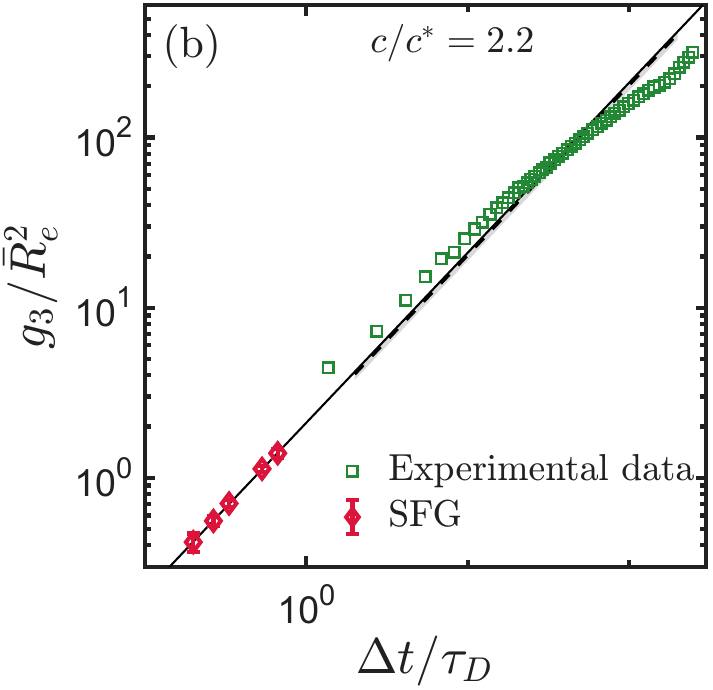}
	\hfill
	\includegraphics[width=0.32\textwidth]{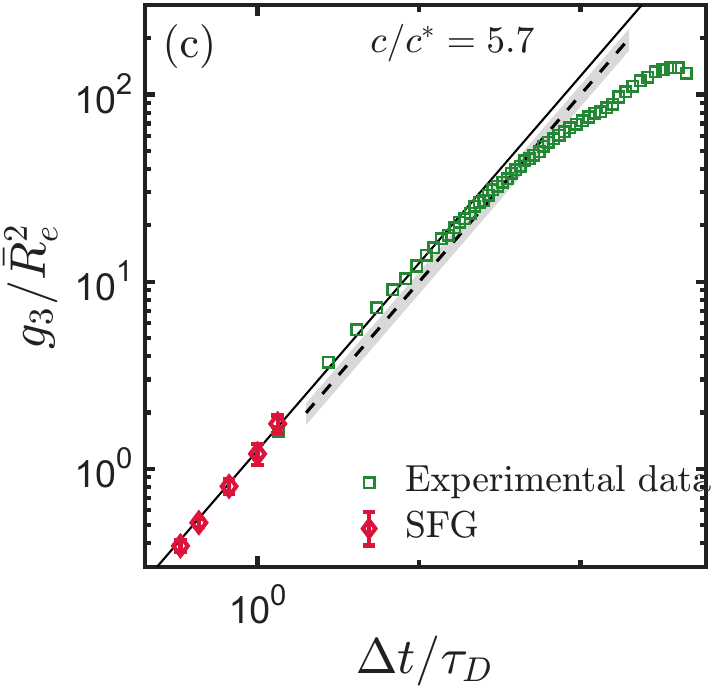}
	\caption{
		Comparison of the successive fine-graining (SFG) extrapolated mean-square displacement of PVM with experimental data. $g_3/\bar{R}_e^2$ is plotted as a function of $\Delta t/\tau_D$ at concentrations (a) $c/c^*=1$, (b) $c/c^*=2.2$, and (c) $c/c^*=5.7$. Hollow squares are experimental data from \citet{Smith2021}, and filled diamonds are the extrapolated values in the limit $N_b\rightarrow\infty$, obtained as the mean of the extrapolations at $h^*=0.2$ and $0.3$. Error bars on the extrapolated values combine the statistical and extrapolation uncertainties. The dashed lines are long-time diffusive fits to the experimental data, with shaded bands denoting their uncertainty, and the solid lines are long-time diffusive fits to the extrapolated simulation data.
	}
	\label{fig:PVM_experiment}
\end{figure*}

	At higher concentrations, however, the finite-$N_b$ curves progressively separate, and the successive fine-graining extrapolated values lie systematically below the finite-$N_b$ data. The extrapolated data exhibit a well-defined intermediate subdiffusive regime, $g_3\sim t^\alpha$ with $\alpha<1$, between the short-time and terminal diffusive regimes. At finite $N_b$, by contrast, $g_3$ remains close to the diffusive scaling $g_3\sim t$ over the intermediate time window, and the subdiffusive regime is barely visible. As $N_b$ increases, $g_3$ deviates progressively from this diffusive scaling. Only in the $N_b\rightarrow\infty$ limit does a clear subdiffusive regime appear, bounded at short and long times by two identifiable crossovers. This trend arises because a coarsely discretized background polymer obstructs the filament less than a finely discretized one, so the filament moves more freely and the subdiffusive regime is masked. The same effect explains why the diffusivities in Fig.~\ref{fig:fig3} are overestimated at finite $N_b$. Since the filament is slowed less at intermediate times, its mean-square displacement grows faster, and it reaches the terminal diffusive regime with a larger diffusivity. The concentration dependence of the subdiffusive exponent is examined in Sec.~\ref{sec:universal}.
	
	The characteristic times $\tau_{\xi}$ and $\tau_L$, defined in Eqs.~\eqref{eq:tau_xi}--\eqref{eq:tauR}, provide estimates for the onset and termination,
	respectively, of the intermediate subdiffusive regime. To evaluate
	$\tau_\xi$ from Eq.~\eqref{eq:tau_xi}, the ratio $\eta_s/k_{\mathrm B}T$ is obtained
	directly from the simulation parameters. The radius of a bead, $a$,
	is related to the hydrodynamic-interaction parameter by
	$a=h^*\sqrt{\pi}\,l_H$. The Stokes drag relation $\zeta=6\pi\eta_s a$
	then gives
	\begin{equation}
		\frac{\eta_s}{k_{\mathrm B}T}
		=
		\frac{\zeta}{6\pi a\,k_{\mathrm B}T}
		=
		\frac{1}{6\pi^{3/2}h^*}\,
		\frac{\zeta}{k_{\mathrm B}T}\,\frac{1}{l_H},
	\end{equation}
	where, in the simulations, the bead friction coefficient is set to
	$\zeta=1$ in units of $k_{\mathrm B}T\,\lambda_H/l_H^2$, so that
	$\zeta/k_{\mathrm B}T=\lambda_H/l_H^2$ and
	$\eta_s/k_{\mathrm B}T=\lambda_H/(6\pi^{3/2}h^*\,l_H^3)$. This gives
	$\eta_s/k_{\mathrm B}T=0.1496\,\lambda_H/l_H^3$ for $h^*=0.2$ and
	$\eta_s/k_{\mathrm B}T=0.09975\,\lambda_H/l_H^3$ for $h^*=0.3$. These values,
	together with the correlation length $\xi$ from Eq.~\eqref{eq:xi}, give
	$\tau_\xi$ at each concentration and value of $h^*$, and $\tau_L$ then
	follows from Eq.~\eqref{eq:tauL} for PVM and Eq.~\eqref{eq:tauR} for M13.
	The crossover times are nondimensionalized by the corresponding
	characteristic diffusion time $\tau_D$, giving $\tau_{\xi}/\tau_D$ and
	$\tau_L/\tau_D$ for direct comparison with the dimensionless $g_3$ curves.
	Since the scaling relations of \citet{Cai2011} are valid only in semidilute solutions, the crossover times are reported for $c/c^*>1$. For PVM, they are also reported at $c/c^*=1$, where $L\approx\xi$, to indicate where the crossover lies at the boundary of the semidilute regime. The resulting values for PVM and M13 are
	listed in Tables~\ref{tab:crossover_PVM} and~\ref{tab:crossover_M13},
	respectively.

\begin{table}[!b]
	\centering
	\setlength{\tabcolsep}{2.5pt}
	\small
	\caption{
		Crossover timescales for PVM at $h^*=0.2$ and $h^*=0.3$.
		The values are reported for $c/c^*>1$, where the semidilute
		scaling relations of \citet{Cai2011}
		are applicable, and at $c/c^*=1$, where $\xi=R_{g,0}$ and $L\approx\xi$, so that $\tau_L\approx\tau_\xi$ and no intermediate subdiffusive regime is predicted. The correlation length $\xi$ is in units of $l_H$, and $\tau_\xi$ and $\tau_L$ are in units of $\lambda_H$.
	}
	\label{tab:crossover_PVM}
	\begin{tabular}{ccccccc}
		\hline
		$c/c^*$ & $h^*$ & $\xi/l_H$
		& $\tau_{\xi}$
		& $\tau_L$
		& $\tau_{\xi}/\tau_D$
		& $\tau_L/\tau_D$ \\
		\hline
		1.0 & 0.2 & 8.234
		& 83.51
		& 57.06
		& 0.1490
		& 0.1018 \\
		
		2.2 & 0.2 & 4.487
		& 13.52
		& 104.77
		& 0.02412
		& 0.18688 \\
		
		5.7 & 0.2 & 2.156
		& 1.499
		& 218.02
		& 0.002674
		& 0.38891 \\
		
		\hline
		
		1.0 & 0.3 & 8.234
		& 55.69
		& 38.05
		& 0.1060
		& 0.0724 \\
		
		2.2 & 0.3 & 4.487
		& 9.012
		& 69.85
		& 0.01716
		& 0.13298 \\
		
		5.7 & 0.3 & 2.156
		& 0.9995
		& 145.33
		& 0.001903
		& 0.27671 \\
		\hline
	\end{tabular}
\end{table}

\begin{table}[!b]
	\centering
	\setlength{\tabcolsep}{2.5pt}
	\small
	\caption{
		Crossover timescales for M13 at $h^*=0.2$ and $h^*=0.3$.
		The values are reported for $c/c^*>1$, where the semidilute
		scaling relations are applicable. Here $\tau_L\sim\tau_R$ is
		obtained from Eq.~\eqref{eq:tauR}, with $R_g$ given by
		Eq.~\eqref{eq:Rg_semidilute}. The correlation length $\xi$ is in units of $l_H$, and $\tau_\xi$ and $\tau_L$ are in units of $\lambda_H$.
	}
	\label{tab:crossover_M13}
	\begin{tabular}{ccccccc}
		\hline
		$c/c^*$ & $h^*$ & $\xi/l_H$
		& $\tau_{\xi}$
		& $\tau_L$
		& $\tau_{\xi}/\tau_D$
		& $\tau_L/\tau_D$ \\
		\hline
		1.3 & 0.2 & 6.728
		& 45.57
		& 90.63
		& 0.001593
		& 0.003167 \\
		
		2.2 & 0.2 & 4.487
		& 13.52
		& 106.54
		& 0.0004725
		& 0.003723 \\
		
		5.7 & 0.2 & 2.156
		& 1.499
		& 142.99
		& 0.0000524
		& 0.004997 \\
		
		\hline
		
		1.3 & 0.3 & 6.728
		& 30.39
		& 60.42
		& 0.001179
		& 0.002344 \\
		
		2.2 & 0.3 & 4.487
		& 9.012
		& 71.04
		& 0.0003497
		& 0.002756 \\
		
		5.7 & 0.3 & 2.156
		& 0.9995
		& 95.33
		& 0.0000388
		& 0.003699 \\
		\hline
	\end{tabular}
\end{table}

\begin{figure*}[t]
	\centering
	\includegraphics[width=0.32\textwidth]{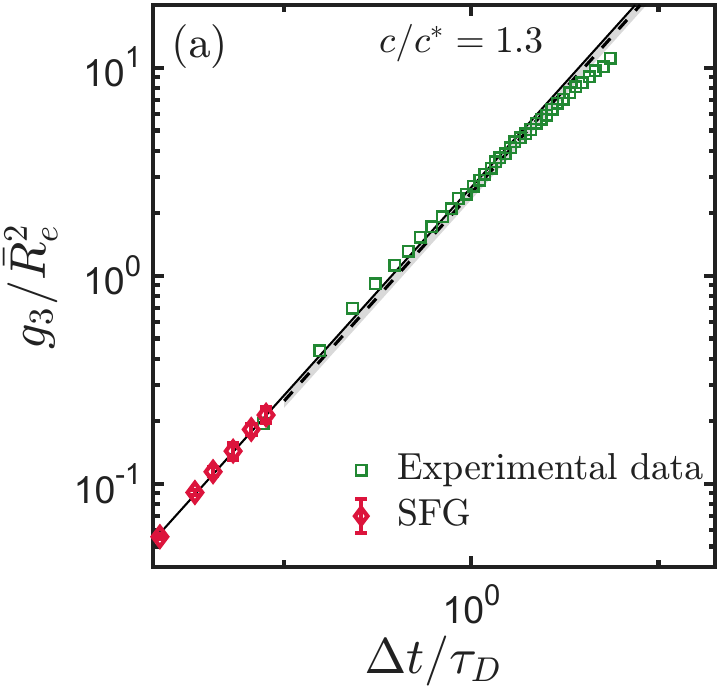}
	\hfill
	\includegraphics[width=0.32\textwidth]{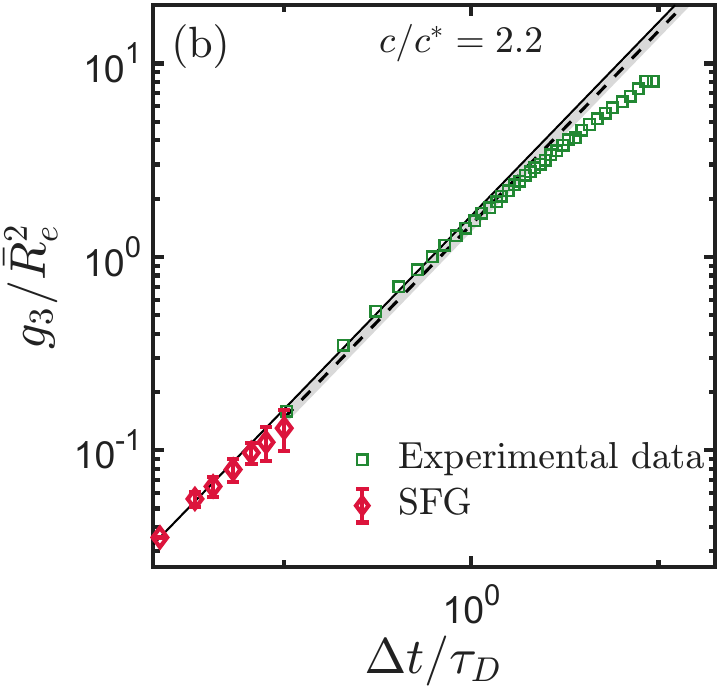}
	\hfill
	\includegraphics[width=0.32\textwidth]{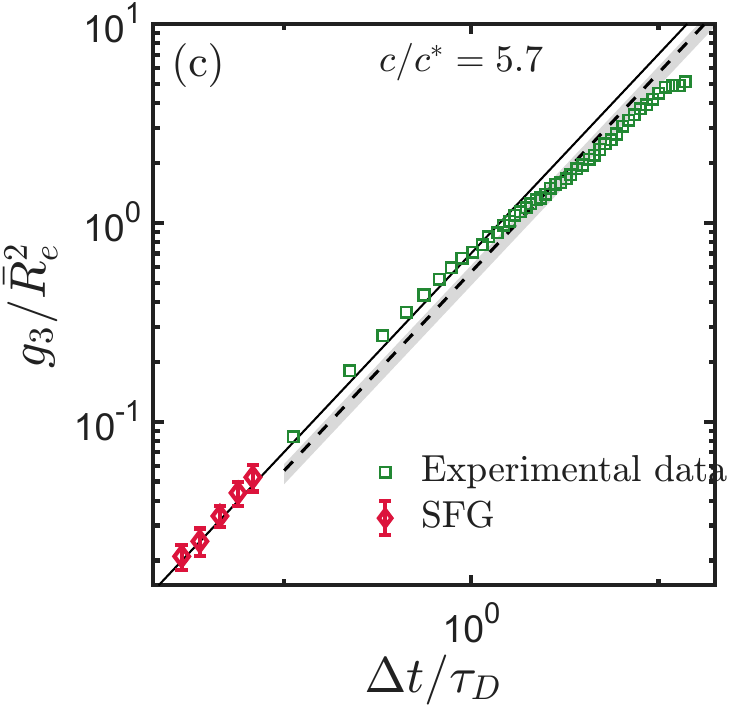}
	\caption{
		Comparison of the successive fine-graining (SFG) extrapolated mean-square displacement of M13 with experimental data. $g_3/\bar{R}_e^2$ is plotted as a function of $\Delta t/\tau_D$ at concentrations (a) $c/c^*=1.3$, (b) $c/c^*=2.2$, and (c) $c/c^*=5.7$. Hollow squares are experimental data from \citet{Smith2021}, and filled diamonds are the extrapolated values in the limit $N_b\rightarrow\infty$, obtained as the mean of the extrapolations at $h^*=0.2$ and $0.3$. Error bars on the extrapolated values combine the statistical and extrapolation uncertainties. The dashed lines are long-time diffusive fits to the experimental data, with shaded bands denoting their uncertainty, and the solid lines are long-time diffusive fits to the extrapolated simulation data.
	}
	\label{fig:M13_experiment}
\end{figure*}

	As can be seen from Figs.~\ref{fig:PVM_g3_h02}--\ref{fig:M13_g3_h03}, the characteristic times predicted from the scaling relations are consistent with the crossovers observed in the successive fine-graining extrapolated mean-square displacement: the ratio $\tau_{\xi}/\tau_D$ estimates the onset of the departure from normal diffusion, and the ratio $\tau_L/\tau_D$ the recovery of terminal diffusion, over the semidilute concentration range.
	
	\begin{figure*}[t]
		\centering
		\includegraphics[width=0.45\textwidth]{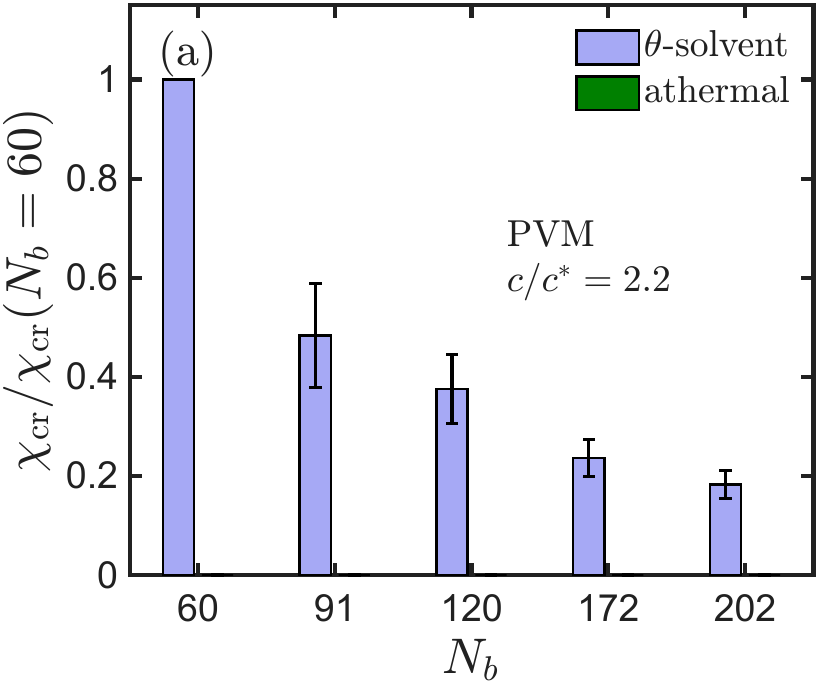}
		\hfill
		\includegraphics[width=0.45\textwidth]{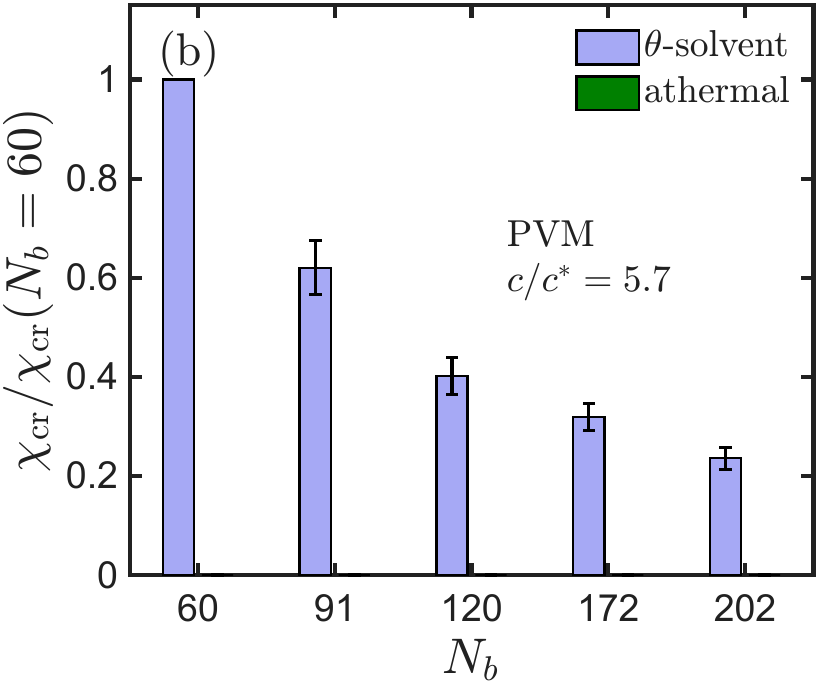}
		\caption{
			Normalized crossing count $\chi_{\mathrm{cr}}/\chi_{\mathrm{cr}}(N_b=60)$ [Eq.~\eqref{eq:chi_cr}] as a function of $N_b$ for PVM with $h^*=0.2$ at concentrations (a) $c/c^*=2.2$ and (b) $c/c^*=5.7$. The bars are $\theta$-solvent simulations, with no excluded-volume interactions between any beads, and athermal simulations, as indicated in the legend; error bars combine the uncertainties of $\chi_{\mathrm{cr}}$ at each $N_b$ and at $N_b=60$.
		}
		\label{fig:figs9}
	\end{figure*}
	
	At $c/c^*=1$, the correlation length equals the chain size, $\xi=R_{g,0}\approx 8.2\,l_H$, which is larger than the contour length of PVM, $L\approx7.5\,l_H$. The theory therefore predicts no subdiffusive regime for PVM at this concentration: with $L\approx\xi$, Eq.~\eqref{eq:tauL} gives $\tau_L\approx\tau_\xi$, so that the predicted onset and termination of the subdiffusive regime coincide (strictly, $\tau_L/\tau_D\approx0.10$ is slightly smaller than $\tau_\xi/\tau_D\approx0.15$ for $h^*=0.2$, since $L<\xi$; Table~\ref{tab:crossover_PVM}). This single crossover time, $\tau_L/\tau_D$, is marked by the vertical dashed line in Figs.~\ref{fig:PVM_g3_h02}(b) and~\ref{fig:PVM_g3_h03}(b). The successive fine-graining data nevertheless show a subdiffusive regime around this time (Figs.~\ref{fig:PVM_g3_h02}(b) and~\ref{fig:PVM_g3_h03}(b)), even though the scaling theory provides no window for it. A likely reason is that the transition from dilute to semidilute solution at $c^*$ is gradual rather than sharp, and the value of $\xi$, given by Eq.~\eqref{eq:xi}, which is a scaling relationship, is only valid to within a factor of order unity. Since $L$ and $\xi$ are nearly equal at this concentration, the filament already spans regions of overlapping chains and begins to couple to their relaxation before the semidilute scaling description strictly applies.

	Figures~\ref{fig:PVM_experiment} and~\ref{fig:M13_experiment} compare the successive fine-graining extrapolated mean-square displacement with the experimental measurements of \citet{Smith2021} for PVM at $c/c^*=1$, $2.2$, and $5.7$, and for M13 at $c/c^*=1.3$, $2.2$, and $5.7$. The experimental data are represented by the open squares, while the diamonds correspond to the successive fine-graining extrapolations to $N_b\rightarrow\infty$. The experimental values are the mean measurements reported by \citet{Smith2021}. The successive fine-graining data cover a narrower time window than the experiments. This is because the extrapolation requires $g_3$ at the same time for every value of $N_b$, and, as discussed in connection with Fig.~\ref{fig:fig3}, the limited production times of the most finely discretized chains and the growing statistical error in $g_3$ at long lag times make a reliable extrapolation impossible at the longest times.
	
	Compared with the finite-$N_b$ simulations, the successive fine-graining extrapolated results agree substantially better with the experimental measurements for both PVM and M13, particularly in the long-time diffusive regime. Removing the systematic effect of background-chain discretization through successive fine-graining is therefore essential for a quantitative comparison with experiment, and provides a route to predicting filament diffusion at experimentally relevant concentrations without the computational cost of simulations with very large values of $N_b$.

\subsection{Crossing of semiflexible filaments and background polymers}
\label{sec:crossing}

The previous section showed that successive fine-graining brings the simulated mean-square displacement of the filament into quantitative agreement with the experimental measurements. We next examine the molecular origin of the finite-$N_b$ dependence that is removed by successive fine-graining. One possible explanation is the occurrence of chain-crossing events. For a coarse discretization of the background chains, the larger values of $g_3$ and of the diffusivity could arise if the filament diffuses across the background chains, either through actual crossing events or through larger passages created by the discrete representation of the chains. In coarse-grained polymer models, chain segments can artificially pass through one another when the separation between bonded beads is large enough, which is unphysical and, in the entangled regime, prevents entanglement constraints from being represented correctly~\citep{Padding2001,Kumar2001,Stoltz2006}. Existing algorithms identify a crossing either from a change in sign of the relative orientation of two chain segments~\citep{Padding2001} or from the intersection of a spring with the triangle swept out by a moving bead and its bonded neighbors~\citep{Kumar2001}. In the present system, however, a filament bond is much longer than a background-chain segment, so that several background-chain segments can lie alongside a single filament bond. We therefore identify a crossing event as one where a filament bead passes through the surface swept out by a background-chain segment during one timestep, as described in Appendix~\ref{app:crossing}.

\begin{figure*}[t]
	\centering
	\includegraphics[width=0.9\textwidth]{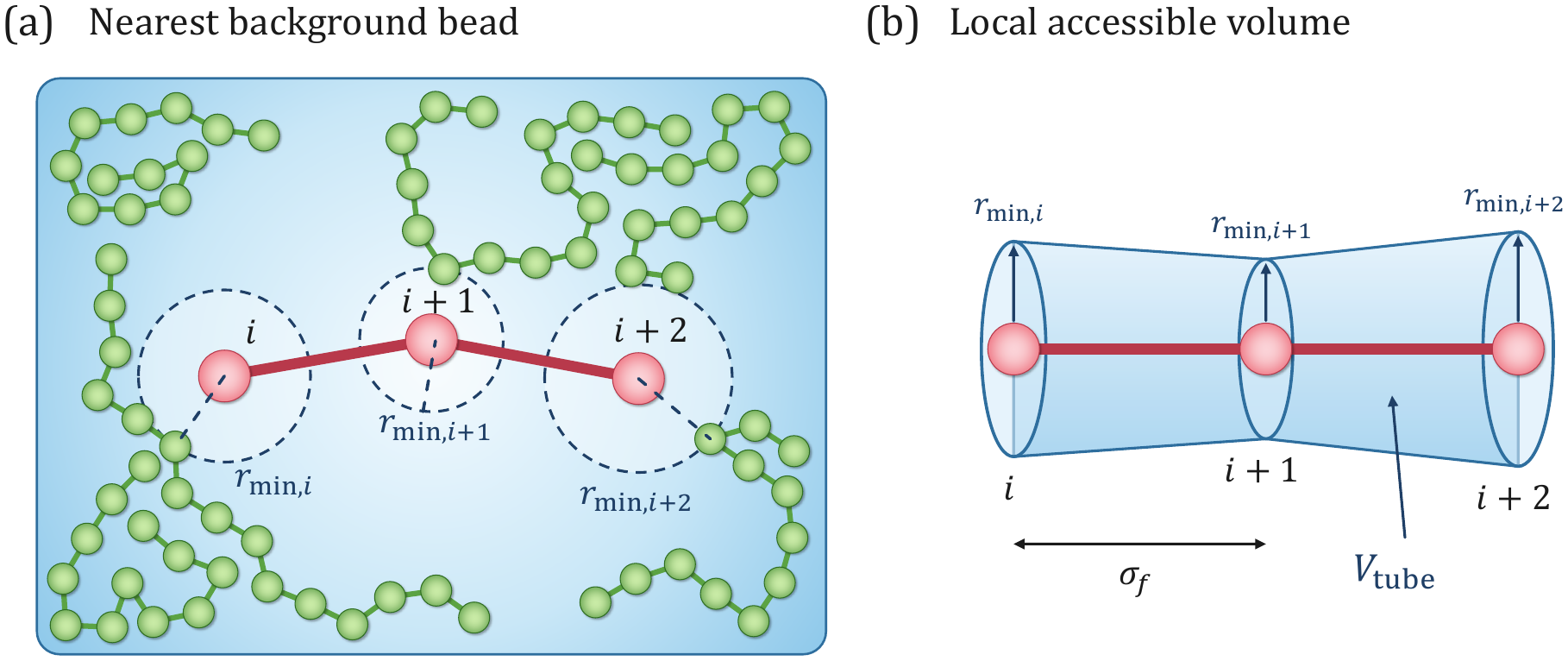}
	\caption{
		Schematic of the local space around a semiflexible filament. (a) Filament beads $i$, $i+1$, and $i+2$ among background-polymer chains. The dashed circles have radius $r_{\min,i}$ [Eq.~\eqref{eq:rmin_i}]. (b) Truncated cones joining the circular cross-sections of radius $r_{\min,i}$ centered on neighboring filament beads, separated by $\sigma_{\!f}$, which together form a tube of volume $V_{\mathrm{tube}}$ [Eq.~\eqref{eq:Vtube}].
	}
	\label{fig:figvol}
\end{figure*}

The extent of crossing is quantified by the mean crossing count, defined as
\begin{equation}
	\chi_{\mathrm{cr}}
	=
	\left\langle
	\frac{1}{N_c^f N_{\mathrm{step}}}
	\sum_{v=1}^{N_c^f}
	\sum_{t=1}^{N_{\mathrm{step}}}
	\chi_{\mathrm{cr}}^{(v)}(t)
	\right\rangle_{\mathrm{traj}},
	\label{eq:chi_cr}
\end{equation}
where $\chi_{\mathrm{cr}}^{(v)}(t)$ is the number of crossing events detected for filament $v$ during the timestep ending at time $t$, $N_c^f$ is the number of filaments, $N_{\mathrm{step}}$ is the number of analyzed timesteps, and $\langle\cdots\rangle_{\mathrm{traj}}$ denotes an average over independent trajectories. In the present analysis, $N_{\mathrm{step}}=2000$ consecutive timesteps are analyzed in each trajectory, corresponding to $1\,\lambda_H$ of simulation time; since crossing detection requires a geometric test between every filament bead and every nearby background-chain segment at each timestep, analysing longer stretches of the trajectories is computationally prohibitive. Since a crossing occurs only in a small fraction of timesteps, $\chi_{\mathrm{cr}}$ is generally a non-integer less than unity, and represents the average crossing rate per filament per timestep; for example, $\chi_{\mathrm{cr}}=0.05$ corresponds to one crossing event per filament every $20$ timesteps on average.

Crossing is examined in two systems. The first is the athermal system used throughout this work, in which excluded-volume interactions act between all beads, both between background-polymer beads and between filament and background-polymer beads. The second is a reference system in which excluded-volume interactions are switched off between all beads, corresponding to $\theta$-solvent conditions. For each $N_b$, the dilute-limit radius of gyration of the background chains in the $\theta$ system is kept equal to that of the corresponding athermal system through the ideal-chain scaling $R_{g,0}\sim b\,N_b^{1/2}$, so that the segment length decreases as $b\sim N_b^{-1/2}$. The $\theta$ system therefore isolates the role of excluded-volume interactions in preventing crossing.

In the athermal system, no crossing events are detected, $\chi_{\mathrm{cr}}=0$, at every $N_b$ and concentration: the filament does not pass through the background chains. In the $\theta$ system, by contrast, crossing events are detected, and $\chi_{\mathrm{cr}}$ increases with background-polymer concentration, that is, with the number of background chains surrounding the filament: at $N_b=60$, $\chi_{\mathrm{cr}}\approx0.012$ at $c/c^*=2.2$ and $\chi_{\mathrm{cr}}\approx0.23$ at $c/c^*=5.7$. Since the absolute values differ by more than an order of magnitude between the two concentrations, Fig.~\ref{fig:figs9} shows $\chi_{\mathrm{cr}}$ for PVM normalized by its value at $N_b=60$ at each concentration, as a function of $N_b$, for both systems.

At both concentrations, the normalized crossing count in the $\theta$ system decreases with increasing $N_b$. Since nothing prevents crossing at any $N_b$ in this system, this dependence most likely reflects the detection criterion rather than a physical effect: a crossing is counted when a filament bead passes through the surface swept out by a background-chain segment during one timestep, whose area decreases with increasing $N_b$. This procedure differs from the segment--segment chain crossing considered by \citet{Stoltz2006}. Since the filament and background chains do not cross in the athermal simulations at any $N_b$, chain crossing does not explain the decrease in filament diffusivity with increasing $N_b$, and the finite-$N_b$ dependence must originate from another aspect of the discrete polymer representation.

\subsection{Local accessible volume of the semiflexible filament}
\label{sec:accessible_volume}

Section~\ref{sec:sfg} showed that successive fine-graining of the background polymer systematically changes the simulated filament dynamics, and the previous section ruled out chain crossing as the origin of this change. Since the filament cannot cross the background chains under athermal conditions, it must move through the local passages in the mesh formed by them. Fine-graining the background chains represents this mesh at a finer spatial resolution, which can change the smallest local space available to the filament even when the large-scale polymer structure, characterized by $R_{g,0}$ and $\xi$, remains unchanged. We therefore quantify the local separation between the filament and the surrounding background-polymer chains.

\begin{figure*}[t]
	\centering
	\includegraphics[width=0.49\textwidth]{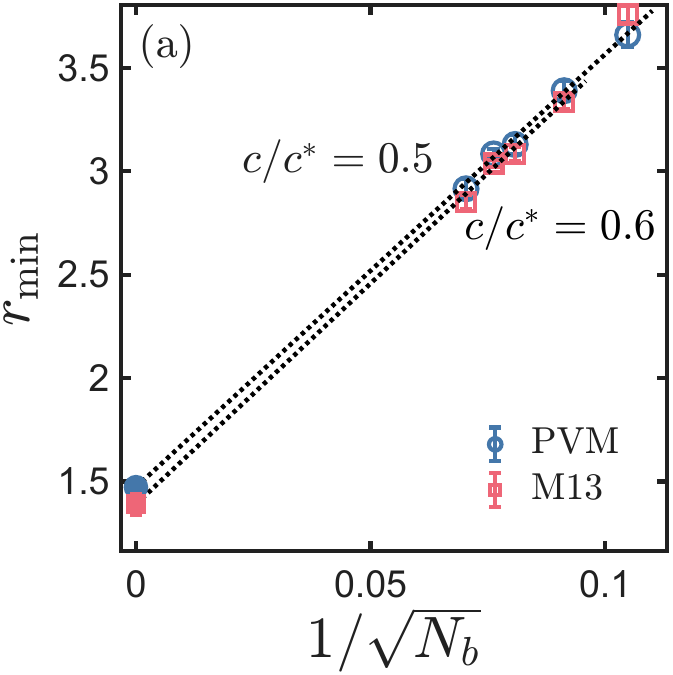}
	\hfill
	\includegraphics[width=0.49\textwidth]{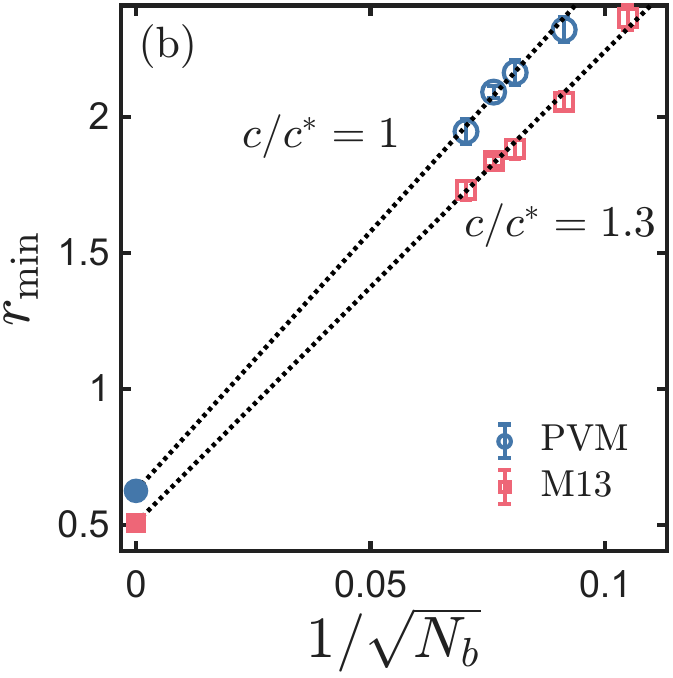}\\[0.5em]
	\includegraphics[width=0.49\textwidth]{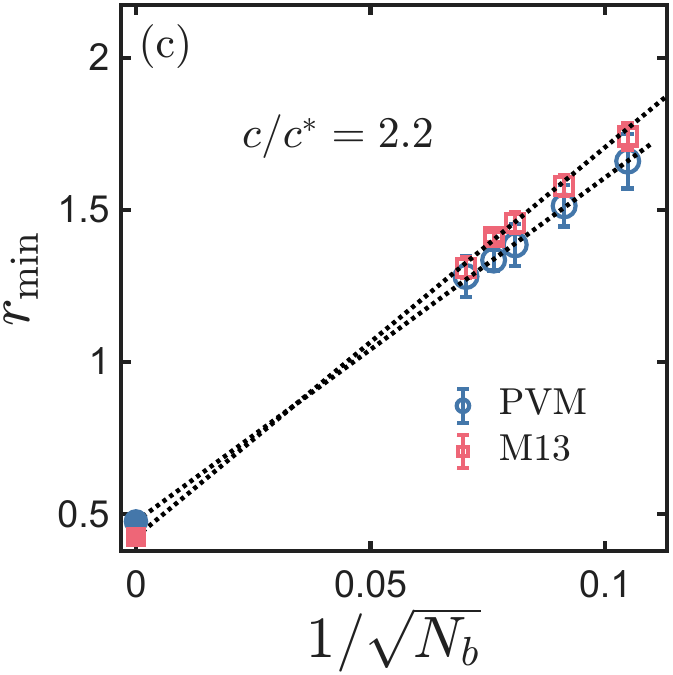}
	\hfill
	\includegraphics[width=0.49\textwidth]{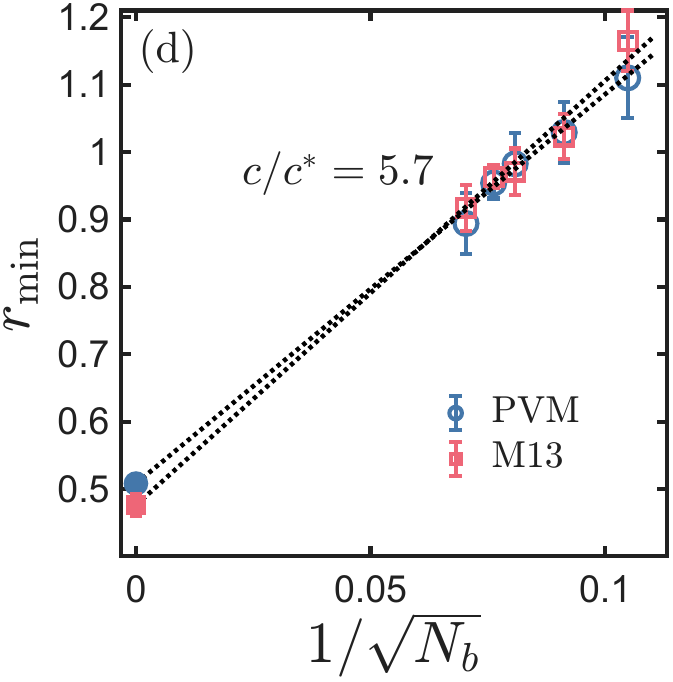}
	\caption{
		Mean minimum separation $r_{\min}$ [Eq.~\eqref{eq:rmin}] as a function of $1/\sqrt{N_b}$ for PVM (hollow circles) and M13 (hollow squares) with $h^*=0.2$, at concentrations (a) $c/c^*=0.5$ (PVM) and $0.6$ (M13), (b) $c/c^*=1$ (PVM) and $1.3$ (M13), (c) $c/c^*=2.2$, and (d) $c/c^*=5.7$. The dotted lines are linear fits, and the filled symbols at $1/\sqrt{N_b}=0$ are the extrapolated values in the limit $N_b\rightarrow\infty$.
	}
	\label{fig:rmin}
\end{figure*}

\begin{figure*}[t]
	\centering
	\includegraphics[width=0.49\textwidth]{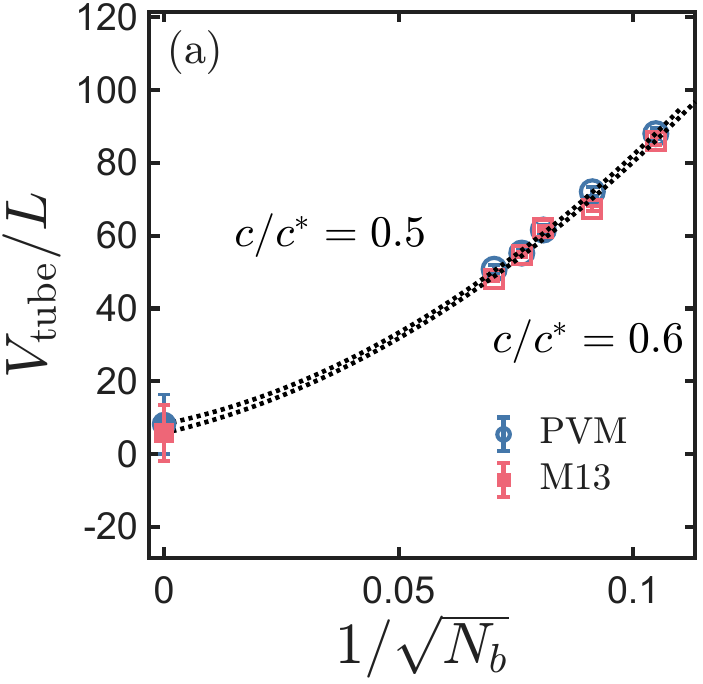}
	\hfill
	\includegraphics[width=0.47\textwidth]{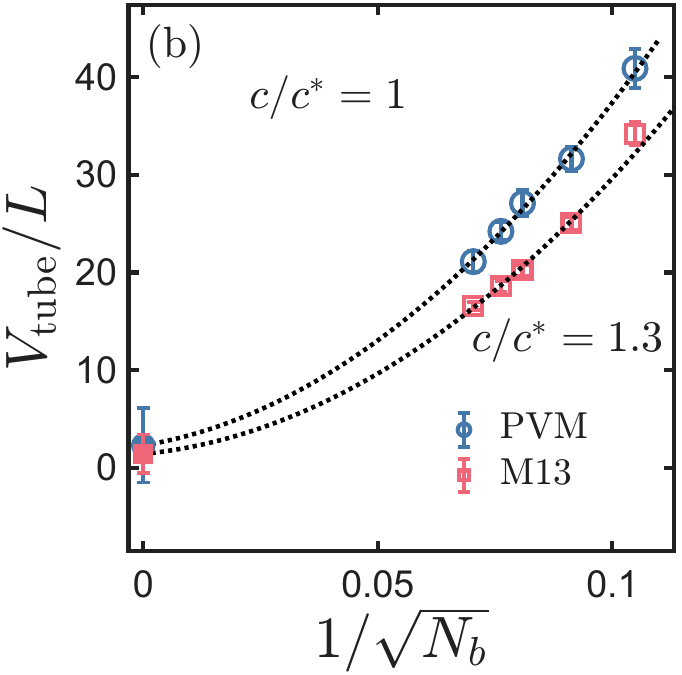}\\[0.5em]
	\includegraphics[width=0.47\textwidth]{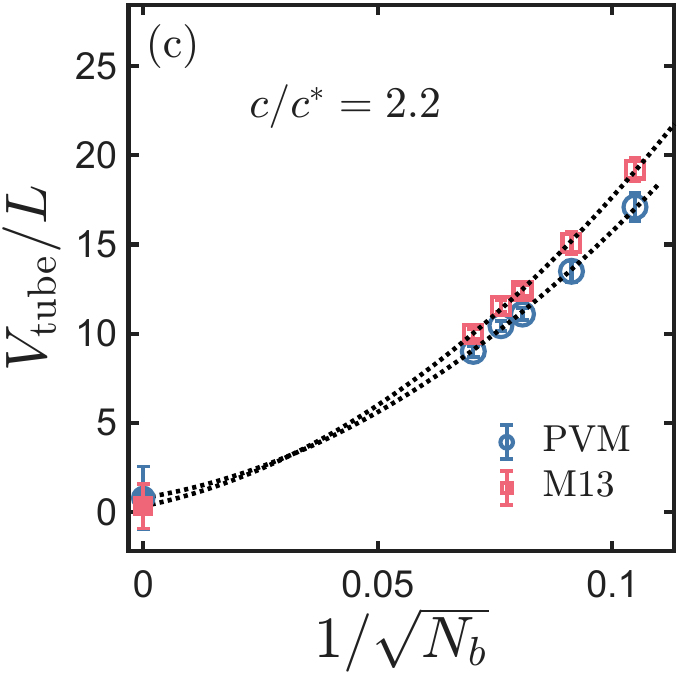}
	\hfill
	\includegraphics[width=0.47\textwidth]{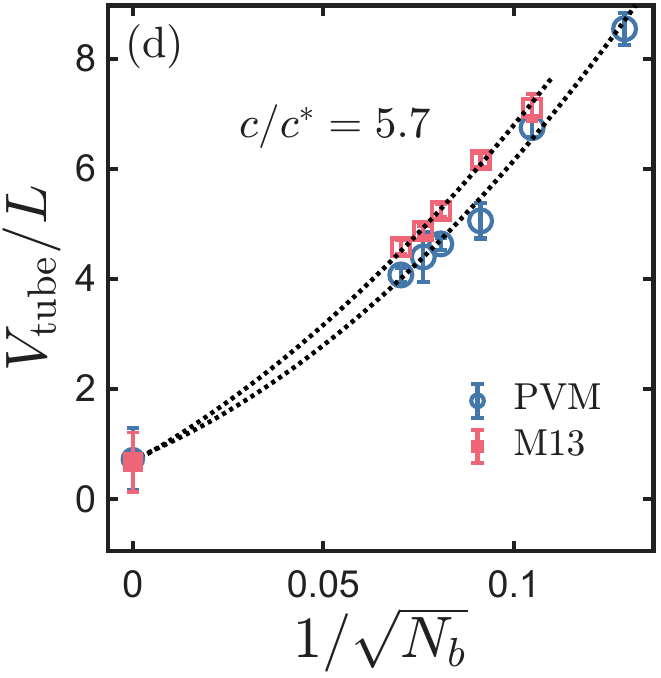}
	\caption{
		Accessible volume per unit contour length $V_{\mathrm{tube}}/L$ [Eq.~\eqref{eq:Vtube}] as a function of $1/\sqrt{N_b}$ for PVM (hollow circles) and M13 (hollow squares) with $h^*=0.2$, at concentrations (a) $c/c^*=0.5$ (PVM) and $0.6$ (M13), (b) $c/c^*=1$ (PVM) and $1.3$ (M13), (c) $c/c^*=2.2$, and (d) $c/c^*=5.7$. The dotted lines are quadratic fits, and the filled symbols at $1/\sqrt{N_b}=0$ are the extrapolated values in the limit $N_b\rightarrow\infty$, which are compared across concentrations in Fig.~\ref{fig:topology_summary}(b).
	}
	\label{fig:VtubeL}
\end{figure*}

For each filament bead $i$, the instantaneous minimum separation from the background polymer is defined as the distance to the nearest background-polymer bead, as displayed schematically in Fig.~\ref{fig:figvol}(a),
\begin{equation}
	r_{\min,i}(t)
	=
	\min_{j,k}
	\left|
	\mathbf{r}_i(t)
	-
	\mathbf{r}_{j,k}(t)
	\right|,
	\label{eq:rmin_i}
\end{equation}
where $\mathbf{r}_i$ is the position of filament bead $i$, $\mathbf{r}_{j,k}$ is the position of bead $k$ on background chain $j$, and the minimum is taken over all beads of all background chains in the simulation box. In practice, the minimum is evaluated over the beads in the neighbor list of bead $i$, whose cutoff distance exceeds $r_{\min,i}$, so that the result is identical to a search over all background beads. The minimum separation is then averaged over time, independent trajectories, and the $N_b^f$ beads of the filament,
\begin{equation}
	r_{\min}
	=
	\left\langle
	\frac{1}{N_b^f N_t}
	\sum_{i=1}^{N_b^f}
	\sum_{n=1}^{N_t}
	r_{\min,i}(t_n)
	\right\rangle_{\mathrm{traj}},
	\label{eq:rmin}
\end{equation}
where $N_t$ is the number of configurations sampled along each trajectory, $t_n=n\,t_{\mathrm{run}}/N_t$ ($n=1,\dots,N_t$) are the sampling times, $t_{\mathrm{run}}$ is the production time of the trajectory, and $\langle\cdots\rangle_{\mathrm{traj}}$ denotes an average over independent trajectories. In the present analysis, $N_t=1000$ configurations are sampled at equal intervals of $t_{\mathrm{run}}/N_t$, which is much larger than the simulation timestep $\Delta t$, and therefore span the entire production run. Thus, $r_{\min}$ characterizes the mean minimum local space between the filament and the nearest background-polymer bead, rather than a global structural length such as $\xi$.

To quantify how this local space varies along the filament, we treat $r_{\min,i}$ as the radius of a circular cross-section centered on filament bead $i$. Connecting the cross-sections of neighboring beads gives a truncated cone on each filament bond, and these cones together form a tube around the filament (Fig.~\ref{fig:figvol}(b)). Since the volume of a truncated cone of height $h$ and end radii $r_1$ and $r_2$ is $\pi h\,(r_1^2+r_1r_2+r_2^2)/3$, summing over the $N_b^f-1$ filament bonds, each of length $\sigma_{\!f}$, gives the tube volume
\begin{equation}
	V_{\rm tube}
	=
	\frac{\pi \sigma_{\!f}}{3}
	\sum_{i=1}^{N_b^f-1}
	\left(
	r_{\min,i}^2
	+
	r_{\min,i}r_{\min,i+1}
	+
	r_{\min,i+1}^2
	\right).
	\label{eq:Vtube}
\end{equation}

\begin{figure*}[t]
	\centering
	\includegraphics[width=0.49\textwidth]{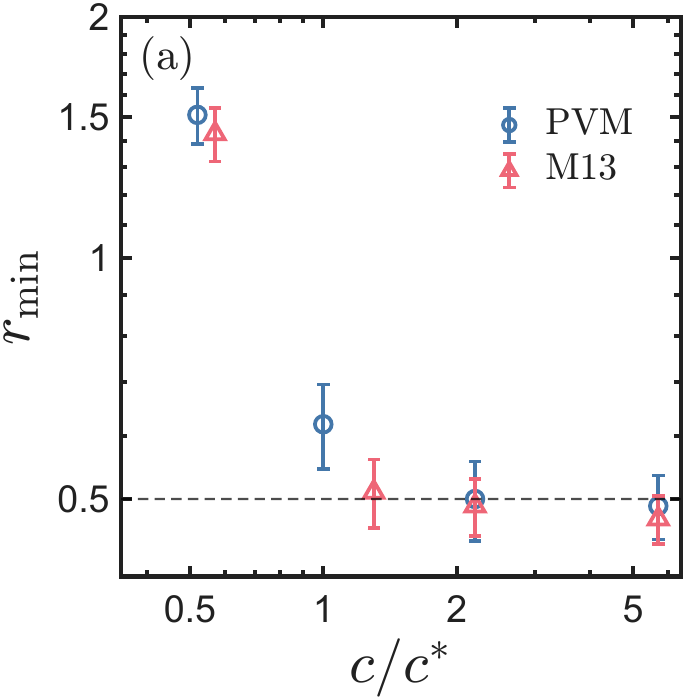}
	\hfill
	\includegraphics[width=0.49\textwidth]{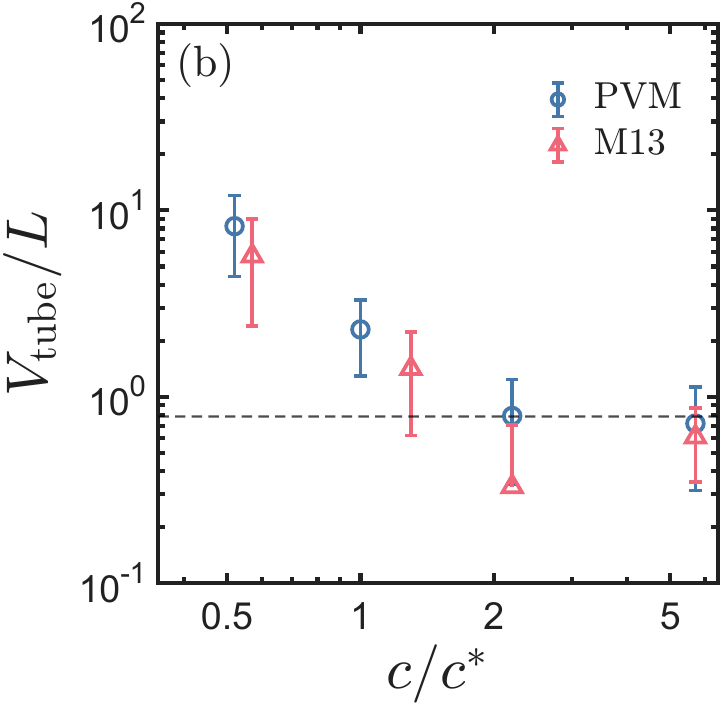}
	\caption{
		Successive fine-graining extrapolated values of (a) $r_{\min}$ and (b) $V_{\mathrm{tube}}/L$ as a function of $c/c^*$ for PVM (hollow circles) and M13 (hollow triangles). The dashed lines indicate (a) $r_{\min}=0.5\,l_H$ and (b) $V_{\mathrm{tube}}/L=\pi r_{\min}^2\approx0.785\,l_H^2$.
	}
	\label{fig:topology_summary}
\end{figure*}

$V_{\rm tube}$ is normalized by the filament contour length $L$ to remove the trivial dependence on filament length, which permits comparison between PVM and M13. If the local minimum separation is approximately uniform along the filament, $r_{\min,i}\simeq r_{\min}$, and $L\simeq(N_b^f-1)\sigma_{\!f}$, then
\begin{equation}
	\frac{V_{\rm tube}}{L}
	\simeq
	\pi r_{\min}^2,
	\label{eq:VtubeL_approx}
\end{equation}
so that the full expression for $V_{\rm tube}$ differs from this estimate only through the variation of the local minimum separation along the filament.

Figure~\ref{fig:rmin} shows $r_{\min}$ as a function of $1/\sqrt{N_b}$ for PVM and M13 at several polymer concentrations. For $c/c^*>1$, the finite-$N_b$ values decrease linearly with $1/\sqrt{N_b}$ and approach a common continuum-limit value of $r_{\min}\approx0.5\,l_H$. Successive fine-graining therefore does not preserve the same local geometry at progressively higher resolution, but progressively resolves the smallest accessible pore of the polymer mesh, which becomes approximately independent of polymer concentration once the semidilute regime is reached. For $c/c^*\lesssim1$, by contrast, the background chains do not yet overlap to fill space, so that the distance from the filament to the nearest background chain is set by the number density of isolated chains and continues to decrease with increasing concentration.

Figure~\ref{fig:VtubeL} shows $V_{\rm tube}/L$ as a function of $1/\sqrt{N_b}$. Since $r_{\min}$ varies linearly with $1/\sqrt{N_b}$, Eq.~\eqref{eq:VtubeL_approx} implies that $V_{\rm tube}/L$ varies quadratically, which is consistent with the curvature observed in the data. A quadratic form in $1/\sqrt{N_b}$ is therefore used to extrapolate $V_{\rm tube}/L$ to the continuum limit, as shown by the dotted lines in Fig.~\ref{fig:VtubeL}. The extrapolated $V_{\rm tube}/L$ approaches an approximately concentration-independent value in the semidilute regime for both PVM and M13, indicating that the local volume available around the filament approaches a well-defined limiting value.

Figure~\ref{fig:topology_summary} summarizes the continuum-limit values of $r_{\min}$ and $V_{\rm tube}/L$ as functions of $c/c^*$. For $c/c^*>1$, both approach approximately concentration-independent values, $r_{\min}\approx0.5$ and $V_{\rm tube}/L\approx\pi r_{\min}^2\approx0.785$, shown by the dashed lines. These apparently universal limiting local geometric quantities emerge only after extrapolation to $N_b\rightarrow\infty$, and their systematic dependence on $N_b$ provides a microscopic explanation for the finite-$N_b$ dependence of the filament dynamics. The $N_b\rightarrow\infty$ limit in which the local pore geometry converges is the same limit in which the extrapolated mean-square displacement agrees quantitatively with experiment. Successive fine-graining is therefore not merely a numerical extrapolation of the diffusivity, but progressively resolves the limiting local geometry experienced by the filament.

\subsection{Universal concentration dependence of filament diffusion}
\label{sec:universal}

\begin{figure*}[t]
	\centering
	\includegraphics[width=0.49\textwidth]{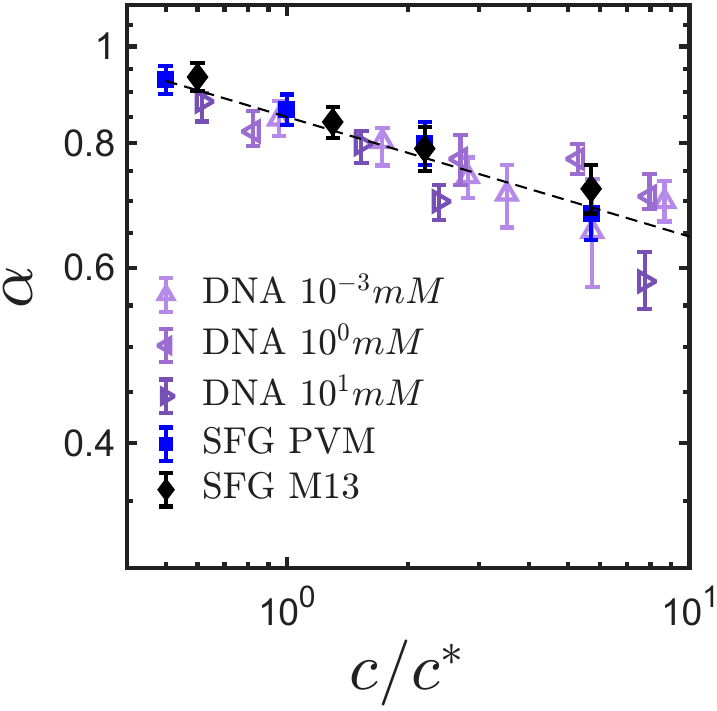}
	\hfill
	\includegraphics[width=0.49\textwidth]{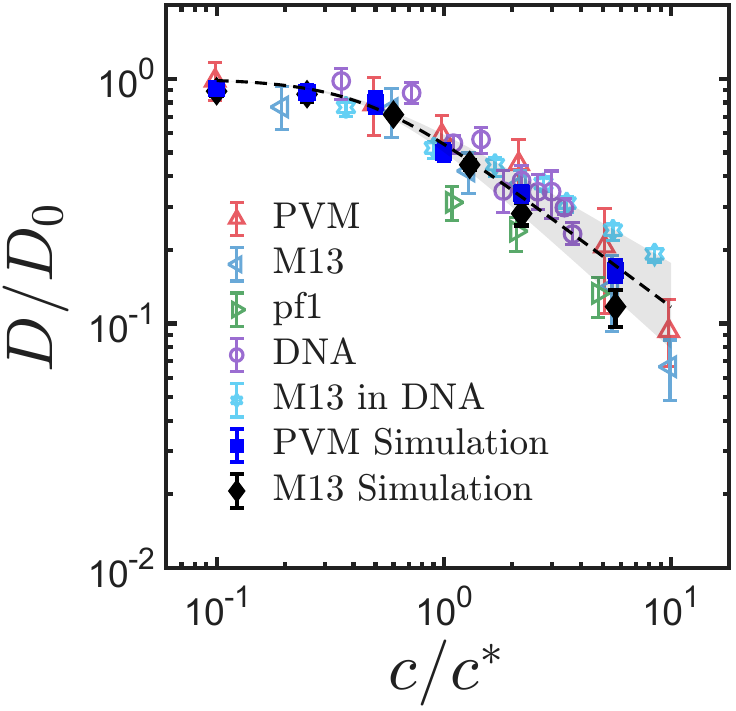}
	\caption{
		(a) Subdiffusive exponent $\alpha$ and (b) normalized long-time diffusivity $D/D_0$ as a function of $c/c^*$. In (a), hollow up-pointing, left-pointing, and right-pointing triangles are experimental data for M13 in DNA solutions at ionic strengths of $10^{-3}$, $10^{0}$, and $10^{1}$~mM, respectively, from \citet{Samghabadi2025}, and the dashed line is a power-law fit. In (b), hollow up-pointing, left-pointing, and right-pointing triangles are experimental data for PVM, M13, and pf1, respectively, in partially hydrolyzed polyacrylamide solutions from \citet{Smith2021}, and hollow circles and stars are experimental data for DNA and M13, respectively, in DNA solutions from \citet{Samghabadi2025}. In both panels, filled squares (PVM) and filled diamonds (M13) are the successive fine-graining (SFG) extrapolated simulation results. The dashed line in (b) is the fit of Eq.~\eqref{eq:CY_diffusivity} to the combined experimental and simulation data, with $m=2$, and the shaded band denotes the uncertainty in the fitted parameters. The experimental systems are listed in Table~\ref{tab:exp_systems}.
	}
	\label{fig:final}
\end{figure*}

The preceding sections showed that successive fine-graining changes the local geometry experienced by the filament, and that extrapolation to $N_b\rightarrow\infty$ is required to recover the experimentally observed dynamics. Experiments have further reported that the normalized diffusivity and the subdiffusive exponent of very different filaments collapse when the polymer concentration is scaled by the overlap concentration, $c/c^*$, despite substantial differences in filament length, flexibility, and polymer chemistry~\citep{Samghabadi2025}. The filaments and background polymers of these experimental systems are listed in Table~\ref{tab:exp_systems}.  All concentrations, in both the simulations and the experiments, lie below the respective entanglement concentrations of the background polymer.

\begin{table}[!b]
	\centering
	\setlength{\tabcolsep}{3pt}
	\small
	\caption{Experimental systems compared in Fig.~\ref{fig:final}: filament contour length $L$, persistence length $l_p$, background polymer, and dilute-limit radius of gyration of the background polymer, $R_{g,0}$. HPAM denotes partially hydrolyzed polyacrylamide.}
	\label{tab:exp_systems}
	\begin{tabular}{lcccc}
		\hline
		Filament & $L$ & $l_p$ & Background & $R_{g,0}$ \\
		& & ($\mu$m) & polymer & (nm) \\
		\hline
		PVM~\citep{Smith2021} & 200 nm & $\approx2$ & HPAM & 220 \\
		M13~\citep{Smith2021} & 900 nm & $\approx2$ & HPAM & 220 \\
		pf1~\citep{Smith2021} & 2~$\mu$m & $\approx2$ & HPAM & 220 \\
		M13~\citep{Samghabadi2025} & 900 nm & $\approx2$ & 5.9 kbp DNA & 180 \\
		DNA~\citep{Samghabadi2025} & 5.9 kbp & -- & 5.9 kbp DNA & 180 \\
		\hline
	\end{tabular}
\end{table}

Figure~\ref{fig:final}(a) shows the subdiffusive exponent, $\alpha$, obtained from the successive fine-graining extrapolated mean-square displacements for PVM and M13, together with measurements of M13 phage diffusing in DNA solutions at different ionic strengths from \citet{Samghabadi2025}. For both filaments, $\alpha$ decreases with increasing $c/c^*$ and approaches unity in the dilute limit, reproducing the concentration dependence observed for M13 in DNA solutions. \citet{Samghabadi2025} obtained $\alpha$ from a power-law fit to the short-time part of $\langle\Delta x^2\rangle/\Delta t$ as a function of $\Delta t$, at lag times below the crossover time at which the short- and long-time power-law fits intersect. They found that in the semidilute regime $\alpha$ decreases with concentration approximately as $c^{-0.12}$, the same scaling as the size of a flexible polymer chain in good solvent, $R\sim c^{-0.12}$, and close to the power-law fit $\alpha\sim(c/c^*)^{-0.125}$ shown by the dashed line in Fig.~\ref{fig:final}(a). Figure~\ref{fig:final}(b) shows the normalized long-time diffusivity, $D/D_0$, as a function of $c/c^*$, compared with measurements of PVM, M13, and pf1 in polyacrylamide solutions from \citet{Smith2021}, and of M13 and DNA in DNA solutions from \citet{Samghabadi2025}. The successive fine-graining extrapolated PVM and M13 diffusivities reproduce the measurements of \citet{Smith2021}, and, together with all the experimental datasets, fall on a single curve when the concentration is scaled by $c^*$.

The local accessible-volume analysis of Sec.~\ref{sec:accessible_volume} explains this collapse. In the continuum limit, the smallest local transverse dimension available to the filament approaches a well-defined value that becomes approximately independent of concentration in the semidilute regime. Although concentration changes the large-scale structure of the solution, the local constraint on the motion of the filament is therefore set by the smallest accessible pore, which is common to all the systems. At finite $N_b$, the coarsely resolved background chains enlarge this pore and lead to systematically larger diffusivities, and successive fine-graining removes this contribution while retaining the physical concentration dependence of the polymer environment.

The common concentration dependence of the normalized diffusivity can be described by a modified Carreau--Yasuda form. This form is commonly used to describe the shear-rate dependence of the viscosity of polymer solutions, and it has the same shape: a plateau that crosses over to a power-law decay~\citep{Yasuda1981,Bird1987},
\begin{equation}
	\frac{D}{D_0}
	=
	\left[
	1+
	\left(
	\frac{c}{c_\times}
	\right)^{m}
	\right]^{-\gamma/m},
	\label{eq:CY_diffusivity}
\end{equation}
where $c_\times$ is the crossover concentration separating the dilute plateau from the power-law regime, $m$ controls the sharpness of the crossover, and $\gamma$ sets the power-law dependence at high concentration. For $c\ll c_\times$, $D\rightarrow D_0$, while for $c\gg c_\times$, Eq.~\eqref{eq:CY_diffusivity} reduces to
\begin{equation}
	\frac{D}{D_0}
	\simeq
	\left(
	\frac{c}{c_\times}
	\right)^{-\gamma}.
	\label{eq:CY_asymptote}
\end{equation}
With the sharpness parameter fixed at $m=2$, which reduces Eq.~\eqref{eq:CY_diffusivity} to the Carreau form, we fit Eq.~\eqref{eq:CY_diffusivity} to the combined simulation and experimental data, expressed in terms of $c/c^*$. The fit uses nonlinear least squares, with each point weighted by the inverse square of its uncertainty, and the two free parameters are $c_\times$ and $\gamma$. The fit gives $c_\times/c^*=0.4\pm0.03$ and $\gamma=0.64\pm0.05$, shown by the dashed line in Fig.~\ref{fig:final}(b). The translucent band around the fit shows the range of $D/D_0$ spanned by curves evaluated at the limits of the uncertainties in the fitted parameters $c_\times$ and $\gamma$. Within their respective uncertainties, the simulation results and the experimental measurements for PVM, M13, pf1, and DNA lie within this band.

Taken together, these results suggest that the common diffusion behavior does not require the filaments or background polymers to have identical microscopic properties. The systems differ in polymer chemistry, filament length, and filament flexibility, but in the semidilute regime they share the same local constraint, the size of the smallest pore through which the filament must pass, which explains why they follow the same dependence on $c/c^*$.

\section{Conclusion}
\label{sec:virus_conclusion}

In this paper, Brownian dynamics simulations with fluctuating hydrodynamic interactions were used to investigate the diffusion of the semiflexible viral filaments PVM and M13 through semidilute solutions of flexible background polymers, over a range of background-polymer concentrations and chain discretizations. By combining successive fine-graining with an independent mapping of the simulation length and time scales to experiment, the continuum-limit diffusion dynamics were predicted quantitatively without the need to fit any simulation parameters to experimental data. The main conclusions are as follows.

\begin{enumerate}
	\item Simulations with finite numbers of background-chain beads systematically overestimate the filament diffusivity, with the discrepancy increasing as the background-chain discretization is reduced and as the polymer concentration increases. This dependence persists even when the radius of gyration and correlation length of the background polymer are held fixed, so that reproducing the macroscopic structure of the polymer solution alone is not sufficient to obtain discretization-independent transport properties.
	
	\item The leading finite-chain correction scales as $N_b^{-1/2}$, allowing the mean-square displacement to be extrapolated to $N_b\rightarrow\infty$. Independent extrapolations at $h^*=0.2$ and $h^*=0.3$ agree within uncertainty, demonstrating that the extrapolated dynamics are universal, while at low concentrations the finite-$N_b$ curves already collapse and no extrapolation is required.
	
	\item The successive fine-graining extrapolated mean-square displacements exhibit an intermediate subdiffusive regime, $g_3(t)\sim t^\alpha$ with $\alpha<1$, before recovering terminal diffusion. This regime is masked at finite $N_b$, and its exponent decreases with increasing concentration and approaches unity toward the dilute limit. For $c/c^*>1$, the onset and termination of this regime are described quantitatively by the correlation-blob and background-chain relaxation times of the semidilute scaling framework of \citet{Cai2011}, while its presence near $c/c^*=1$ indicates that the crossover from dilute to semidilute dynamics is gradual.
	
	\item No filament bead--background-chain crossing events were detected under athermal excluded-volume conditions, so crossing does not explain the enhanced diffusivity at finite $N_b$. Instead, the local minimum filament--polymer separation and the corresponding accessible volume change systematically with background-chain discretization, while the large-scale polymer structure remains unchanged. In the continuum limit, the minimum separation approaches a well-defined local length scale and $V_{\rm tube}/L$ approaches a concentration-independent plateau in the semidilute regime, so that the successive fine-graining limit corresponds to a limiting local pore geometry experienced by the filament.
	
	\item The successive fine-graining extrapolated PVM and M13 dynamics reproduce the long-time diffusivities measured by \citet{Smith2021}. When expressed in terms of $c/c^*$, they also follow the concentration dependence observed experimentally for PVM, M13, pf1, and DNA, despite substantial differences in filament contour length, flexibility, and background-polymer chemistry. The normalized diffusivity follows a modified Carreau--Yasuda form with a crossover at $c_\times\approx0.4\,c^*$, beyond which $D/D_0\simeq(c/c_\times)^{-\gamma}$ with $\gamma=0.64\pm0.05$.
\end{enumerate}

Taken together, the results establish a quantitative connection between the microscopic representation of the polymer solution, the local geometry experienced by a semiflexible filament, and its macroscopic transport. Successive fine-graining removes the finite-resolution dependence of the background-polymer representation and reveals the smallest accessible pore through which the filament must diffuse, which provides a common geometric constraint and thus a microscopic explanation for the universal concentration dependence observed experimentally across different filaments and polymer solutions.

Several directions follow from the present work. In the present simulations, the background chains are flexible. However, many biological environments through which filamentous viruses diffuse consist of semiflexible polymers. Recently, multi-particle collision dynamics simulations have shown that the stiffness of the background polymer alters the transport of nanoparticles, decoupling their motion from the bulk viscosity of the solution~\citep{Chen2019}. The framework can be extended to higher polymer concentrations, where the interplay between filament diffusion and entanglement dynamics can be investigated, and to crosslinked polymer networks, to examine how permanent network constraints modify filament transport. Finally, incorporating rotational dynamics will allow the translational and rotational diffusion of semiflexible filaments to be studied together.


\begin{acknowledgments}
This research was undertaken with the assistance of resources from the National Computational Infrastructure (NCI Australia), an NCRIS-enabled capability supported by the Australian Government. This work also employed computational facilities provided by Monash University through the MASSIVE system. We also acknowledge the funding and general support received from the IITB-Monash Research Academy.
\end{acknowledgments}

\section*{Author Contributions}
A.V. performed the computer simulations, collected the data, and contributed data and analysis tools. S.M. contributed to the development of the simulation code. A.V., S.M., P.S., and J.R.P. conceived and designed the analysis, performed the analysis, and wrote the paper. All authors reviewed and approved the final manuscript.

\section*{Data Availability}
The data that support the findings of this article are not publicly available because the cost of preparing, depositing, and hosting the simulation data would be prohibitive within the terms of this research project. The data are available upon reasonable request from the authors.

\appendix

\section{Semiflexible-filament--background-chain crossing detection}
\label{app:crossing}

\begin{figure}[tb]
	\centering
	\includegraphics[width=\columnwidth]{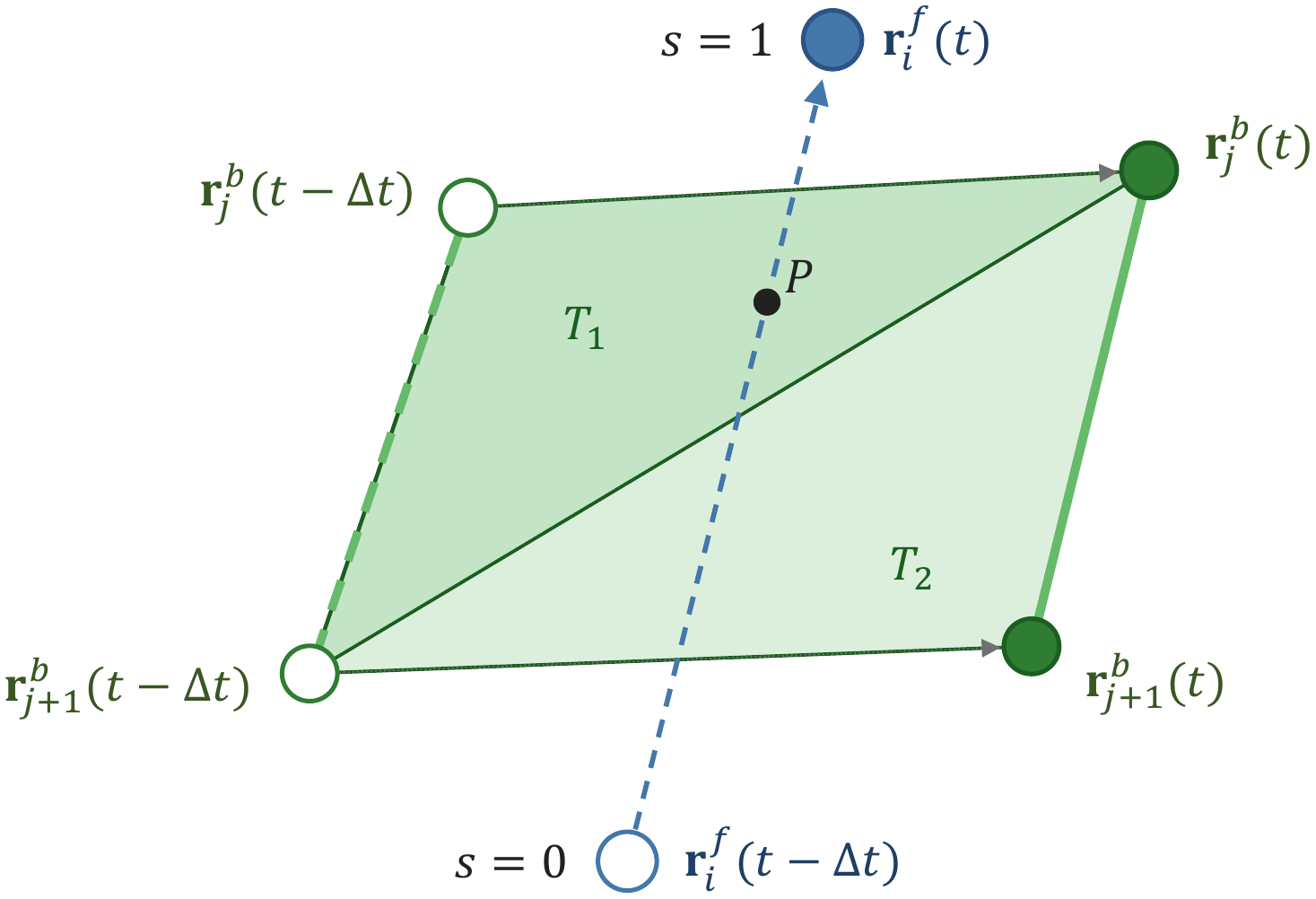}
	\caption{
		Schematic of the bead--surface crossing test. Filament bead $i$ moves from $\mathbf{r}_i^f(t-\Delta t)$ ($s=0$, hollow circle) to $\mathbf{r}_i^f(t)$ ($s=1$, filled circle) along the dashed line during one timestep $\Delta t$. Hollow and filled circles of the background-chain segment denote beads $j$ and $j+1$ at $t-\Delta t$ and $t$, respectively. The quadrilateral swept out by the segment is divided into the triangles $T_1$ and $T_2$ (shaded), and $P$ denotes the intersection point of the bead trajectory with the triangle.
	}
	\label{fig:crossing_schematic}
\end{figure}

Determining whether the semiflexible filament crosses a background-chain segment during a simulation timestep requires a criterion distinct from the conventional segment--segment crossing test of \citet{Padding2001} and \citet{Stoltz2006}. In that conventional approach, both interacting objects are represented as line segments, and a crossing is identified from a change in their relative orientation between two consecutive time frames. Here, the semiflexible filament is represented by beads connected by relatively long bonds (of rest length $\sigma_{\!f}$), and the relevant question is whether an individual filament bead passes through a background-chain segment. This distinction matters because, owing to the large bond length of the semiflexible filament, a segment--segment formulation would allow several background-chain segments to become effectively trapped along a single filament bond, leading to an incorrect estimate of crossing. The algorithm described below therefore tests the trajectory of each filament bead against the surface swept out by a background-chain segment, rather than testing two evolving line segments. The geometry is illustrated in Fig.~\ref{fig:crossing_schematic}.

Consider filament bead $i$ with position $\mathbf{r}_i^f(t)$ at time $t$. During one simulation timestep $\Delta t$, the bead travels along the displacement
\begin{equation}
	\mathbf{u}_i(t)=\mathbf{r}_i^f(t)-\mathbf{r}_i^f(t-\Delta t),
\end{equation}
which defines the line segment
\begin{equation}
	\mathbf{r}_i^f(s)=\mathbf{r}_i^f(t-\Delta t)+s\,\mathbf{u}_i(t),
	\qquad 0\le s\le 1.
\end{equation}
For a background-chain segment connecting beads $j$ and $j+1$, the positions at the two consecutive times are denoted by $\mathbf{r}_j^b(t-\Delta t)$, $\mathbf{r}_{j+1}^b(t-\Delta t)$, $\mathbf{r}_j^b(t)$, and $\mathbf{r}_{j+1}^b(t)$. The motion of the background segment during the timestep is represented by the quadrilateral swept out by its two endpoints. This quadrilateral is decomposed along the diagonal joining $\mathbf{r}_{j+1}^b(t-\Delta t)$ and $\mathbf{r}_j^b(t)$ into two triangular surfaces (Fig.~\ref{fig:crossing_schematic}),
\begin{equation}
	T_1=\left[\mathbf{r}_j^b(t-\Delta t),\,\mathbf{r}_j^b(t),\,\mathbf{r}_{j+1}^b(t-\Delta t)\right],
\end{equation}
and
\begin{equation}
	T_2=\left[\mathbf{r}_{j+1}^b(t-\Delta t),\,\mathbf{r}_{j+1}^b(t),\,\mathbf{r}_j^b(t)\right].
\end{equation}
A crossing event is identified when the trajectory of the filament bead intersects either of these two triangular surfaces. This construction differs from a conventional bond--bond crossing test because the filament is represented by its bead trajectories, while the background-chain segment provides the moving surface through which a filament bead may pass.

The test of whether the bead trajectory passes through a triangle is a standard segment--triangle intersection test of computational geometry~\citep{Moller1997,Ericson2005}; a similar swept-triangle construction was used by \citet{Kumar2001} to detect spring crossings in Brownian dynamics simulations of flexible polymers. For a candidate triangle, let $\mathbf{A}$, $\mathbf{B}$, and $\mathbf{C}$ denote the position vectors, in the simulation box, of its three vertices. These are three of the four background-bead positions that define the triangle; for $T_1$, for example, $\mathbf{A}=\mathbf{r}_j^b(t-\Delta t)$, $\mathbf{B}=\mathbf{r}_j^b(t)$, and $\mathbf{C}=\mathbf{r}_{j+1}^b(t-\Delta t)$. The vectors $\mathbf{B}-\mathbf{A}$ and $\mathbf{C}-\mathbf{A}$ lie along the two edges of the triangle that meet at $\mathbf{A}$, and the normal to the plane of the triangle is their cross product,
\begin{equation}
	\mathbf{n}=(\mathbf{B}-\mathbf{A})\times(\mathbf{C}-\mathbf{A}).
\end{equation}
Any point in the plane of the triangle can be written as $\mathbf{A}+w_1(\mathbf{C}-\mathbf{A})+w_2(\mathbf{B}-\mathbf{A})$. The intersection of the filament-bead trajectory with this plane is therefore obtained by solving
\begin{equation}
	\mathbf{r}_i^f(t-\Delta t)+s\,\mathbf{u}_i(t)=\mathbf{A}+w_1(\mathbf{C}-\mathbf{A})+w_2(\mathbf{B}-\mathbf{A}),
\end{equation}
where $w_1$ and $w_2$ are the barycentric coordinates of the intersection point in the plane of the triangle. The intersection parameter along the filament-bead trajectory is
\begin{equation}
	s=\frac{\left[\mathbf{A}-\mathbf{r}_i^f(t-\Delta t)\right]\cdot\mathbf{n}}{\mathbf{u}_i(t)\cdot\mathbf{n}}.
\end{equation}
A candidate intersection is retained only when
\begin{equation}
	0<s<1,
\end{equation}
so that the intersection occurs during the timestep rather than on an extension of the bead trajectory. Cases for which $|\mathbf{u}_i(t)\cdot\mathbf{n}|$ is numerically negligible are rejected because the trajectory is then parallel to the plane of the triangle.

The intersection point, marked $P$ in Fig.~\ref{fig:crossing_schematic}, is
\begin{equation}
	P=\mathbf{r}_i^f(t-\Delta t)+s\,\mathbf{u}_i(t)=\mathbf{A}+w_1(\mathbf{C}-\mathbf{A})+w_2(\mathbf{B}-\mathbf{A}),
\end{equation}
and it lies inside the triangle when
\begin{equation}
	w_1\ge0,\qquad w_2\ge0,\qquad w_1+w_2\le1.
\end{equation}
An intersection satisfying these conditions is counted as a bead--chain crossing event. The procedure is applied to both triangles $T_1$ and $T_2$ associated with every candidate background-chain segment. Once an intersection is detected for a given filament-bead/background-segment pair during a timestep, that pair contributes one crossing event and is not counted again within the same timestep.

For filament $v$, the instantaneous number of detected crossing events at time $t$ is denoted by $\chi_{\mathrm{cr}}^{(v)}(t)$. The reported crossing count is obtained by averaging this instantaneous count over filaments, sampled timesteps, and independent trajectories,
\begin{equation}
	\chi_{\mathrm{cr}}
	=
	\left\langle
	\frac{1}{N_c^f N_{\mathrm{step}}}
	\sum_{v=1}^{N_c^f}
	\sum_{t=1}^{N_{\mathrm{step}}}
	\chi_{\mathrm{cr}}^{(v)}(t)
	\right\rangle_{\mathrm{traj}},
\end{equation}
where $N_c^f$ is the number of filaments in the simulation box and $N_{\mathrm{step}}$ is the number of analyzed timesteps. Only bead--background-segment intersections satisfying the complete geometric criteria above are included in $\chi_{\mathrm{cr}}$.

\bibliography{references}

\end{document}


\begin{center}
	{\large Supplemental Material for:}\\[0.5em]
	{\Large\bfseries Quantitative and Parameter-Free Prediction of Virus Diffusion\\ in a Crowded Polymer Solution}\\[1em]
	Amit Varakhedkar$^{1,2,3}$, Silpa Mariya$^{4}$, P. Sunthar$^{2}$, and J. Ravi Prakash$^{3,*}$\\[0.75em]
	{\small
	$^1$IITB-Monash Research Academy, Mumbai, Maharashtra 400076, India\\
	$^2$Department of Chemical Engineering, Indian Institute of Technology Bombay, Mumbai, Maharashtra 400076, India\\
	$^3$Department of Chemical and Biological Engineering, Monash University, Melbourne, VIC 3800, Australia\\
	$^4$Institute of Molecular Biology, Academia Sinica, Taipei 115, Taiwan\\[0.5em]
	$^*$Email: ravi.jagadeeshan@monash.edu}
\end{center}

\section*{Supplemental movies}

Movies S1--S6 show Brownian dynamics trajectories of M13 filaments diffusing in solutions of flexible background-polymer chains at the three reduced concentrations of Figs.~2 and~3 of the main text, $c/c^*=0.6$, $2.2$, and $5.7$. All simulations use $N_b=202$ beads per background chain and $h^*=0.2$, with $N_c^f=6$ filaments in the simulation box. M13 filaments are shown in red and background-polymer chains in gray. Times are given in units of the Hookean time scale $\lambda_H$. Each movie spans approximately $1000\,\lambda_H$ of simulation time; configurations were saved every $1\times10^{-2}\,\lambda_H$, and a subset of these is shown as movie frames.

\begin{description}[leftmargin=1.5em,style=nextline]
	\item[Movie S1] Simulation box at $c/c^*=0.6$ (the configuration of Fig.~2(a) of the main text), $t\approx0$--$1000\,\lambda_H$. The cube marks the periodic simulation box; background chains are drawn with unwrapped coordinates, so parts of them extend beyond the box. Below the overlap concentration the background chains fill the box only sparsely, and the filaments move through a dilute polymer environment. File \texttt{Movie\_S1.mp4}.
	\item[Movie S2] Simulation box at $c/c^*=2.2$ (Fig.~2(b) of the main text), $t\approx0$--$1000\,\lambda_H$. Display as in Movie S1. The background chains overlap to form a mesh through which the filaments diffuse. File \texttt{Movie\_S2.mp4}.
	\item[Movie S3] Simulation box at $c/c^*=5.7$ (Fig.~2(c) of the main text), $t\approx0$--$1000\,\lambda_H$. Display as in Movie S1. The denser mesh at this concentration further restricts the motion of the filaments. File \texttt{Movie\_S3.mp4}.
	\item[Movie S4] A single M13 filament at $c/c^*=0.6$ (Fig.~3(a) of the main text), $t\approx0$--$1000\,\lambda_H$. The black line traces the trajectory of the filament centre of mass, $\mathbf{R}_{\mathrm{CM}}(t)$, from which the mean-square displacement $g_3$ is computed. File \texttt{Movie\_S4.mp4}.
	\item[Movie S5] As Movie S4, at $c/c^*=2.2$ (Fig.~3(b) of the main text), $t\approx0$--$1000\,\lambda_H$. File \texttt{Movie\_S5.mp4}.
	\item[Movie S6] As Movie S4, at $c/c^*=5.7$ (Fig.~3(c) of the main text), $t\approx0$--$1000\,\lambda_H$. File \texttt{Movie\_S6.mp4}.
\end{description}